\documentclass[aps,prd,reprint,nofootinbib,floatfix]{revtex4-2}

\usepackage{graphicx}% Include figure files
\usepackage{dcolumn}% Align table columns on decimal point
\usepackage{bm}% bold math
\usepackage{amsmath}

\usepackage{multirow}
\usepackage[dvipsnames]{xcolor}
\usepackage{ragged2e}
\usepackage{url}
\usepackage{booktabs}

\usepackage[colorlinks=true, linkcolor=blue, urlcolor=blue, citecolor=blue]{hyperref}

\usepackage{booktabs}
 
\begin{document}

%\preprint{PRD}

\title{Hadronic cosmic-ray interactions in molecular clouds: gamma-ray, neutrino, and secondary particle fluxes from a full six-species nuclear composition}

%\title{Gamma-ray and neutrino fluxes from molecular clouds via cosmic ray hadronic interactions: A Geant4 simulation with full nuclear composition}

%\title{Monte Carlo Simulation of Galactic Cosmic Ray Energy Deposition and Stratospheric Chemistry}

%\title{Monte Carlo Simulation of Galactic Cosmic Ray Cascades in Earth's Stratosphere: Particle Production and Energy Deposition}

%\title{\texttt{Geant4} Modeling of Galactic Cosmic Ray Cascades in the Stratosphere and Their Impact on Ozone Chemistry}% Force line breaks with \\
%\thanks{A footnote to the article title}%

\author{Luiz A. Stuani Pereira$^{1,2}$}
\email{luizstuani@uaf.ufcg.edu.br}

\author{Luan Torres$^{3}$}%
\email{luantorres@discente.ufg.br}

\affiliation{$^1$Centro de Ciências Naturais e Humanas da Universidade Federal do ABC (CCNH-UFABC), Av. dos Estados, 5001, Santo André, 09210-580, SP, Brazil.}

\affiliation{$^2$Unidade Acadêmica de Física da Universidade Federal de Campina Grande (UAF-UFCG), R. Aprígio Veloso, 882, Campina Grande, 58429-900, PB, Brazil.}

\affiliation{$^3$Instituto de Física da Universidade Federal de Goiás (IF-UFG), Av. Esperança, s/n, Campus Samambaia, Goiânia, 74690-900, GO, Brazil.}

 %This line break forced with \textbackslash\textbackslash

\date{\today}% It is always \today, today,
             %  but any date may be explicitly specified

\begin{abstract}
We present a \textsc{Geant4} Monte Carlo simulation of cosmic-ray (CR) hadronic interactions in a spherical molecular cloud (${\sim}5400\,M_\odot$, 13 concentric shells, $r^{-1.2}$ density
profile) using six primary CR species, protons, alpha particles, carbon, oxygen, silicon, and iron, drawn from \textsc{GalProp-HelMod} local interstellar spectra over $1\,\mathrm{GeV}\,\mathrm{nuc}^{-1}$ to $1\,\mathrm{PeV}\,\mathrm{nuc}^{-1}$, the hadronic interaction regime in which pion production and nuclear spallation dominate the secondary particle output. We compute, for the first time within this framework, radial energy deposition profiles, per-layer secondary production rates, and the differential physical flux of all emerging stable secondaries for the full nuclear CR composition. Energy deposition scales as $Z^2$, with the secondary cascade dominating ${\geq}92\%$ of the deposited energy in the dense core for all species. Alpha particles produce the highest integrated gamma-ray flux ($0.125\,\mathrm{cm}^{-2}\,\mathrm{s}^{-1}\,\mathrm{sr}^{-1}$ above 100\,MeV), followed by protons ($6.71\times10^{-2}\,\mathrm{cm}^{-2}\,\mathrm{s}^{-1}\,\mathrm{sr}^{-1}$); together, they account for ${\approx}96\%$ of the total emerging gamma-ray and neutrino fluxes. A robust composition-diagnostic signature emerges in the neutrino sector: the $\nu_e/\bar\nu_e$ ratio above 100\,MeV decreases from ${\approx}6.4$ for protons, driven by the $\pi^+/\pi^- \approx 8$--$11$ charge asymmetry, to ${\approx}2.8$ for $N{=}Z$ nuclei (C, O, Si), directly encoding the isospin content of the primary CR beam in an observable flux ratio. Secondary nuclear clusters ($d$, $t$, $^3\mathrm{He}$, $\alpha$, and heavier ions up to $Z=26$) emerge exclusively for nuclei heavier than protons, contributing at the ${\approx}32\%$ level of the secondary proton flux for light clusters, while heavy-ion fragments remain one to two orders of magnitude below the secondary proton channel.
\end{abstract}

\keywords{cosmic rays; molecular clouds; gamma-ray emission; neutrino emission; multi-messenger astrophysics; Geant4 Monte Carlo; hadronic interactions; nuclear spallation; interstellar medium}

\maketitle

%\tableofcontents

\section{\label{sec:introd}Introduction}

Molecular clouds (MCs) are among the most massive and gas-rich structures in the interstellar medium (ISM), with typical masses ranging from a few hundred to $\sim10^{6}\,M_{\odot}$ and average number densities of $10^{2}$--$10^{4}$~cm$^{-3}$~\cite{Roman-Duval2010}. As extended reservoirs of dense molecular gas embedded in the Galactic plane, they represent natural targets for high-energy cosmic rays (CRs) propagating through the Galaxy. The inelastic hadronic interactions that ensue between CR protons and nuclei and the molecular gas produce abundant secondary particles, most notably neutral and charged pions, whose decay chains yield gamma-ray photons and high-energy neutrinos~\cite{Gaisser2016}. This hadronic production channel establishes MCs as intrinsically multi-messenger objects that connect the charged CR population to observable electromagnetic and weakly interacting secondary fluxes, making them critical laboratories for understanding cosmic-ray transport and interactions in the Galaxy~\cite{Padovani2009,Aharonian2004}.
 
The multi-messenger perspective on Galactic sources gained renewed observational urgency with the landmark detection by the IceCube Neutrino Observatory of high-energy neutrino emission from the Galactic plane at $4.5\sigma$ significance, reported in 2023~\cite{IceCube2023}. The detected neutrino signal is consistent with diffuse emission driven by CR interactions with the ISM, but its full decomposition into contributions from resolved sources, unresolved source populations, and truly diffuse emission remains an open problem~\cite{Fang2021}. Giant molecular clouds have been explicitly identified as candidate contributors to the unresolved component of the observed IceCube Galactic plane flux~\cite{Roy2023}. Disentangling these contributions requires accurate theoretical predictions of the gamma-ray and neutrino outputs from individual MC targets, grounded in realistic CR input spectra and detailed particle cascade simulations.
 
The role of CRs in MCs has been extensively studied in the context of cloud heating and ionization~\cite{Goldsmith1978,Goldsmith2001}. Low-energy CRs (${E \lesssim 1}$~GeV) are the dominant heating source in dense cloud cores shielded from external ultraviolet radiation (visual extinction $A_{V} \gtrsim 5$), and the cosmic-ray ionization rate $\zeta$ has been measured across a range of Galactic environments through observations of molecular tracers such as H$_{3}^{+}$, OH$^{+}$, and H$_{2}$O$^{+}$~\cite{Indriolo2012,Neufeld2017}. A significant advance in constraining the low-energy interstellar CR spectrum was achieved by the Voyager~1
spacecraft, which crossed the heliopause and provided in situ measurements of the proton, alpha, and electron spectra in the local interstellar medium (ISM) down to energies of a few MeV~\cite{Cummings2016}. These measurements confirmed that the local interstellar CR proton spectrum rises steeply toward low energies, and subsequent work by Padovani \textit{et al.}~\cite{Padovani2022} and Bialy \textit{et al.}~\cite{Bialy2022} leveraged these data to refine CR ionization rate estimates and develop new observational diagnostics of the low-energy CR spectrum via H$_{2}$ rovibrational line emission. At higher energies, the same CR population responsible for ionization drives hadronic cascades that produce the GeV–-TeV gamma-ray and neutrino emissions of direct relevance to multi-messenger astronomy.
 
On the simulation side, the interaction of CRs with astrophysical gas environments has been modeled through Monte Carlo approaches in a growing body of work. Padovani \textit{et al.}~\cite{Padovani2009} computed CR ionization rates in MCs using propagated interstellar spectra, while more recently, Roy \textit{et al.}~\cite{Roy2023} employed the Geant4 framework to simulate gamma-ray production from CR interactions in a set of local giant molecular clouds observed by Fermi-LAT, demonstrating that diffuse Galactic CRs can reproduce the observed GeV--TeV spectra. A parallel line of development was initiated by Pazianotto \textit{et al.}~\cite{Pazianotto2021}, who constructed a detailed spherical MC geometry with a $r^{-1.2}$ density profile and 13 concentric layers totaling $\sim5400\,M_{\odot}$, using Geant4 with Voyager~1 CR spectra (protons, alphas, and electrons) to compute energy deposition rates and a first-order temperature profile of the cloud. This framework was subsequently extended by Pilling \textit{et al.}~\cite{Pilling2021, Pilling2022} to include heavy ions ($12\leq Z\leq29$) and medium-mass ions ($3\leq Z\leq11$), achieving a more realistic CR composition and finding that heavy and medium-mass ions each contribute roughly 8\% to the total deposited energy, while also raising the outer-layer temperature by up to 10\% relative to the light-particle-only model. While these works provided detailed maps of energy deposition within the cloud, they focused primarily on thermochemical implications and did not compute the outgoing gamma-ray and neutrino fluxes that are directly observable at Earth.
 
At the same time, progress in understanding the effect of CR nuclear composition on hadronic secondary production has highlighted that the standard approximation of scaling proton-proton cross sections to nucleus-nucleus interactions by a simple factor can introduce significant errors near spectral breaks and cutoffs~\cite{Breuhaus2022}. The change in CR composition around the knee of the CR spectrum, where iron and intermediate-mass nuclei become increasingly dominant, has a measurable impact on predicted gamma-ray and neutrino emission spectra, particularly in the TeV--PeV range that is directly accessible to current instruments such as LHAASO, HAWC, and the upcoming Cherenkov Telescope Array Observatory (CTAO)~\cite{LHAASO2023, CTAConsortium2019}.
 
In this work, we present a Geant4 Monte Carlo simulation of CR interactions in a generic spherical molecular cloud, computing for the first time within this framework the emergent gamma-ray and neutrino fluxes together with the full secondary particle cascade, using a realistic CR composition that incorporates six primary nuclear species: protons, alpha particles, carbon ($Z=6$), oxygen ($Z=8$), silicon ($Z=14$), and iron ($Z=26$), with input spectra drawn from the
\textsc{GalProp-HelMod} local interstellar spectra (LIS)~\cite{Boschini2020a}, covering the hadronic interaction regime from $1$~GeV\,nuc$^{-1}$ to $1$~PeV\,nuc$^{-1}$. The cloud geometry follows the 13-layer spherical model of Pazianotto \textit{et al.}~\cite{Pazianotto2021}, with a $r^{-1.2}$ power-law density profile, a total mass of $\sim5400\,M_{\odot}$, and a composition of 99.83\% H$_{2}$ and 0.17\% carbonaceous dust. By combining the full nuclear CR inventory with explicit tracking of the outgoing photon and neutrino-producing pion channels, we compute the multi-messenger secondary flux emerging from the cloud boundary, discuss its observational implications in the context of current and forthcoming gamma-ray and neutrino facilities, and place it within the broader theoretical framework for understanding diffuse hadronic emission from Galactic molecular clouds.

This work is methodologically distinct from, and substantially extends, our previous Geant4 study of CR interactions with the Perseus giant molecular cloud~\citep{Torres2025}. First, the cloud model differs: \citet{Torres2025} used a spherical, 6-layer geometry sized to Perseus ($\sim153$~pc, $\sim10^{4}\,M_{\odot}$), with primaries injected at discrete incidence angles ($1^\circ$--$80^\circ$) to probe angular dependence; the present work uses the finer 13-layer profile of \citet{Pazianotto2021} ($4.56$~pc, $\sim5400\,M_{\odot}$), with primaries launched isotropically via a Lambert cosine-law distribution (Eq.~\ref{eq:ptheta}) to reproduce a uniform radiation field throughout the cloud. Second, the primary CR input differs: \citet{Torres2025} sampled primaries (electrons, $p$, He, C, Fe) from measured CRDB flux tables over $10$~GeV--$100$~TeV, whereas the present work uses an analytic, species-resolved double-broken power law with explicit knee cutoff (Eq.~\ref{eq:lis}), parametrized from the \textsc{GalProp-HelMod} LIS and anchored to AMS-02, HEAO-3, DAMPE, and CREAM-III data, extended to $1$~GeV\,nuc$^{-1}$ and replacing electrons with O and Si so that all six dominant Galactic CR nuclear species are represented. Third, the observables differ: \citet{Torres2025} reported deposited energy versus angle and a single mean energy per secondary species, without an explicit physical flux; the present work scores the full per-layer production rate $R_X(L)$ (Eq.~\ref{eq:rate}) for every species and shell, and converts the emergent spectra into absolute differential fluxes $d\Phi_X/dE$ (Eq.~\ref{eq:flux}) by folding in the integrated LIS intensity $\Phi^{\rm prim}_s$ (Eq.~\ref{eq:Phi_prim}) of each species, rather than fixed relative-abundance weights. Fourth, only the present work tracks the full nuclear fragmentation chain with isotopic resolution, from light clusters up to near-projectile residues; this is what enables the isospin-diagnostic signature identified here, where the $\nu_e/\bar\nu_e$ ratio above 100~MeV decreases from $\approx6.4$ for protons to $\approx2.8$ for $N=Z$ nuclei (C, O, Si), with no counterpart in the earlier study. In short, \citet{Torres2025} established the qualitative case for Perseus-like clouds as multi-messenger sources; the present work delivers quantitative, composition-resolved gamma-ray and neutrino flux predictions within the well-tested Pazianotto~\textit{et al.} geometry.
 
This paper is organized as follows. Section~\ref{sec:methodology} describes the Geant4 simulation setup, the MC geometry and composition, the CR spectral input, and the physics lists employed. Section~\ref{sec:results} presents the energy deposition profiles by primary species, the per-layer secondary production rates, and the differential physical flux of emerging secondaries, along with a discussion of the multi-messenger implications. Section~\ref{sec:conclusions} summarizes our main findings and outlines directions for future work.

\section{Simulation Methodology}
\label{sec:methodology}

All simulations presented in this work were performed using the \textsc{Geant4} Monte Carlo toolkit version~11~\cite{Agostinelli2003,Allison2006,Allison2016}, which provides a comprehensive framework for the transport and interaction of particles through matter, including nuclear physics, hadronic cascades, and electromagnetic processes.  The following subsections describe the molecular cloud geometry and composition, the primary cosmic ray input spectra, the angular emission scheme, the \textsc{Geant4} physics configuration, and the secondary observable scoring strategy.

\subsection{Molecular Cloud Geometry and Composition}
\label{sec:geometry}

The molecular cloud (MC) geometry is based on the model introduced by Pazianotto~\textit{et al.}~\cite{Pazianotto2021}, which represents the cloud as a sphere of nested concentric shells with a radial density profile that follows a power law,
\begin{equation}
  \rho(r) \propto r^{-1.2},
  \label{eq:density}
\end{equation}
where $r$ is the radial distance from the center. The power-law index $-1.2$ is adopted as representative of the average density distribution observed in molecular clouds~\cite{Toci2015}. The total mass of the modeled cloud is $\sim\!5400\,M_{\odot}$, consistent with the observed mass range of Galactic molecular clouds~\cite{Roman-Duval2010}, and the outer radius is $9.4\times10^{5}$~au ($\approx4.56$~pc).

The cloud is discretized into 13 concentric spherical shells following the original prescription of Pazianotto~\textit{et al.}~\cite{Pazianotto2021}, as listed in Table~\ref{tab:layers}. This 13-layer geometry resolves the full range of physical conditions encountered along a radial path through the cloud, from the diffuse outer envelope (layer~1, $\rho\approx6.5\times10^{-22}$~g\,cm$^{-3}$) to the dense protostellar core (layer~13, $\rho\approx5.7\times10^{-15}$~g\,cm$^{-3}$), spanning nearly seven orders of magnitude in density.

The gas temperature $T_{\rm gas}$ and dust grain temperature $T_{\rm dust}$ assigned to each layer are taken from the steady-state thermal balance model of Pazianotto~\textit{et al.}~\cite{Pazianotto2021} and are listed in Table~\ref{tab:layers} for completeness. In the outer low-density layers ($n(\mathrm{H_2})\lesssim10^{3}$~cm$^{-3}$), gas and dust are thermally decoupled: the gas temperature reaches $T_{\rm gas}\approx20.5$~K in layer~1, while the dust grain temperature remains near $T_{\rm dust}\approx6.0$~K. In the dense inner layers ($n(\mathrm{H_2})\gtrsim10^{6}$~cm$^{-3}$), frequent gas-grain collisions thermally couple the two components, and both temperatures converge toward $\approx8$~K, consistent with observations of dense cold cores~\cite{Goldsmith2001}. These temperature values are characteristic of the cloud structure but have no effect on the GeV-scale hadronic interaction cross sections governing the simulation results; they are included in Table~\ref{tab:layers} to fully characterize the modeled environment.

The chemical composition of each layer follows Pazianotto~\textit{et al.}~\cite{Pazianotto2021}: each shell contains 99.83\% molecular hydrogen (H$_2$) and 0.17\% carbon atoms representing carbonaceous dust grains, corresponding to the canonical interstellar dust-to-gas mass ratio of
$1{:}100$~\cite{Bohlin1978,Draine2003}. The carbon number density in each layer is therefore $n(\mathrm{C})=1.7\times10^{-3}\,n(\mathrm{H_2})$, derived from the 0.17\% atomic fraction. Dust grains are modeled as solid carbonaceous spheres with a density of $2.1$~g\,cm$^{-3}$ and a radius of 50~nm~\cite{Tricco2017}, consistent with sub-micrometer grain sizes typical of molecular cloud environments. The properties of all 13 layers, including radii, densities, number densities, masses, and thermal temperatures, are summarized in Table~\ref{tab:layers}.

\begin{table*}[htbp]
\caption{Properties of the 13 concentric spherical shells employed in the molecular cloud simulation, following Pazianotto~\textit{et al.}~\cite{Pazianotto2021}. The outer and inner radii are given in astronomical units (au). The effective average density $\bar{\rho}$ is computed as the total layer mass divided by the shell volume, following the $r^{-1.2}$ density profile~\cite{Toci2015}. The H$_2$ and C number densities, $n(\mathrm{H_2})$ and $n(\mathrm{C})$, are derived from $\bar{\rho}$ assuming 99.83\% H$_2$ and 0.17\% C by atomic fraction~\cite{Bohlin1978,Draine2003}. The gas temperature $T_{\rm gas}$ and dust grain temperature $T_{\rm dust}$ are taken from the steady-state CR heating model of Pazianotto~\textit{et al.}~\cite{Pazianotto2021} following Goldsmith~\cite{Goldsmith2001}. The total cloud mass sums to $1.09\times10^{37}$~g $\approx5400\,M_{\odot}$.}
\label{tab:layers}
\begin{ruledtabular}
\begin{tabular}{cccccccccc}
Layer &
  $R_{\rm out}$ &
  $R_{\rm in}$ &
  $\bar{\rho}$ &
  $n(\mathrm{H_2})$ &
  $n(\mathrm{C})$ &
  $M$ &
  $T_{\rm gas}$ &
  $T_{\rm dust}$ \\
  &
  (au) &
  (au) &
  (g\,cm$^{-3}$) &
  (cm$^{-3}$) &
  (cm$^{-3}$) &
  (g) &
  (K) &
  (K) \\
\hline
1  & $9.4\times10^{5}$ & $5.0\times10^{5}$ &
     $6.5\times10^{-22}$ & $1.9\times10^{2}$ & $3.3\times10^{-1}$ &
     $6.8\times10^{36}$ & 20.5 & 6.0 \\
2  & $5.0\times10^{5}$ & $3.0\times10^{5}$ &
     $1.5\times10^{-21}$ & $4.5\times10^{2}$ & $7.7\times10^{-1}$ &
     $2.1\times10^{36}$ & 13.5 & 6.0 \\
3  & $3.0\times10^{5}$ & $1.0\times10^{5}$ &
     $4.9\times10^{-21}$ & $1.5\times10^{3}$ & $2.5\times10^{0}$  &
     $1.8\times10^{36}$ & 13.2 & 6.1 \\
4  & $1.0\times10^{5}$ & $5.0\times10^{4}$ &
     $1.0\times10^{-20}$ & $3.1\times10^{3}$ & $5.3\times10^{0}$  &
     $1.3\times10^{35}$ & 14.0 & 6.2 \\
5  & $5.0\times10^{4}$ & $3.0\times10^{4}$ &
     $2.4\times10^{-20}$ & $7.1\times10^{3}$ & $1.2\times10^{1}$  &
     $3.3\times10^{34}$ & 14.5 & 6.5 \\
6  & $3.0\times10^{4}$ & $1.0\times10^{4}$ &
     $7.7\times10^{-20}$ & $2.3\times10^{4}$ & $3.9\times10^{1}$  &
     $2.8\times10^{34}$ & 14.5 & 7.0 \\
7  & $1.0\times10^{4}$ & $5.0\times10^{3}$ &
     $1.6\times10^{-19}$ & $4.9\times10^{4}$ & $8.4\times10^{1}$  &
     $2.0\times10^{33}$ & 14.1 & 7.4 \\
8  & $5.0\times10^{3}$ & $3.0\times10^{3}$ &
     $3.8\times10^{-19}$ & $1.1\times10^{5}$ & $1.9\times10^{2}$  &
     $5.2\times10^{32}$ & 12.6 & 7.5 \\
9  & $3.0\times10^{3}$ & $1.0\times10^{3}$ &
     $1.3\times10^{-18}$ & $3.8\times10^{5}$ & $6.4\times10^{2}$  &
     $4.5\times10^{32}$ &  9.9 & 7.6 \\
10 & $1.0\times10^{3}$ & $5.0\times10^{2}$ &
     $2.6\times10^{-18}$ & $7.8\times10^{5}$ & $1.3\times10^{3}$  &
     $3.2\times10^{31}$ &  8.8 & 7.6 \\
11 & $5.0\times10^{2}$ & $3.0\times10^{2}$ &
     $6.0\times10^{-18}$ & $1.8\times10^{6}$ & $3.0\times10^{3}$  &
     $8.2\times10^{30}$ &  8.2 & 7.7 \\
12 & $3.0\times10^{2}$ & $1.0\times10^{2}$ &
     $1.9\times10^{-17}$ & $5.8\times10^{6}$ & $9.9\times10^{3}$  &
     $7.0\times10^{30}$ &  8.0 & 7.8 \\
13 & $1.0\times10^{2}$ & $0$               &
     $5.7\times10^{-15}$ & $1.7\times10^{9}$ & $2.9\times10^{6}$  &
     $8.0\times10^{31}$ &  8.1 & 8.0 \\
\end{tabular}
\end{ruledtabular}
\end{table*}

\subsection{Primary Cosmic Ray Input Spectra}
\label{sec:crspectra}

The primary cosmic radiation incident on the modeled cloud represents a full-composition interstellar CR field covering kinetic energies from $1$~GeV\,nuc$^{-1}$ to $1$~PeV\,nuc$^{-1}$, spanning the hadronic interaction regime in which pion production and nuclear spallation dominate the secondary particle output. Six species groups are considered: (i)~protons ($Z=1$, $A=1$), (ii)~alpha particles ($Z=2$, $A=4$), (iii)~carbon ($Z=6$, $A=12$), representative of the CNO group ($3 \leq Z \leq 8$), (iv)~oxygen ($Z=8$, $A=16$), representative of the upper CNO group ($Z=8$), (v)~silicon ($Z=14$, $A=28$), representative of the intermediate-mass group ($9 \leq Z \leq 20$), and (vi)~iron ($Z=26$, $A=56$), representative of the iron-peak group ($21 \leq Z \leq 29$), following and extending the CR inventory adopted by Pilling~\textit{et al.}~\cite{Pilling2022}. Oxygen and silicon are included because they are the dominant contributors to the CR flux in the mass range between the CNO and iron groups, and because their different charge-to-mass ratios ($Z/A = 0.5$ for C, O, and Si alike, compared to $26/56 \approx 0.46$ for Fe) lead to distinct knee cutoff energies and penetration depths in the cloud medium.

The spectral shape and normalization for each species are derived from the local interstellar spectrum (LIS) computed by the \textsc{GalProp-HelMod} framework~\cite{Boschini2020a}, which combines the \textsc{GalProp} code for Galactic CR propagation~\cite{Strong1998} with the \textsc{HelMod} Monte Carlo model for heliospheric transport~\cite{Boschini2018helmod}. This framework uses an iterative maximum-likelihood method that fits \textsc{GalProp}-predicted LIS to AMS-02 measurements up to TV rigidity~\cite{Aguilar2015}, achieving agreement better than 3\% over the rigidity range $0.1$--$10^5$~GV for all nuclear species up to $Z=28$. For oxygen, the absolute normalization and the O/C flux ratio at $\sim\!1$~GeV\,nuc$^{-1}$ are additionally constrained by the HEAO-3 measurement of Engelmann~\textit{et al.}~\cite{Engelmann1990}, which gives O/C $\approx 0.80$ in the GeV/nuc region, consistent with the \textsc{GalProp-HelMod} LIS. For silicon, the normalization is anchored to the AMS-02 silicon spectrum of Aguilar~\textit{et al.}~\cite{Aguilar2020}, yielding Si/C $\approx 0.14$ at $\sim\!10$~GeV\,nuc$^{-1}$.

We restrict the simulated primaries to this set of six primary CR species, i.e., nuclei accelerated directly at Galactic sources, and deliberately exclude the so-called secondary CRs (e.g., $d$, ${}^{3}\mathrm{He}$, Li, Be, B, and the sub-Fe group, $21\lesssim Z\lesssim25$), which are themselves produced by spallation of primary C--Fe nuclei on the interstellar medium during Galactic propagation. Their interstellar abundance is therefore not an independent quantity but is already fixed by the primary abundances and the Galactic grammage ($\sim$5--10~g~cm$^{-2}$) accumulated prior to reaching the local ISM. Injecting these species as additional projectiles on the cloud would effectively apply spallation physics twice, once implicitly in their adopted normalization and again explicitly within the cloud column ($X\approx8.7$~g~cm$^{-2}$), and would risk double-counting the cloud-internal fragment population that we already compute self-consistently from the six primary species (Section~\ref{sec:results}\,B). Moreover, because the secondary-to-primary ratios (e.g., B/C, sub-Fe/Fe) are observationally at the $\sim$10--25\% level relative to already subdominant primaries such as Si and Fe (Table~\ref{tab:cr_params}), their direct contribution to the emergent gamma-ray and neutrino flux, which is dominated at the $\approx96\%$ level by protons and alpha particles alone (Section~\ref{sec:results}\,C), would be negligible at the statistical precision of this work.

Each spectrum is modeled as a double-broken power law with an exponential cutoff at the knee,
\begin{multline}
  \frac{dJ}{dE} = C \left(\frac{E}{E_0}\right)^{-\gamma_1}
  \left[1 + \left(\frac{E}{E_{\mathrm{br,1}}}\right)^{\!
  \frac{\gamma_2 - \gamma_1}{s_1}}\right]^{-s_1} \\
  \times\,\left[1 + \left(\frac{E}{E_{\mathrm{br,2}}}\right)^{\!
  \frac{\gamma_3 - \gamma_2}{s_2}}\right]^{-s_2}
  \exp\!\left(-\frac{E}{E_{\mathrm{cut}}}\right),
  \label{eq:lis}
\end{multline}
where $E$ is the kinetic energy per nucleon, $C$ is the normalization at reference energy $E_0 = 1$~GeV\,nuc$^{-1}$, $\gamma_1$, $\gamma_2$, and $\gamma_3$ are the spectral indices in three successive energy regimes, $E_{\mathrm{br,1}}$ and $E_{\mathrm{br,2}}$ are the two break energies, $s_1$ and $s_2$ are the smoothing parameters, and $E_{\mathrm{cut}}$ is the exponential knee cutoff energy. The spectral parameters for all six species are summarized in Table~\ref{tab:cr_params}.

\begin{figure*}[htbp]
\centering
\includegraphics[width=0.95\textwidth]{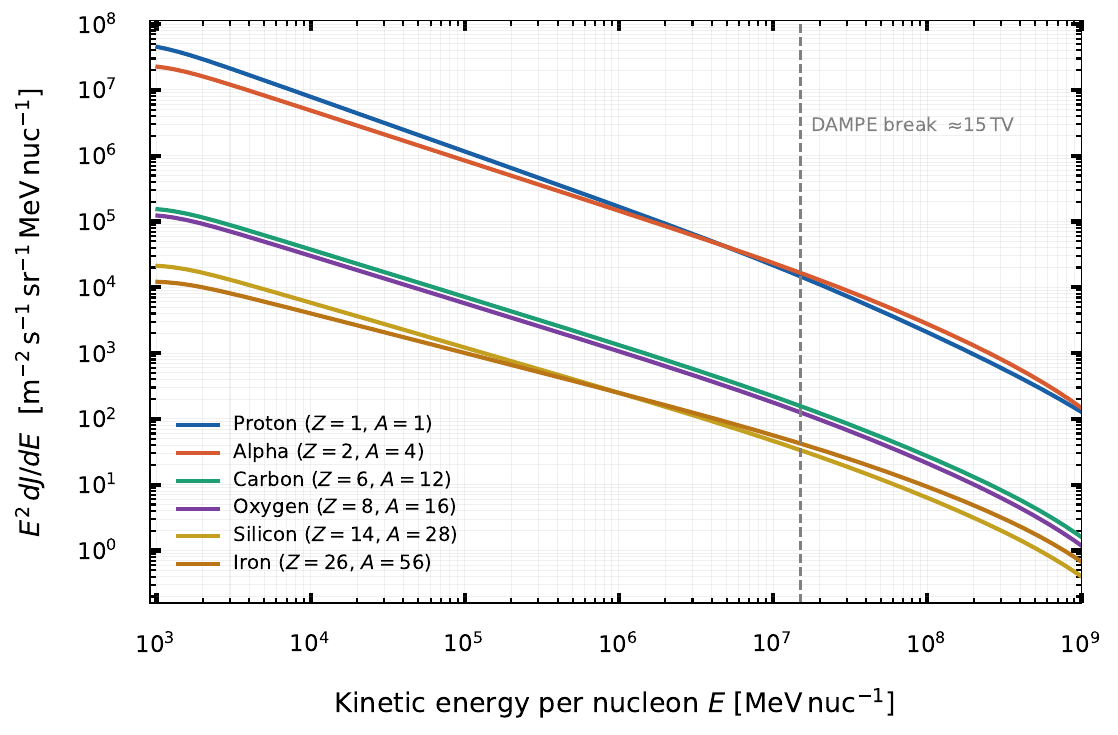}
\caption{Primary cosmic ray input spectra used in the simulation, displayed as $E^{2}\,dJ/dE$ as a function of kinetic energy per nucleon $E$, over the simulation energy range $1$~GeV\,nuc$^{-1}$ to $1$~PeV\,nuc$^{-1}$. Six species are shown: protons (blue), alpha particles (red), carbon (green), oxygen (purple), silicon (brown), and iron (gold). Carbon and oxygen represent the CNO group, with O/C $\approx 0.80$ at the spectral peak consistent with HEAO-3 measurements~\cite{Engelmann1990}; silicon represents the intermediate-mass group, with Si/C $\approx 0.14$ anchored to AMS-02 data~\cite{Aguilar2020}. Spectral shapes follow the double-broken power law of Eq.~\eqref{eq:lis}, parametrized using the \textsc{GalProp-HelMod} local interstellar spectra~\cite{Boschini2020a}, connected to DAMPE~\cite{An2019,Alemanno2021} and CREAM-III~\cite{Yoon2017} toward the knee. The vertical dotted line marks the proton spectral softening at $\approx\!15$~TV measured by DAMPE~\cite{An2019}. All spectra include an exponential knee cutoff rigidity-scaled by $Z/A$, with $R_{\mathrm{knee}} \approx 3$~PV~\cite{Yoon2017}; oxygen and silicon share the same cutoff as carbon at $\approx 1.5$~PeV\,nuc$^{-1}$.}
\label{fig:cr_spectra}
\end{figure*}

The resulting $E^2\,dJ/dE$ spectra for all six species are shown in Figure~\ref{fig:cr_spectra} over the simulation energy range. All six spectra enter the plot near their broad peak in $E^2\,dJ/dE$ at $\sim\!1$--$3$~GeV\,nuc$^{-1}$ and then decline as a power law at higher energies, steepening progressively toward the knee. Protons (blue) carry the highest flux across the bulk of the simulation energy range; alpha particles (red) follow at roughly half the proton $E^2\,dJ/dE$ at the spectral peak near $1$--$3$~GeV\,nuc$^{-1}$. Above $\sim\!5$~TeV\,nuc$^{-1}$, the harder alpha spectral index ($\gamma_2 = 2.76$) combined with the earlier softening of the proton spectrum at the $\approx\!15$~TV DAMPE break causes the alpha $E^2\,dJ/dE$ to marginally exceed the proton value, consistent with the asymmetric spectral breaks measured by DAMPE~\cite{An2019,Alemanno2021}. Carbon (green) and oxygen (purple) are closely grouped, with O/C $\approx 0.80$ consistent with the cosmic abundance ratio~\cite{Engelmann1990, Boschini2020a}. Silicon (brown) lies intermediate between the CNO group and iron, with Si/C $\approx 0.14$ at high energies. Iron (gold) is the most suppressed, lying three to four orders of magnitude below protons at the spectral maximum.

At $\sim\!10^7$~MeV\,nuc$^{-1}$ ($\approx\!15$~TV rigidity), the vertical dashed line marks the spectral softening measured by DAMPE for protons~\cite{An2019}, above which the index steepens from $\gamma_2 \approx 2.83$ to $\gamma_3 \approx 3.10$. The corresponding break for helium occurs at $\approx\!34$~TV~\cite{Alemanno2021} and is incorporated into the alpha parametrization. At higher energies, all six spectra decline steeply and terminate via the exponential cutoff term $\exp(-E/E_{\mathrm{cut}})$, which encodes the knee of the CR spectrum. The knee cutoff energy is rigidity-scaled per species as $E_{\mathrm{cut}}(Z,A) = (Z/A)\,R_{\mathrm{knee}}$, where $R_{\mathrm{knee}} \approx 3$~PV is inferred from CREAM-III, KASCADE-Grande, and IceTop measurements~\cite{Yoon2017}, ensuring that heavier nuclei reach their individual knee at higher total energy per particle. Since oxygen ($Z/A = 0.5$) and silicon ($Z/A = 0.5$) share the same charge-to-mass ratio as carbon, their knee cutoffs in kinetic energy per nucleon are identical: $E_{\mathrm{cut}} \approx 1.5$~PeV\,nuc$^{-1}$. The proton cutoff is $\approx\!3.0$~PeV\,nuc$^{-1}$ and the iron cutoff is $\approx\!1.4$~PeV\,nuc$^{-1}$, so all six species contribute to the simulation over the full nominal range up to $1$~PeV\,nuc$^{-1}$.

The integrated primary LIS intensity over the simulation energy range is given by
\begin{equation}
  \Phi_s^{\rm prim} = \int_{E_{\rm min}}^{E_{\rm max}}
  \frac{dJ_s}{dE}\,dE
  \quad [\mathrm{cm}^{-2}\,\mathrm{s}^{-1}\,\mathrm{sr}^{-1}],
  \label{eq:Phi_prim}
\end{equation}
with $E_{\rm min} = 1$~GeV\,nuc$^{-1}$ and $E_{\rm max} = 1$~PeV\,nuc$^{-1}$. While Eq.~\eqref{eq:lis} already gives the true absolute LIS in physical flux units, it is used in the simulation only to define the shape of the energy distribution from which primaries are sampled: for each species, an equal number of Monte Carlo events ($N_{\rm sim}=10^5$, Section~\ref{sec:emerging}) is generated regardless of that species' real relative abundance, so the simulation itself does not preserve the absolute LIS normalization. As a result, the raw secondary yields recorded by \textsc{Geant4} are intrinsically expressed per simulated primary event rather than per physical cm$^{-2}$\,s$^{-1}$\,sr$^{-1}$. The integrated intensity $\Phi_s^{\rm prim}$ is therefore used in Section~\ref{sec:emerging} as a reweighting factor that restores the correct absolute normalization by rescaling the per-event yield of each species back to its true physical flux. The resulting values are $\Phi^{\rm prim} = 2.656$, $1.430$, $1.016\times10^{-2}$, $8.131\times10^{-3}$, $1.457\times10^{-3}$, and $8.752\times10^{-4}$~cm$^{-2}$\,s$^{-1}$\,sr$^{-1}$ for protons, alpha, carbon, oxygen, silicon, and iron, respectively. The steep decrease with nuclear charge reflects the LIS hierarchy and, once applied as a reweighting factor, ensures that proton and alpha primaries dominate the absolute emerging secondary flux despite being simulated with the same number of events as the rarer heavy species, as discussed in Section~\ref{sec:emerging}.

\begin{table*}[htbp]
\caption{Spectral parameters of the double-broken power-law LIS with exponential knee cutoff, Eq.~\eqref{eq:lis}, for each primary CR species used in the simulation. Normalizations $C$ are given at reference energy $E_0 = 1$~GeV\,nuc$^{-1}$. All break and cutoff energies are in MeV\,nuc$^{-1}$. Spectral shapes are based on the \textsc{GalProp-HelMod} LIS~\cite{Boschini2020a} at low and intermediate energies, connected to DAMPE~\cite{An2019,Alemanno2021} and CREAM-III~\cite{Yoon2017} toward the
knee. The knee cutoff is rigidity-scaled as $E_{\mathrm{cut}}(Z,A) = (Z/A)\,R_{\mathrm{knee}}$ with $R_{\mathrm{knee}} \approx 3$~PV. Oxygen and silicon normalizations are additionally anchored to HEAO-3~\cite{Engelmann1990} and AMS-02~\cite{Aguilar2020} data, respectively.}
\label{tab:cr_params}
\begin{ruledtabular}
\begin{tabular}{lcccccccccc}
Species
  & $C$
  & $\gamma_1$
  & $\gamma_2$
  & $\gamma_3$
  & $E_{\mathrm{br,1}}$
  & $E_{\mathrm{br,2}}$
  & $E_{\mathrm{cut}}$
  & $s_1$
  & $s_2$
  & Ref. \\
  & (m$^{-2}$\,s$^{-1}$\,sr$^{-1}$\,MeV$^{-1}$)
  & & & &
  (MeV\,nuc$^{-1}$) &
  (MeV\,nuc$^{-1}$) &
  (MeV\,nuc$^{-1}$) &
  & & \\
\hline
Proton ($Z=1$, $A=1$)
  & $7.00\times10^{1}$ & 1.60 & 2.83 & 3.10
  & $8.0\times10^{2}$ & $1.5\times10^{7}$ & $3.0\times10^{9}$
  & 0.40 & 0.30 & \cite{Boschini2020a,An2019} \\
Alpha ($Z=2$, $A=4$)
  & $3.20\times10^{1}$ & 1.50 & 2.76 & 3.05
  & $9.0\times10^{2}$ & $3.4\times10^{7}$ & $1.5\times10^{9}$
  & 0.40 & 0.30 & \cite{Boschini2020a,Alemanno2021} \\
Carbon ($Z=6$, $A=12$)
  & $2.10\times10^{-1}$ & 1.55 & 2.72 & 3.00
  & $9.5\times10^{2}$ & $2.0\times10^{7}$ & $1.5\times10^{9}$
  & 0.40 & 0.35 & \cite{Boschini2020a,Boschini2020b} \\
Oxygen ($Z=8$, $A=16$)
  & $1.68\times10^{-1}$ & 1.55 & 2.72 & 3.02
  & $9.5\times10^{2}$ & $2.0\times10^{7}$ & $1.5\times10^{9}$
  & 0.40 & 0.35 & \cite{Boschini2020a,Engelmann1990} \\
Silicon ($Z=14$, $A=28$)
  & $2.80\times10^{-2}$ & 1.52 & 2.68 & 2.97
  & $1.0\times10^{3}$ & $2.5\times10^{7}$ & $1.5\times10^{9}$
  & 0.40 & 0.35 & \cite{Boschini2020a,Aguilar2020} \\
Iron ($Z=26$, $A=56$)
  & $1.60\times10^{-2}$ & 1.50 & 2.60 & 2.90
  & $1.0\times10^{3}$ & $3.0\times10^{7}$ & $1.4\times10^{9}$
  & 0.40 & 0.35 & \cite{Boschini2020a,Boschini2020b} \\
\end{tabular}
\end{ruledtabular}
\end{table*}

\subsection{Angular Emission and Isotropy}
\label{sec:angular}

\begin{figure}[htb]
  \centering
  \includegraphics[width=0.95\columnwidth]{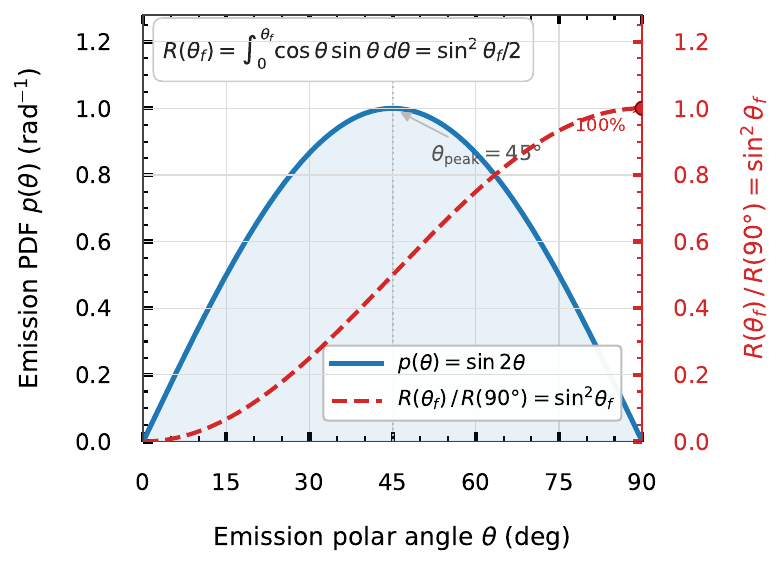}
  \caption{Angular emission distribution of the primary source. Left axis (blue): Lambert cosine-law emission probability density $p(\theta)=\sin 2\theta$ (Eq.~\ref{eq:ptheta}), peaking at $\theta=45^\circ$. Right axis (red dashed): normalised solid-angle fraction $R(\theta_f)/R(90^\circ)=\sin^2\theta_f$ (Eq.~\ref{eq:Rtheta}), reaching unity at $\theta_f=90^\circ$ (filled circle), confirming that the full inward hemisphere is used for all primary events. The inset reproduces Eq.~(\ref{eq:Rtheta}).}
  \label{fig:angular}
\end{figure}

To reproduce the isotropic radiation field of the interstellar medium, primary particles are generated uniformly over the outer spherical surface of the cloud and emitted inward according to the Lambert cosine law \cite{Lambert1760}, with intensity $I(\theta)\propto\cos\theta$ with respect to the inward surface normal, where $\theta\in[0^\circ,90^\circ]$ is the polar angle measured from that normal, which restricts emission to the full inward hemisphere. The resulting marginal emission probability density, obtained by integrating the Lambert intensity $I(\theta)\propto\cos\theta$ over the azimuthal angle, is
\begin{equation}
  p(\theta) = 2\cos\theta\,\sin\theta = \sin 2\theta,
  \label{eq:ptheta}
\end{equation}
which peaks at $\theta=45^\circ$ (Figure~\ref{fig:angular}). A spherical surface emitting with this distribution produces a uniform isotropic radiation field at every interior point of the cloud~\cite{Pazianotto2021}.

The fraction of the full-hemisphere solid angle subtended by a cone of half-angle $\theta_f$ is
\begin{equation}
  \frac{R(\theta_f)}{R(90^\circ)} = \sin^2\theta_f,
  \qquad
  R(\theta_f) = \int_0^{\theta_f}\cos\theta\,\sin\theta\,d\theta
              = \frac{\sin^2\theta_f}{2},
  \label{eq:Rtheta}
\end{equation}
shown on the right axis of Figure~\ref{fig:angular}. Since the full hemisphere ($\theta_f = 90^\circ$, $R/R(90^\circ)=1$) is used for all primary events and all cloud layers, the isotropic irradiation condition is satisfied globally. Statistical uncertainties in the inner layers reflect the natural penetration probability of the primary beam through the cloud column density and are reported with their associated Poisson errors throughout Section~\ref{sec:results}.

\subsection{Physics Configuration}
\label{sec:physics}

The \textsc{Geant4} physics configuration is constructed modularly from validated reference physics constructors suited to the energy range of galactic cosmic rays (1~GeV--1~PeV per nucleon) interacting with the H$_2$+C composition of the molecular cloud.

\subsubsection*{Hadronic elastic scattering}

Elastic scattering of all hadrons is handled by \texttt{G4HadronElasticPhysics}, which provides the standard parameterization of elastic cross sections across the full energy range of interest. The high-precision neutron extension (\texttt{\_HP}), which activates the ENDF/B-VII.1 evaluated data library below 20~MeV, is not employed here because the sub-20~MeV neutron cross sections are not relevant to the multi-messenger observables, gamma-ray and neutrino fluxes, whose dominant production channels operate at GeV--TeV energies.

\subsubsection*{Hadronic inelastic interactions}

Inelastic interactions of nucleons, pions, and kaons are governed by \texttt{G4HadronPhysicsQGSP\_BIC}, which combines three complementary models across the full kinematic range of the Galactic cosmic-ray spectrum. Below $\sim\!9.9$~GeV, the Binary Intranuclear Cascade (BIC) model propagates each nucleon through the target nucleus via explicit
two-body collisions on a mean-field nuclear potential, providing accurate pion multiplicities and residual-nucleus excitation energies in the sub-10~GeV regime that constitutes the bulk of the GalProp-HelMod LIS flux~\cite{Boschini2020a}. In the transition region $\sim\!3$--25~GeV, the Fritiof string model (FTF) describes string fragmentation and diffractive dissociation, while above $\sim\!12$~GeV, the Quark-Gluon String (QGS) model extends the description to 1~PeV, correctly scaling inelastic cross sections and secondary multiplicities into the ultra-high-energy regime accessed by the heavy CR groups (C, Fe) considered here. This combination is preferred over \texttt{FTFP\_BERT} in simulations that also register \texttt{G4IonINCLXXPhysics} because the Bertini cascade (BERT) registers its own model for light ions ($d$, $t$, $\alpha$) in the 1--6~GeV/nucleon range, silently overriding INCL++ for those projectiles; \texttt{QGSP\_BIC} leaves the ion energy range entirely to INCL++, avoiding this conflict.

\subsubsection*{Ion physics}

Ion elastic scattering is provided by \texttt{G4IonElasticPhysics} via the Glauber-Gribov framework, which correctly describes nucleus-nucleus total and elastic cross sections across all CR nuclear species. Ion inelastic reactions are governed by \texttt{G4IonINCLXXPhysics}, which activates the Li\`ege Intranuclear Cascade model (INCL++)~\cite{Mancusi2014} for projectile nuclei up to $\sim\!3$~GeV/nucleon; above this threshold, control passes seamlessly to the QGS/FTF models from \texttt{QGSP\_BIC}, ensuring complete coverage of the 1~GeV/nuc--1~PeV/nuc range without kinematic gaps.

INCL++ is essential for the multi-messenger goals of this work because it correctly resolves the nuclear spallation cascade that follows ${}^{4}\mathrm{He}$, ${}^{12}\mathrm{C}$, and ${}^{56}\mathrm{Fe}$ collisions on the H$_2$+C target. Proton and neutron knockout reactions of the form $p/\mathrm{He}/\mathrm{C}/\mathrm{Fe} + \mathrm{H}_2 \to p + n + X$ produce evaporation neutrons that subsequently undergo radiative capture on hydrogen, $n + \mathrm{H} \to d + \gamma$ (2.223~MeV), generating the strongest diffuse gamma-ray line expected from CR-irradiated molecular gas. Spallation of ${}^{12}\mathrm{C}$ and ${}^{56}\mathrm{Fe}$ produces light nuclear fragments,
$\mathrm{C} + \mathrm{H}_2 \to {}^{7}\mathrm{Li},\,{}^{7}\mathrm{Be},\,
{}^{10,11}\mathrm{B} + X$
and
$\mathrm{Fe} + \mathrm{H}_2 \to \mathrm{Cr},\,\mathrm{Mn},\,\mathrm{V}
+ X$,
which feed the radioactive decay chains described below. Nuclear de-excitation following inelastic scattering produces the astrophysically prominent 4.438~MeV line from
$p + {}^{12}\mathrm{C} \to {}^{12}\mathrm{C}^{*} \to {}^{12}\mathrm{C} + \gamma$ and the 6.13~MeV line from $\alpha + {}^{12}\mathrm{C} \to {}^{16}\mathrm{O}^{*} \to
{}^{16}\mathrm{O} + \gamma$~\cite{Ramaty1979}. Finally, pion production becomes the dominant channel above $\sim\!300$~MeV/nucleon, with $\langle N_\pi \rangle \simeq 1$--3 pions per inelastic collision at 1~GeV scaling logarithmically with energy; these pions initiate the
decay chains that are the primary source of the gamma-ray and neutrino signals discussed in Section~\ref{sec:results}.

\subsubsection*{Photonuclear reactions}

Photo-nuclear reactions are enabled through the custom \texttt{GammaNuclearPhysics} constructor. These contribute to secondary particle production in the dense inner layers ($\rho \gtrsim 10^{-18}$~g~cm$^{-3}$, layers 9--13), where the gamma-ray flux generated by earlier cascade steps is intense enough to drive photodisintegration reactions on the cloud nuclei.

\subsubsection*{Electromagnetic physics}

Electromagnetic processes for charged particles and photons, including ionization, Bremsstrahlung, pair production, and Compton scattering, are handled by a custom \texttt{ElectromagneticPhysics} constructor based on \texttt{G4EmStandardPhysics}, the recommended option for high-energy applications~\cite{Geant4Collab2023}. An absolute lower threshold of 1~keV is imposed on electron and positron tracking via \texttt{SetLowestElectronEnergy}. This prevents the generation of sub-eV delta electrons with ranges exceeding $10^{15}$~cm in the outermost cloud layers ($\rho \sim 6.5 \times 10^{-22}$~g~cm$^{-3}$), where a standard 1~mm range cut maps to a kinetic energy threshold effectively at zero.

\subsubsection*{Decays and radioactive chains}

Particle decays are managed by \texttt{G4DecayPhysics} together with \texttt{G4RadioactiveDecayPhysics}, jointly ensuring that the complete multi-messenger production chains are propagated through the simulation. The charged-pion chain,
\begin{equation}
  \pi^{\pm} \;\to\; \mu^{\pm} + \nu_\mu\,(\bar{\nu}_\mu)
            \;\to\; e^{\pm} + \nu_e\,(\bar{\nu}_e)
                  + \nu_\mu + \bar{\nu}_\mu \,,
  \label{eq:pion_decay}
\end{equation}
is the principal source of the muon-neutrino flux, while the neutral-pion decay
\begin{equation}
  \pi^{0} \;\to\; \gamma + \gamma
  \qquad (E_\gamma \approx m_{\pi^0}/2 \approx 67.5~\text{MeV}),
  \label{eq:pi0_decay}
\end{equation}
produces the hadronic gamma-ray continuum above $\sim\!100$~MeV, which is the dominant high-energy signal of CR-irradiated gas. The beta decays of spallation products from ${}^{12}\mathrm{C}$ and ${}^{56}\mathrm{Fe}$ primaries contribute an additional low-energy neutrino component. Specifically, ${}^{12}\mathrm{B} \to {}^{12}\mathrm{C} + e^{-} + \bar{\nu}_e$ ($E_{\nu,\mathrm{max}} \approx 13.4$~MeV) and ${}^{8}\mathrm{B} \to {}^{8}\mathrm{Be} + e^{+} + \nu_e$ ($E_{\nu,\mathrm{max}} \approx 14.0$~MeV) produce neutrinos in the 10--15~MeV range, while the beta-plus decay of longer-lived spallation products such as ${}^{11}\mathrm{C}$ ($t_{1/2} = 20$~min) and ${}^{13}\mathrm{N}$ ($t_{1/2} = 10$~min) generates positrons that
annihilate in flight, producing the 511~keV line, $e^{+} + e^{-} \to 2\gamma$, which is a diagnostic of positron-rich environments. To prevent long-lived cosmogenic isotopes such as
${}^{14}$C ($t_{1/2} = 5730$~yr) and ${}^{10}$Be ($t_{1/2} = 1.4 \times 10^{6}$~yr) from consuming CPU time with no contribution to the prompt signals of interest, a half-life threshold of 1~ns is imposed via \texttt{G4NuclideTable::SetThresholdOfHalfLife}; nuclei with longer half-lives are terminated at production.

\subsection{Secondary Observable Scoring}
\label{sec:scoring}

\begin{figure*}[t]
    \centering
    \includegraphics[width=0.85\textwidth]{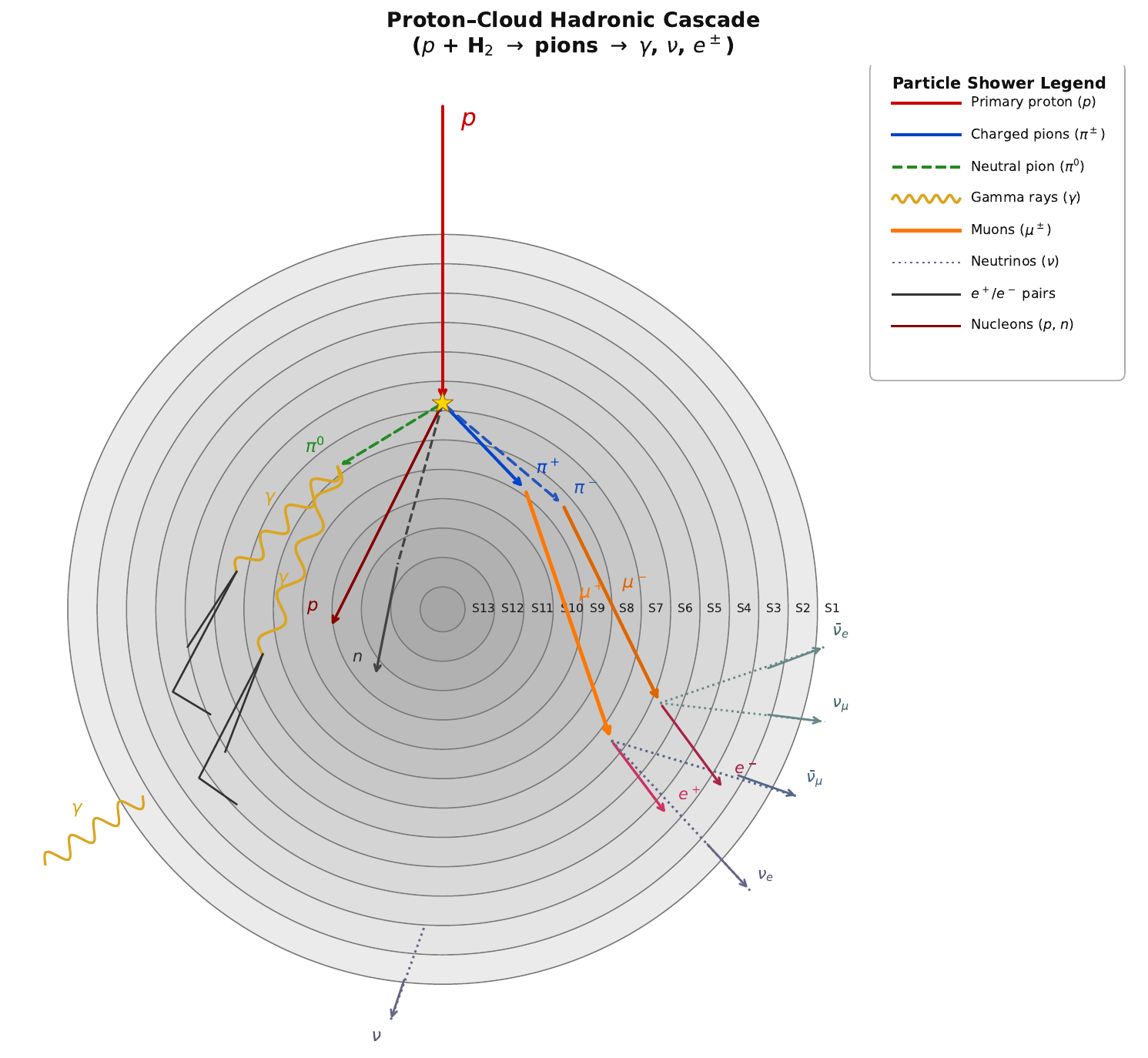}
    \caption{Schematic representation of a proton-induced particle cascade in the 13-layer spherical molecular cloud model of \citet{Pazianotto2021}. Concentric rings S1--S13 denote the spherical shells from outermost ($R_{\rm out} = 9.4\times10^{5}$~au, $\rho \simeq 6.5\times10^{-22}$~g~cm$^{-3}$) to the central core (S13, $R < 10^{2}$~au, $\rho \simeq 5.7\times10^{-15}$~g~cm$^{-3}$); the progressive darkening reflects the monotonically increasing gas density. A primary proton (red solid) enters from the top and
    undergoes an inelastic hadronic collision at the marked vertex, producing neutral pions ($\pi^{0}$, green dashed) that decay immediately into gamma-ray pairs ($\gamma$, yellow wavy), and charged pions ($\pi^{\pm}$, blue solid) that decay into muons ($\mu$, orange solid). The gamma rays initiate electromagnetic sub-showers through pair production ($e^{+}/e^{-}$, thin black lines), while the muons penetrate deep into the cloud before decaying into electrons and neutrinos ($\nu$, grey dotted). Secondary nucleons ($p$, $n$) recoiling from the hadronic vertex are also shown. Neutrinos exit the cloud essentially unattenuated, constituting the primary neutrino multi-messenger signal modelled in this work.}
    \label{fig:cascade_proton}
\end{figure*}

\begin{figure*}[t]
    \centering
    \includegraphics[width=0.95\textwidth]{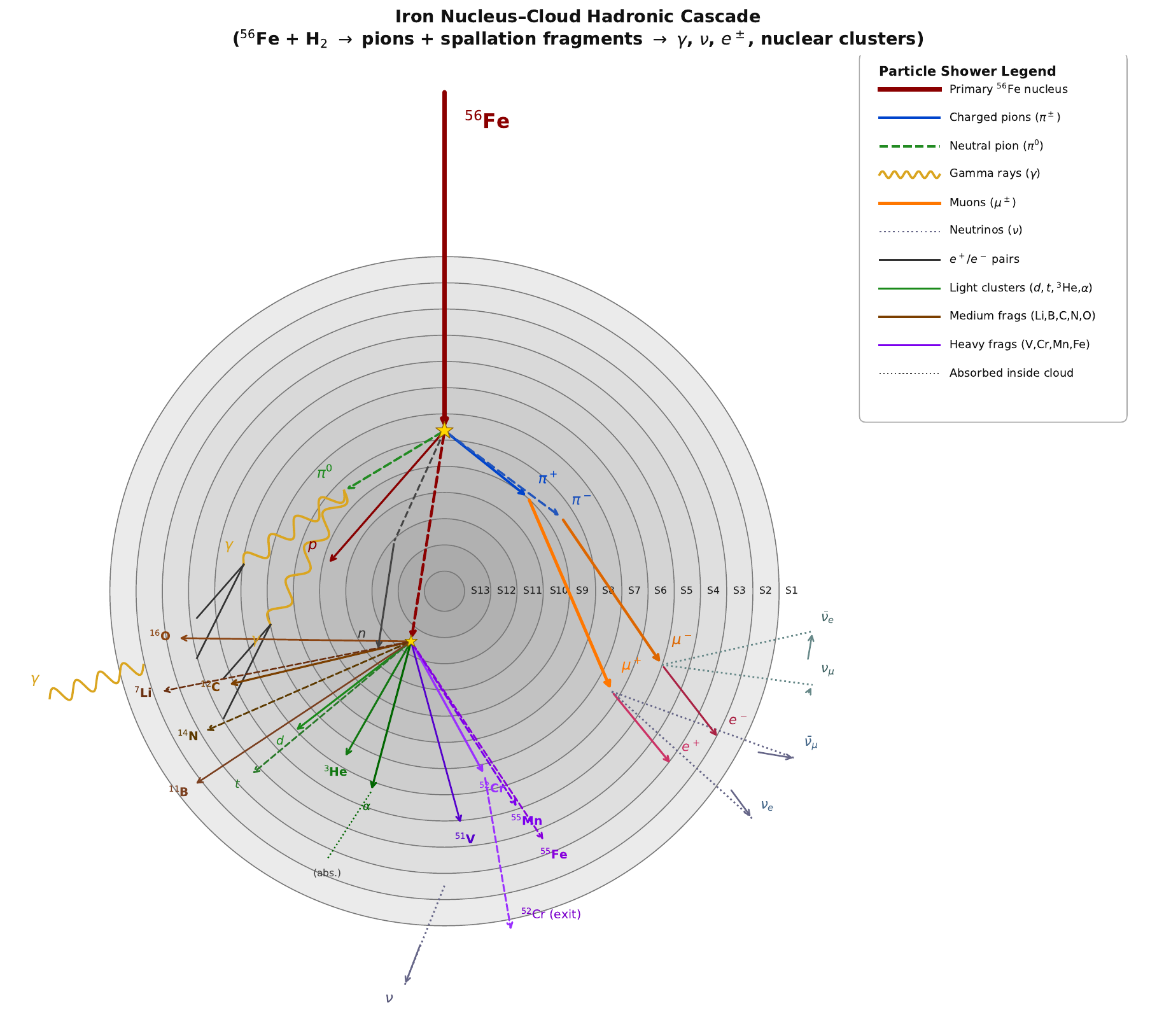}
    \caption{Same as Figure~\ref{fig:cascade_proton} but for a primary $^{56}$Fe nucleus. Two successive hadronic interaction vertices are shown, reflecting the shorter inelastic mean free path of iron relative to protons ($\lambda_{I} \approx 1.6$~g~cm$^{-2}$ vs. $\sim72$~g~cm$^{-2}$ in H$_{2}$). In addition to the pion and muon decay chains common to all primaries, the $^{56}$Fe projectile undergoes nuclear spallation, producing three groups of secondary nuclear fragments: light clusters ($d$, $t$, $^{3}$He, $\alpha$, green tones), medium-mass isotopes (Li, B, C, N, O, brown tones) arising from
    multi-nucleon removal reactions, and heavy near-projectile residues (V, Cr, Mn, Fe isotopes, purple tones) produced by peripheral single- or few-nucleon stripping. Fragments indicated as absorbed (dotted continuation are stopped within the cloud before reaching S1, while more penetrating species such as $^{52}$Cr (dashed) emerge from the outer boundary and contribute to the secondary CR flux. The rich nuclear fragment inventory is a distinctive signature of heavy CR primaries and is absent for proton and alpha projectiles.}
    \label{fig:cascade_iron}
\end{figure*}

Figures~\ref{fig:cascade_proton} and \ref{fig:cascade_iron} illustrate schematically the development of cosmic-ray-induced particle cascades within the 13-layer spherical molecular cloud model adopted in this work, for a primary proton and a primary $^{56}$Fe nucleus, respectively. In both cases, the primary nucleus enters the outermost shell (S1) and undergoes an inelastic hadronic collision in the intermediate layers, producing both neutral and
charged pions at the interaction vertex. The neutral pion ($\pi^{0}$, green dashed) decays promptly into two gamma rays ($\gamma$, yellow wavy lines), which initiate electromagnetic sub-showers via pair production ($e^{+}/e^{-}$, thin black lines) that develop toward the cloud center. The charged pions ($\pi^{\pm}$, blue) propagate inward through several shells
before decaying into muons ($\mu$, orange), which penetrate deep into the cloud due to their reduced cross section for hadronic interactions and their relatively long lifetime. The muons eventually decay into electrons and neutrinos ($\nu$, gray dotted lines), with the latter free-streaming through the remaining shells and emerging from the cloud essentially unattenuated.
The progressive darkening of the concentric rings from the outermost shell (S1) to the innermost core (S13) reflects the monotonically increasing gas density of the model, spanning six orders of magnitude from $\rho \simeq 6.5 \times 10^{-22}$~g~cm$^{-3}$ in S1 to $\rho \simeq 5.7 \times 10^{-15}$~g~cm$^{-3}$ in S13 \citep{Pazianotto2021}.

The iron case (Figure~\ref{fig:cascade_iron}) exhibits a qualitatively richer secondary inventory relative to the proton case. In addition to the pion decay chains common to all primary species, the $^{56}$Fe nucleus undergoes successive nuclear spallation reactions at two interaction vertices, producing three distinct groups of nuclear fragments that are absent for proton primaries: light clusters ($d$, $t$, $^{3}$He, $\alpha$), medium-mass fragments (Li, B, C, N, O isotopes arising from multi-nucleon removal), and heavy near-projectile residues (V, Cr, Mn, Fe isotopes from peripheral single- or few-nucleon stripping). Some of these fragments are absorbed in the dense inner shells, while the most penetrating species, those with large inelastic mean free paths relative to the remaining column density, emerge from the S1 boundary and contribute to the secondary CR flux outside the cloud. This geometry motivates the three complementary scoring observables described below: per-layer secondary production rates, per-layer energy deposition profiles, and the differential spectra of particles emerging from the outer boundary of S1.

For each primary CR species and each spherical shell layer, we record the complete secondary particle spectra of all stable and quasi-stable particles produced within the simulation volume. The scored species encompass the full inventory of particles relevant to multi-messenger astrophysics: protons ($p$), alpha particles ($\alpha$), electrons ($e^{-}$), positrons ($e^{+}$), muons ($\mu^{\pm}$), photons ($\gamma$), electron neutrinos and antineutrinos
($\nu_{e}$, $\bar{\nu}_{e}$), muon neutrinos and antineutrinos ($\nu_{\mu}$, $\bar{\nu}_{\mu}$), deuterons ($d$), tritons ($t$), charged and neutral pions ($\pi^{\pm}$, $\pi^{0}$), and kaons ($K^{\pm}$, $K^{0}$). Nuclear spallation fragments from medium and heavy CR primaries, including $^{6,7}$Li, $^{7,9}$Be, $^{10,11}$B, and heavier isotopes produced by ${}^{12}\mathrm{C}$ and ${}^{56}\mathrm{Fe}$ fragmentation, are also recorded with their full nuclear identity (charge $Z$, mass number $A$, and kinetic energy per nucleon $E_{\rm kin}/A$), allowing the secondary CR composition emerging from the cloud to be characterized independently of post-processing assumptions.

Three complementary observables are extracted from the simulation. First, the particle production rate per layer quantifies how many secondary particles of each species are created within each spherical shell as a function of the primary CR type and energy, providing information on where in the cloud the hadronic and electromagnetic cascades develop and which layers act as the dominant sources of secondary radiation. Second, the energy deposited per unit mass (in MeV~g$^{-1}$~s$^{-1}$) in each layer is scored separately for primary and secondary particles, as well as for their sum, so that the relative contributions of the incident CR
beam and the cascade it generates to the local heating rate can be disentangled. This decomposition is important because, in the outer low-density layers, the primary beam dominates the energy budget, while in the dense inner layers, the secondary cascade, carried principally by
electrons, positrons, and low-energy protons produced in hadronic interactions, becomes the dominant heating agent. The scored energy deposition profiles serve as a cross-check against the results of Pazianotto~\textit{et al.}~\cite{Pazianotto2021} and Pilling~\textit{et al.}~\cite{Pilling2022} for the proton and alpha primary groups and extend those results to the ${}^{12}\mathrm{C}$, ${}^{16}\mathrm{O}$, ${}^{28}\mathrm{Si}$, and ${}^{56}\mathrm{Fe}$
groups. Third, the differential physical flux $d\Phi_X/dE$ of all secondary species crossing the outer boundary of layer~1 in the outward direction is recorded, representing the flux of particles emerging from the cloud as a whole. These emergent spectra are converted to physical flux units (cm$^{-2}$~s$^{-1}$~sr$^{-1}$~MeV$^{-1}$ for all stable and quasi-stable secondary species, encompassing gamma rays, all four neutrino flavors, electrons, positrons, secondary nucleons, light nuclear clusters, and heavy ion fragments) by weighting each primary species contribution by the corresponding interstellar differential intensity from the \textsc{GalProp-HelMod} local interstellar spectra~\cite{Boschini2020a} and integrating over the solid angle subtended by the spherical cloud. The resulting multi-messenger fluxes of gamma rays, neutrinos, and secondary particles constitute the principal predictions of this work and provide a theoretical baseline for future comparisons with Fermi-LAT~\cite{atwood2009fermi} and LHAASO~\cite{LHAASO2023} observations of molecular cloud regions, as well as with the sensitivity projections of next-generation neutrino facilities such as IceCube-Gen2~\cite{abbasi2021icecubegen2} and KM3NeT/ARCA~\cite{adrianmartinez2016km3net}.

Neutrinos are tracked directly within \textsc{Geant4} as products of the $\pi^{\pm}$ and $\mu^{\pm}$ decay chains described in Section~\ref{sec:physics}, without applying analytical approximations to the decay kinematics. This is important because the neutrino energy
distribution in the lab frame depends on the Lorentz boost of the parent meson or muon at the moment of decay, which, in turn, depends on the residual kinetic energy after propagation through the cloud medium. Treating the full transport self-consistently ensures that the energy
degradation of pions and muons in the dense inner layers ($\rho \gtrsim 10^{-18}$~g~cm$^{-3}$, layers~9--13) is correctly reflected in the emergent neutrino spectra.

For all primary species considered in this work, $10^{5}$ events per species are simulated, yielding statistical uncertainties below $10\%$ for all scored species in the outer layers (layers~1--6), where the primary flux has not yet been significantly attenuated and where the dominant contribution to the emergent gamma-ray and neutrino signals originates. In the inner layers (layers~9--13), where statistics are limited by the small solid angle subtended by each layer boundary relative to the isotropic source sphere, results are reported with their
associated uncertainties and interpreted accordingly.

\section{Results and Discussions}
\label{sec:results}

We present \textsc{Geant4} Monte Carlo results for six primary CR species, protons, alpha particles, ${}^{12}\mathrm{C}$, ${}^{16}\mathrm{O}$, ${}^{28}\mathrm{Si}$, and ${}^{56}\mathrm{Fe}$ nuclei, propagating through the 13-layer spherical molecular cloud model of \citet{Pazianotto2021} with \textsc{GalProp-HelMod} local interstellar spectra~\citep{Boschini2020a}. The discussion is structured around three observables. First, we examine radial energy deposition profiles (MeV~g$^{-1}$~s$^{-1}$) decomposed into primary and secondary contributions, showing how the heating budget transitions from primary-beam dominated in the outer low-density shells (layer~1--layer~6) to secondary-cascade dominated in the dense inner shells (layer~9--layer~13), where electrons, positrons, and low-energy protons
from hadronic collisions become the principal agents. Second, we analyze per-layer secondary production rates, which map where in the cloud the hadronic cascade and pion production develop as a function of primary species. Third, we present the differential physical flux $d\Phi_X/dE$
of all stable and quasi-stable particles emerging from the outer boundary of layer~1, encompassing the full multi-messenger inventory of the cloud: the gamma-ray flux from $\pi^{0} \to \gamma + \gamma$ decay; the neutrino fluxes in the $\nu_{\mu}$, $\bar{\nu}_{\mu}$, $\nu_{e}$, and $\bar{\nu}_{e}$ channels from the $\pi^{\pm} \to \mu^{\pm} +
\nu_\mu\,(\bar{\nu}_\mu) \to e^{\pm} + \nu_e\,(\bar{\nu}_e) + \nu_\mu + \bar{\nu}_\mu$ decay chain; the hadronic component comprising secondary protons, neutrons, light nuclear clusters, and spallation fragments produced in inelastic nuclear collisions; and the leptonic continuum of
electrons and positrons generated by electromagnetic sub-showers and muon decay.

% ============================================================
%  Section: Energy Deposition per Layer
% ============================================================

\subsection{Energy Deposition per Layer}
\label{sec:edep}

\begin{figure*}[htb]
  \centering
  \includegraphics[width=0.90\textwidth]{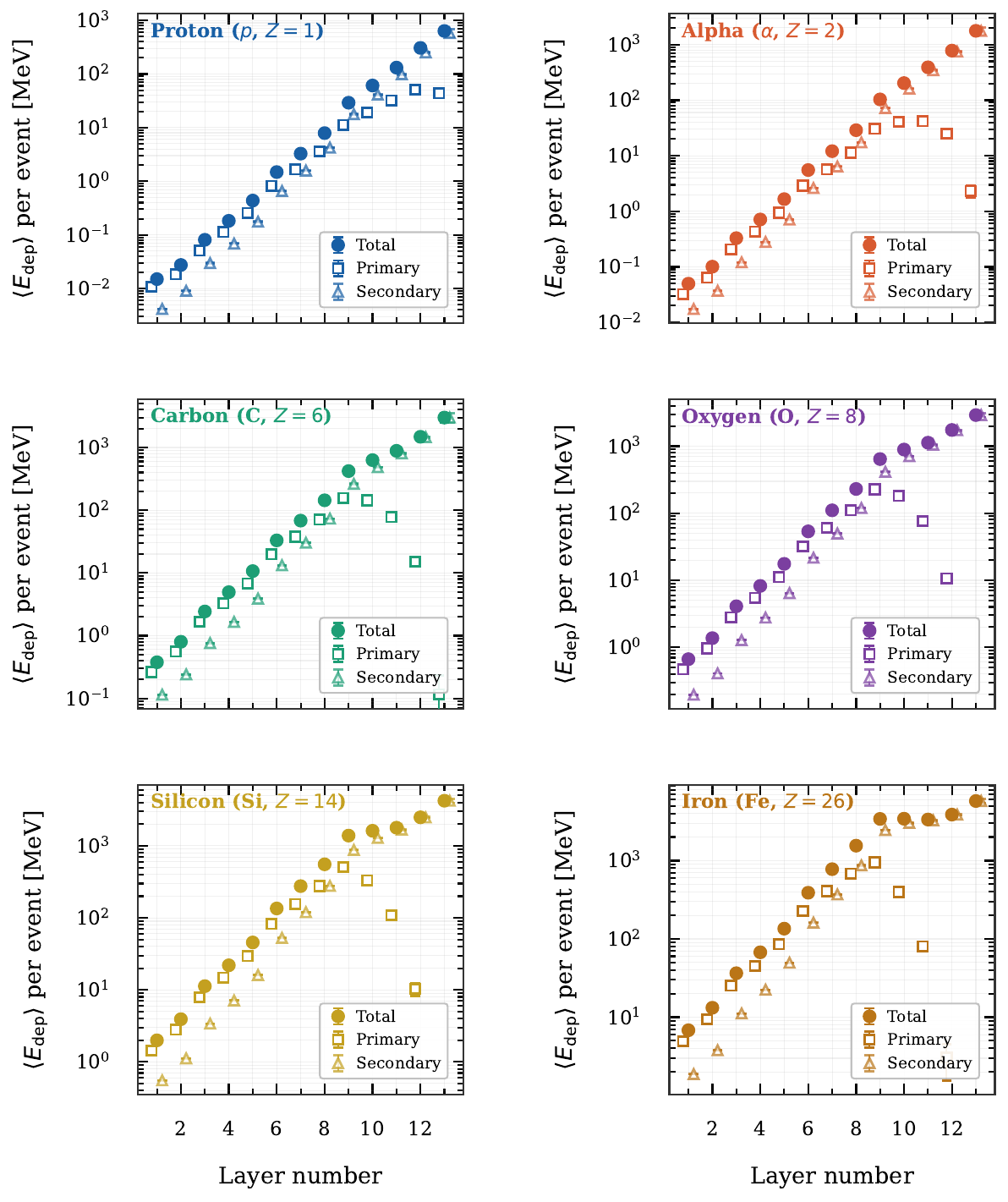}
  \caption{Mean kinetic energy deposited per primary event in each of the 13 spherical shells of the molecular cloud model, for all six CR
  species: proton (top left), alpha (top right), carbon (middle left), oxygen (middle right), silicon (bottom left), and iron (bottom right), simulated with the \textsc{GalProp-HelMod} local interstellar spectra~\citep{Boschini2020a}. Filled circles show the total deposited energy; open squares the primary contribution; semi-transparent triangles the secondary (cascade) contribution. All three components are conditioned on events with non-zero total deposition in each layer, ensuring $\langle E_{\rm dep}^{\rm tot}\rangle = \langle E_{\rm dep}^{\rm pri}\rangle + \langle E_{\rm dep}^{\rm sec}\rangle$. Error bars are the standard error of the mean. The layer number increases from the outermost shell (layer~1, $\rho \simeq 6.5\times10^{-22}$~g~cm$^{-3}$) to the dense core (layer~13, $\rho \simeq 5.7\times10^{-15}$~g~cm$^{-3}$), following the 13-layer model of \citet{Pazianotto2021}. The secondary contribution overtakes the primary at layer~7 for alpha particles and at layer~8 for all other species; at layer~13, the secondary cascade accounts for $\approx92\%$ of the total for protons and essentially $100\%$ for all heavier nuclei.}
  \label{fig:edep}
\end{figure*}

Figure~\ref{fig:edep} shows the mean kinetic energy deposited per primary event in each of the 13 spherical shells of the cloud model, separately for the total, primary, and secondary contributions for all six CR species: proton, alpha, carbon, oxygen, silicon, and iron.
Table~\ref{tab:edep} lists the corresponding numerical values along with their standard errors of the mean (SEM) for every layer and every species.

A key methodological point concerning Figure~\ref{fig:edep} and Table~\ref{tab:edep} deserves clarification, since the additive relation $\langle E_{\rm dep}^{\rm tot}\rangle = \langle E_{\rm dep}^{\rm pri}\rangle + \langle E_{\rm dep}^{\rm sec}\rangle$ is not automatic once averages are taken over a finite sample. At each layer, only a subset of the $10^5$ simulated primaries actually deposits energy there; for deep layers reached by very few events, this subset is small and energetically atypical. The question is, therefore, which events should enter the average when computing the primary and secondary mean energies separately.

We define $\langle E_{\rm dep}^{\rm pri}\rangle$ and $\langle E_{\rm dep}^{\rm sec}\rangle$ at a given layer by averaging both quantities over the same event subset: those events for which the total deposited energy in that layer is non-zero. With this common conditioning, the two averages add up to the total mean by construction, $\langle E_{\rm dep}^{\rm tot}\rangle = \langle E_{\rm dep}^{\rm pri}\rangle + \langle E_{\rm dep}^{\rm sec}\rangle$, at every layer and for every species.

The alternative, seemingly natural choice, namely conditioning each component independently on the events for which that particular component is non-zero, breaks this additivity and can produce a strongly biased primary mean. The reason is that the primary-only condition selects an extremely small and unrepresentative sample at depth: only the rare, very high-energy primaries that survive several mean free paths reach the innermost layers at all. For example, for iron at layer~12, only 6 of the $\sim\!10^5$ simulated events have a non-zero primary deposit, yet those same 6 events happen to carry $\sim\!12.7$~TeV each in total deposited energy. Averaging the primary contribution over only these 6 outlier events, instead of over the full set of events that deposit energy in the layer, inflates the inferred primary mean well above the total mean, an unphysical result. Conditioning both the primary and secondary averages on the common, total-deposition event mask, as adopted throughout this work, avoids this artifact and guarantees a physically consistent decomposition at every layer.

The results reveal a consistent picture across all species: the mean deposited energy increases monotonically with layer number, spanning roughly four to five orders of magnitude from the outermost shell (layer~1, $\rho \simeq 6.5\times10^{-22}$~g~cm$^{-3}$) to the dense core (layer~13, $\rho \simeq 5.7\times10^{-15}$~g~cm$^{-3}$), reflecting the steep density gradient of the 13-layer Bonnor--Ebert model adopted following \citet{Pazianotto2021}. Statistical uncertainties remain below $\sim\!2\%$ for layers~1 through~12 across all species and increase to $6$--$17\%$ in layer~13, where only a small fraction of the primary flux penetrates.

The absolute scale of energy deposition strongly correlates with the nuclear charge. At layer~1, the mean deposited energy per event increases from $\langle E_{\rm dep}\rangle \approx 1.50\times10^{-2}$~MeV for protons to $4.98\times10^{-2}$~MeV for alpha particles,
$3.77\times10^{-1}$~MeV for carbon, $6.64\times10^{-1}$~MeV for oxygen, $1.99$~MeV for silicon, and $6.82$~MeV for iron, representing a factor of $\sim\!456$ between the lightest and heaviest species. This scaling is broadly consistent with the $Z^2$-dependence of the electronic stopping
power in the Bethe--Bloch regime: the ordering of carbon $<$ oxygen follows the expected ratio $(Z_{\rm O}/Z_{\rm C})^2 = (8/6)^2 \approx 1.78$ (observed: 1.76), and the silicon-to-oxygen ratio of $\approx3.0$ agrees with $(Z_{\rm Si}/Z_{\rm O})^2 = (14/8)^2 \approx 3.06$. The
iron-to-proton ratio of $\sim\!456$ is somewhat below the pure $Z^2$ expectation of $676$ because the iron spectrum sampled from the \textsc{GalProp-HelMod} LIS~\citep{Boschini2020a} extends to lower rigidities, where the $\beta^{-2}$ factor of the Bethe--Bloch formula further boosts the stopping power relative to protons at the same kinetic energy per nucleon~\citep{Pazianotto2021}. These results extend the $Z^2$ scaling previously demonstrated for protons and alpha particles by \citet{Pazianotto2021} to the full nuclear composition and are consistent with the multi-species results of \citet{Torres2025} for the Perseus giant molecular cloud and \citet{Pilling2022} for a molecular clump geometry.

The relative importance of the primary and secondary contributions evolves with depth in a species-dependent manner. With the consistent conditioning described above, the secondary contribution overtakes the primary at layer~8 for protons, layer~7 for alpha particles, and layer~8 for carbon, oxygen, silicon, and iron. This earlier crossover for alpha particles relative to protons is consistent with the findings of \citet{Pazianotto2021}: alpha primaries are more efficiently absorbed by the cloud material, so their secondary cascade builds up more rapidly. In the innermost layer (layer~13), the secondary contribution accounts for $\approx92\%$ of the total for protons, $\approx99\%$ for alpha particles, and essentially $100\%$ for carbon, oxygen, silicon, and iron; the primary beam is fully attenuated or undergoes catastrophic nuclear fragmentation before reaching the core for all nuclear species.

The fraction of primary events that deposit energy in layer~13 increases monotonically from $1.60\%$ for protons to $8.08\%$ for iron (Table~\ref{tab:edep}, footnote~$a$), reflecting the larger nuclear interaction cross sections of the heavier primaries. Iron interacts inelastically with a mean free path of $\lambda_I \approx 1.6$~g~cm$^{-2}$ in molecular hydrogen~\citep{Tripathi1999, Torres2025}, compared to $\sim\!72$~g~cm$^{-2}$ for protons, so iron deposits energy across a much larger fraction of the cloud's total column density of $X \approx 8.7$~g~cm$^{-2}$. For events that do reach layer~13, the mean total deposited energy there is $\approx634$~MeV for protons, $\approx1.77$~TeV for alpha particles, $\approx3.00$~TeV for carbon, $\approx2.92$~TeV for oxygen, $\approx4.23$~TeV for silicon, and $\approx5.77$~TeV for iron. The steeper rise of deposited energy with depth for protons and alpha particles compared to the heavier nuclei reflects the fact that lighter primaries must be near the Bragg peak when they finally reach the innermost layers, while heavier nuclei can arrive at layer~13 at GeV/nucleon energies where the stopping power per nucleon is lower, but the total $Z^2$ contribution remains large~\citep{Pilling2022, Torres2025}. These energy deposition profiles serve as direct input to the ionization rate and cloud temperature model~\citep{Goldsmith2001, Pazianotto2021} and extend the proton and alpha results of \citet{Pazianotto2021} to the full nuclear composition of the Galactic CR spectrum.

%── Table ──────────────────────────────────────────────────────────────────────
\begin{table*}[htbp]
\caption{Mean kinetic energy deposited per primary event $\langle E_{\rm dep}\rangle$ (total contribution) in each of the 13 spherical shells of the molecular cloud model, for all six primary CR species. Values are in MeV; uncertainties are the standard error of the
mean (SEM $= \sigma/\sqrt{N}$), computed by conditioning all components on events with non-zero total deposition in that layer. The fraction $f_1$ of primary events depositing energy in layer~1 is listed in the species header; fractions for layer~13 are given in footnote~$a$. All simulations used $\sim\!10^5$ primary events sampled from the \textsc{GalProp-HelMod} local interstellar spectrum~\citep{Boschini2020a}.}
\label{tab:edep}
\noindent\resizebox{\textwidth}{!}{%
\renewcommand{\arraystretch}{1.4}%
\begin{ruledtabular}
\begin{tabular}{c *{3}{c}}
\multicolumn{1}{c}{Layer} &
\multicolumn{3}{c}{\textbf{$\langle E_{\rm dep}\rangle$ [MeV]}} \\
\cline{2-4}
 & \multicolumn{1}{c}{\textbf{Proton ($Z\!=\!1$)}}
 & \multicolumn{1}{c}{\textbf{Alpha ($Z\!=\!2$)}}
 & \multicolumn{1}{c}{\textbf{Carbon ($Z\!=\!6$)}} \\
 & \multicolumn{1}{c}{$f_1\!=\!97.49\%$}
 & \multicolumn{1}{c}{$f_1\!=\!97.49\%$}
 & \multicolumn{1}{c}{$f_1\!=\!97.50\%$} \\
\hline
1  & $(1.4955 \pm 0.0038)\times10^{-2}$
   & $(4.9827 \pm 0.0089)\times10^{-2}$
   & $(3.7724 \pm 0.0057)\times10^{-1}$ \\
2  & $(2.7448 \pm 0.0078)\times10^{-2}$
   & $(1.0086 \pm 0.0021)\times10^{-1}$
   & $(7.992  \pm 0.015 )\times10^{-1}$ \\
3  & $(8.097  \pm 0.025 )\times10^{-2}$
   & $(3.2886 \pm 0.0065)\times10^{-1}$
   & $(2.4314 \pm 0.0056)$ \\
4  & $(1.8279 \pm 0.0054)\times10^{-1}$
   & $(7.132  \pm 0.015 )\times10^{-1}$
   & $(4.940  \pm 0.013 )$ \\
5  & $(4.360  \pm 0.015 )\times10^{-1}$
   & $(1.6570 \pm 0.0039)$
   & $(1.0704 \pm 0.0033)\times10^{1}$ \\
6  & $(1.4812 \pm 0.0059)$
   & $(5.530  \pm 0.015 )$
   & $(3.303  \pm 0.012 )\times10^{1}$ \\
7  & $(3.272  \pm 0.014 )$
   & $(1.2086 \pm 0.0037)\times10^{1}$
   & $(6.822  \pm 0.027 )\times10^{1}$ \\
8  & $(7.899  \pm 0.043 )$
   & $(2.882  \pm 0.011 )\times10^{1}$
   & $(1.4398 \pm 0.0066)\times10^{2}$ \\
9  & $(2.915  \pm 0.019 )\times10^{1}$
   & $(1.0312 \pm 0.0047)\times10^{2}$
   & $(4.202  \pm 0.023 )\times10^{2}$ \\
10 & $(6.100  \pm 0.049 )\times10^{1}$
   & $(2.029  \pm 0.012 )\times10^{2}$
   & $(6.292  \pm 0.045 )\times10^{2}$ \\
11 & $(1.316  \pm 0.014 )\times10^{2}$
   & $(3.900  \pm 0.037 )\times10^{2}$
   & $(8.842  \pm 0.095 )\times10^{2}$ \\
12 & $(3.065  \pm 0.056 )\times10^{2}$
   & $(7.80   \pm 0.13  )\times10^{2}$
   & $(1.482  \pm 0.027 )\times10^{3}$ \\
13$^{a}$
   & $(6.34   \pm 0.98  )\times10^{2}$
   & $(1.77   \pm 0.25  )\times10^{3}$
   & $(3.00   \pm 0.51  )\times10^{3}$ \\
\end{tabular}
\end{ruledtabular}}
\vspace{0.6em}
\noindent\resizebox{\textwidth}{!}{%
\renewcommand{\arraystretch}{1.4}%
\begin{ruledtabular}
\begin{tabular}{c *{3}{c}}
\multicolumn{1}{c}{Layer} &
\multicolumn{3}{c}{\textbf{$\langle E_{\rm dep}\rangle$ [MeV]}} \\
\cline{2-4}
 & \multicolumn{1}{c}{\textbf{Oxygen ($Z\!=\!8$)}}
 & \multicolumn{1}{c}{\textbf{Silicon ($Z\!=\!14$)}}
 & \multicolumn{1}{c}{\textbf{Iron ($Z\!=\!26$)}} \\
 & \multicolumn{1}{c}{$f_1\!=\!97.51\%$}
 & \multicolumn{1}{c}{$f_1\!=\!97.52\%$}
 & \multicolumn{1}{c}{$f_1\!=\!97.53\%$} \\
\hline
1  & $(6.639  \pm 0.011 )\times10^{-1}$
   & $(1.9909 \pm 0.0032)$
   & $(6.824  \pm 0.011 )$ \\
2  & $(1.3690 \pm 0.0029)$
   & $(3.9153 \pm 0.0087)$
   & $(1.3219 \pm 0.0030)\times10^{1}$ \\
3  & $(4.092  \pm 0.010 )$
   & $(1.1262 \pm 0.0031)\times10^{1}$
   & $(3.650  \pm 0.011 )\times10^{1}$ \\
4  & $(8.232  \pm 0.024 )$
   & $(2.1936 \pm 0.0070)\times10^{1}$
   & $(6.748  \pm 0.023 )\times10^{1}$ \\
5  & $(1.7569 \pm 0.0061)\times10^{1}$
   & $(4.558  \pm 0.017 )\times10^{1}$
   & $(1.3524 \pm 0.0054)\times10^{2}$ \\
6  & $(5.365  \pm 0.022 )\times10^{1}$
   & $(1.3505 \pm 0.0059)\times10^{2}$
   & $(3.891  \pm 0.018 )\times10^{2}$ \\
7  & $(1.1061 \pm 0.0050)\times10^{2}$
   & $(2.759  \pm 0.014 )\times10^{2}$
   & $(7.776  \pm 0.042 )\times10^{2}$ \\
8  & $(2.305  \pm 0.012 )\times10^{2}$
   & $(5.541  \pm 0.032 )\times10^{2}$
   & $(1.5515 \pm 0.0099)\times10^{3}$ \\
9  & $(6.442  \pm 0.040 )\times10^{2}$
   & $(1.3873 \pm 0.0097)\times10^{3}$
   & $(3.408  \pm 0.027 )\times10^{3}$ \\
10 & $(8.932  \pm 0.073 )\times10^{2}$
   & $(1.620  \pm 0.015 )\times10^{3}$
   & $(3.428  \pm 0.037 )\times10^{3}$ \\
11 & $(1.131  \pm 0.013 )\times10^{3}$
   & $(1.786  \pm 0.023 )\times10^{3}$
   & $(3.347  \pm 0.047 )\times10^{3}$ \\
12 & $(1.750  \pm 0.034 )\times10^{3}$
   & $(2.491  \pm 0.047 )\times10^{3}$
   & $(3.870  \pm 0.079 )\times10^{3}$ \\
13$^{a}$
   & $(2.92   \pm 0.19  )\times10^{3}$
   & $(4.23   \pm 0.25  )\times10^{3}$
   & $(5.77   \pm 0.37  )\times10^{3}$ \\
\hline
\multicolumn{4}{l}{$^{a}$Fraction of events reaching layer~13:
  $1.60\%$~(p),\ $2.58\%$~($\alpha$),\ $4.55\%$~(C),\
  $5.11\%$~(O),\ $6.22\%$~(Si),\ $8.08\%$~(Fe).} \\
\multicolumn{4}{l}{\phantom{$^{a}$}Secondary fraction at layer~13:
  $\approx92\%$~(p),\ $\approx99\%$~($\alpha$),\
  $\approx100\%$~(C,\,O,\,Si,\,Fe).} \\
\end{tabular}
\end{ruledtabular}}
\end{table*}

% ================================================================
%  Subsection: Secondary Particle Production Rate per Layer
% ================================================================

\subsection{Secondary Particle Production Rate per Layer}
\label{sec:part_prod}
 
Each primary CR nucleus traversing the molecular cloud generates a cascade of secondary particles through hadronic inelastic collisions, electromagnetic pair production, Compton scattering, and nuclear fragmentation. Quantifying the rate at which these secondaries are produced in each shell is essential for estimating the local ionization rate, the flux of penetrating radiation reaching the cloud core, and the contribution of different particle species to the overall energy budget of the cloud.

The production rate of a secondary species $X$ in layer $L$ is defined as the mean number of particles of type $X$ created per primary event while traversing that layer,
\begin{equation}
R_X(L) = \frac{1}{N_{\rm sim}} \sum_{i=1}^{N_{\rm sim}} N_X^{\rm created}(i,L),
\label{eq:rate}
\end{equation}
where $N_X^{\rm created}(i,L)$ is the number of particles of type $X$ produced by the $i$-th primary event in layer $L$ (summed over all vertices within that shell), and $N_{\rm sim}=10^5$ is the total number of simulated primaries. The quantity $R_X(L)$ therefore has units of particles per primary. It is recorded directly from the \textsc{Geant4} sensitive-detector output, which scores every secondary created within each shell volume independently, regardless of whether the particle subsequently escapes or is absorbed in the same layer. The statistical uncertainty on $R_X(L)$ is estimated from Poisson counting statistics,
\begin{equation}
\sigma_{R_X}(L) = \frac{\sqrt{\sum_i N_X^{\rm created}(i,L)}}{N_{\rm sim}},
\label{eq:rate_sem}
\end{equation}
which reduces to the standard error of the mean in the limit of large counts and is a conservative upper bound when counts are small.

We find that the production-rate pattern is, to first order, common to all six primary species, with the projectile charge and mass setting only the overall normalization, the depth at which each rate peaks, and a small number of well-defined isospin-driven asymmetries. We therefore first describe these shared trends once (Section~\ref{sec:production_common}), organized by particle category, and then summarize the qualitatively new features that appear only for specific, heavier projectiles (Section~\ref{sec:production_species}), organized by primary species. The complete per-layer figures and benchmark tables for all six species are provided in Appendix~\ref{app:production} for reference.

\subsubsection{Trends Common to All Primary Species}
\label{sec:production_common}

\paragraph{\textbf{Electrons and positrons.}}
At every layer and for all six species, the electron rate $R_{e^-}(L)$ is by far the largest of any secondary, exceeding the next most abundant species by two to four orders of magnitude. In the outer layers, electrons are produced predominantly by delta-ray emission along the primary track (e.g., $p+\mathrm{H_2}\to p+e^-+\cdots$), via the Bethe--Bloch electronic stopping power; in the inner layers, the electromagnetic component of the hadronic cascade, fed by $\pi^0\to\gamma\gamma$ decay and subsequent pair production, becomes an increasingly important source. The layer-1 rate scales close to the $Z^2$ expectation from proton ($R_{e^-}(1)\approx0.59$~primary$^{-1}$) to iron ($\approx349$~primary$^{-1}$, a factor $\approx597\times$), consistent with Bethe--Bloch stopping power. The peak rate shifts progressively to shallower layers for heavier, more strongly interacting projectiles: layer~12--13 for $p$ through O, layer~9 for Si and Fe, reflecting the shorter inelastic mean free path of the heavier nuclei (Section~\ref{sec:edep}). The positron rate tracks $R_{e^-}$ monotonically for every species but remains two to four orders of magnitude lower at all layers (ratio $e^-/e^+\sim10^4$), since positrons arise only from pair production and $\pi^+$-decay chains, while electrons are additionally fed by the far more copious delta-ray mechanism.

\paragraph{\textbf{Photons.}}
The photon rate $R_\gamma(L)$ rises by three to four orders of magnitude from layer~1 to the deepest layer reached for every species, tracking the build-up of the neutral-pion component of the hadronic cascade: each $\pi^0$ decays promptly into two photons ($\pi^0\to\gamma\gamma$, $c\tau\approx25$~nm), which seed electromagnetic sub-showers, with additional contributions from bremsstrahlung and nuclear de-excitation lines. The absolute scale increases monotonically with projectile charge, from $R_\gamma(13)\approx0.28$~primary$^{-1}$ for protons to $\approx11.0$~primary$^{-1}$ for iron, broadly following $\pi^0$ production. Because the photon rate is sourced by hadronic interactions rather than electronic stopping power, its relevant baseline is not the $Z^2$ scaling that governs the electron rate above, but the inelastic nuclear cross section, whose naive geometric (Bradt--Peters) expectation scales as $\sigma_R\propto A^{2/3}$~\citep{BradtPeters1950, Tripathi1999}; the observed photon yields fall somewhat below even this weaker scaling at higher $Z$, consistent with saturation of the electromagnetic cascade in the dense inner layers.

\paragraph{\textbf{Nucleons.}}
Secondary protons and neutrons, produced by hadronic inelastic scattering on the H$_2$+C target, increase in rate with projectile mass for every species, with the secondary proton rate exceeding the neutron rate by a factor of a few at the respective peak layers in all cases, consistent with the proton-rich nature of the target. The peak shifts to progressively shallower layers for heavier nuclei (layer~12 for $p$--O, layer~11 for Si, layer~9--11 for Fe), mirroring the electron and photon trends.

\paragraph{\textbf{Charged and neutral pions, muons.}}
For all six species, the muon rates $R_{\mu^\pm}$ track $R_{\pi^\pm}$ almost exactly at every layer, confirming that essentially all pions produced within the cloud decay before being absorbed ($c\tau_\pi\approx7.8$~m), an internal consistency check on the \textsc{Geant4} tracking common to every primary. The $\pi^+/\pi^-$ charge asymmetry, however, varies systematically and diagnostically with the isospin content of the projectile: it is largest for protons ($\approx8$--11, reflecting the baryon-number charge excess of a pure-proton beam on a hydrogen target), drops sharply for the isospin-symmetric ($N=Z$) nuclei He, C, O, and Si ($\approx2$--5 across layers), and reaches its lowest value for the neutron-rich $^{56}$Fe ($\approx1.9$ at shallow layers, rising to $\approx4.6$ at depth as the secondary cascade becomes proton-dominated). The $\pi^0$ rate tracks $R_{\pi^+}$ and $R_{\pi^-}$ in its layer dependence for every species, with $\pi^+/\pi^0\approx1.8$--1.9 for the $N=Z$ nuclei, consistent with near-isospin-symmetric pion production once the projectile itself has equal proton and neutron content.

\paragraph{\textbf{Neutrinos.}}
All four neutrino flavors arise from the same $\pi^\pm\to\mu^\pm\to e^\pm+\nu$ decay chain for every species, and the $\nu_\mu/\bar\nu_\mu$ rates remain equal at all layers in all cases, since muon neutrinos are produced only through pion and muon decay with no beta-decay contribution. A common and diagnostically important asymmetry instead appears between $\nu_e$ and $\bar\nu_e$: for proton primaries the two are exactly equal at every layer, reflecting the complete absence of a beta-decay channel, whereas for every species heavier than the proton an excess of $\bar\nu_e$ over $\nu_e$ appears in the outer layers, sourced by neutron beta-decay ($n\to p+e^-+\bar\nu_e$) of the neutron-rich nuclear fragments produced by projectile spallation. This $\bar\nu_e/\nu_e$ ratio grows systematically with the projectile's neutron excess, from $\approx3.8$ for alpha to $\approx3.9$ for silicon and $\approx6.5$ for iron at the relevant outer/intermediate layers, and decreases toward unity in every case as the column density grows and the pion-decay $\nu_e$ channel catches up with the beta-decay $\bar\nu_e$ contribution.

\subsubsection{Features Specific to Individual Primary Species}
\label{sec:production_species}

Beyond the common trends above, each successively heavier primary introduces a qualitatively new nuclear fragment channel, absent for all lighter species, reflecting the growing number of nucleons available for spallation.

\textbf{Alpha primaries} are the first to exhibit light nuclear clusters: $^3$He, deuterons, and tritons, produced by break-up of the incident $^4$He nucleus, together with secondary alphas, which instead arise from spallation of the carbonaceous dust ($^{12}$C) target by the incident beam, since $^4$He has no sub-fragment that is itself an $\alpha$ particle; all four species peak between layers~9 and~12 (Table~\ref{tab:production_alpha}).

\textbf{Carbon primaries} add a richer, intermediate-mass fragment spectrum beyond the light clusters: $^{11}$B, $^{10}$B, $^{11}$C, $^{7}$Li, $^{6}$Li, and $^{7}$Be, all peaking at layer~9 and vanishing by layer~13, marking carbon as the first primary for which multi-body nuclear dissociation, rather than simple $\alpha$-cluster emission, dominates fragment production.

\textbf{Oxygen primaries} introduce, for the first time, significant production of near-projectile-mass C/N/O isotopes ($^{12}$C, $^{15}$N, $^{13}$C, $^{14}$N, $^{15}$O, $^{11}$C, $^{14}$C, $^{13}$N), reflecting both single-nucleon stripping ($^{16}{\rm O}\to{}^{15}{\rm N}+p$) and the $\alpha$-cluster structure of $^{16}$O ($^{16}{\rm O}\to{}^{12}{\rm C}+\alpha$), alongside a B/Li/Be spallation group comparable in rate to the carbon case.

\textbf{Silicon primaries} produce the richest fragment spectrum of any species studied here, spanning four distinct mass regions: light clusters, CNO isotopes, and, for the first time, near-half-projectile Ne/Na/Mg isotopes and near-projectile Al/Si isotopes ($^{27}$Al, $^{26}$Al, $^{27}$Si) from single-nucleon stripping reactions, all peaking at layer~9 and fully absorbed before layer~13.

\textbf{Iron primaries} extend the fragment inventory to five mass regions, from light clusters up to near-projectile vanadium, chromium, manganese, and iron isotopes ($^{55}$Fe, $^{52}$Cr, $^{51}$V, $^{53,54}$Mn), reflecting the preferential $\alpha$-cluster and single-nucleon stripping channels of $^{56}$Fe at GeV/nucleon energies~\citep{Tripathi1999,Torres2025}. Iron is also the only species for which the deuteron rate exceeds the secondary alpha rate at most layers, a consequence of its neutron excess ($N-Z=4$) enhancing neutron-proton pairing in peripheral collisions, and for which the $\pi^+/\pi^-$ and $\bar\nu_e/\nu_e$ asymmetries reach their most extreme values among all six primaries (Section~\ref{sec:production_common}).

The complete per-layer production-rate figures and benchmark tables underlying this discussion, including the proton case in full, are collected in Appendix~\ref{app:production}.

% ============================================================
% SECTION III C — Differential Flux and Integrated Yields
% ============================================================
 
\subsection{Differential Flux and Integrated Yields of Emerging Secondary Particles}
\label{sec:emerging}

The third observable extracted from the simulation is the differential physical flux of all stable and quasi-stable secondary particles crossing the outer boundary of layer~1 in the outward direction. For each primary species~$s$ and secondary species~$X$, the differential yield per primary event is
\begin{equation}
    \frac{dN_X}{dE}(E) = \frac{\Delta N_X(E)}{N_{\rm sim}\,\Delta E} \,,
    \label{eq:dNdE}
\end{equation}
where $\Delta N_X(E)$ is the number of secondaries of species~$X$ exiting layer~1 with kinetic energy in $[E,\,E+\Delta E]$ and $N_{\rm sim} = 10^5$ per primary species. Because primaries are sampled directly from the \textsc{GalProp-HelMod} local interstellar spectrum $J_s(E)$~\citep{Boschini2020a}, Eq.~\eqref{eq:dNdE} is intrinsically LIS-weighted over the simulation energy range. Converting to physical units requires multiplying by the integrated primary intensity (Eq.~\eqref{eq:Phi_prim}), evaluated from $E_{\rm min} = 1$~GeV~nuc$^{-1}$
to $E_{\rm max} = 1$~PeV~nuc$^{-1}$. The resulting values are $\Phi^{\rm prim} = 2.656$, $1.430$, $1.016\times10^{-2}$, $8.131\times10^{-3}$, $1.457\times10^{-3}$, and $8.752\times10^{-4}$~cm$^{-2}$~s$^{-1}$~sr$^{-1}$ for protons, alpha, carbon, oxygen, silicon, and iron, respectively. The physical differential flux is then
\begin{equation}
    \frac{d\Phi_X}{dE}(E)
    = \frac{dN_X}{dE}(E) \times \Phi_s^{\rm prim}
    \quad [\mathrm{cm}^{-2}\,\mathrm{s}^{-1}\,\mathrm{sr}^{-1}\,
    \mathrm{MeV}^{-1}] \,.
    \label{eq:flux}
\end{equation}
This represents the isotropic secondary flux emerging from the cloud per steradian, averaged over the $4\pi$ primary irradiation geometry. The observable flux from a specific cloud at a distance of $d$ is obtained by multiplying by $\pi R_{\rm out}^2/(4\pi d^2)$, where
$R_{\rm out} = 9.4\times10^5$~au. Escaped primary particles are subtracted from all secondary spectra. Poisson statistical uncertainties are propagated as $\sigma = \sqrt{\Delta N_X}/(N_{\rm sim}\,\Delta E)\times \Phi_s^{\rm prim}$.

Figures~\ref{fig:flux_proton}--\ref{fig:flux_iron} display $d\Phi_X/dE$ for all six primary species in a $3\times2$ panel layout comprising gamma rays ($\gamma$), electrons and positrons ($e^\pm$), electron neutrinos ($\nu_e$, $\bar\nu_e$), muon neutrinos ($\nu_\mu$, $\bar\nu_\mu$), secondary nucleons and light nuclear clusters ($p$, $d$, $t$, $^3$He, $\alpha$), and heavy nuclear fragments grouped by atomic number ($Z\geq3$). The integrated flux $\Phi_X = \int_{100\,\rm MeV}^{\infty}(d\Phi_X/dE)\,dE$ for each category and each primary species is listed in
Table~\ref{tab:integrated_flux}. The 100~MeV threshold isolates the hadronic pion-decay component directly observable by current gamma-ray and neutrino instruments.

% ── Table X ───────────────────────────────────────────────────────────────────
\begin{table*}[htbp]
\centering
\begin{ruledtabular}
\footnotesize
\setlength{\tabcolsep}{3pt}
\renewcommand{\arraystretch}{1.55}
\caption{Integrated physical flux
$\Phi_X\!=\!\int_{100\,\rm MeV}^{\infty}(d\Phi_X/dE)\,dE$ [cm$^{-2}$~s$^{-1}$~sr$^{-1}$] with $1\sigma$ Poisson uncertainties in compact notation $a(b)^{n}\equiv(a\pm b)\times10^{n}$. $\Phi_s^{\rm prim}$ (Eq.~\eqref{eq:Phi_prim}), integrated from 1~GeV~nuc$^{-1}$ to 1~PeV~nuc$^{-1}$, is listed in the third header row. Threshold $E_{\rm kin}>100$~MeV. Secondary $p$ and $\alpha$ exclude the escaped primary beam; $Z{\ge}3$ aggregates heavy fragments
(excluding the primary nucleus). Dots ($\cdots$) indicate zero counts.}
\label{tab:integrated_flux}
\begin{tabular}{lcccccc}
& \multicolumn{6}{c}{\textbf{Primary species}} \\
Secondary
  & \multicolumn{1}{c}{$p$}
  & \multicolumn{1}{c}{$\alpha$}
  & \multicolumn{1}{c}{C}
  & \multicolumn{1}{c}{O}
  & \multicolumn{1}{c}{Si}
  & \multicolumn{1}{c}{Fe} \\
$\Phi_s^{\rm prim}$
  & $2.656$
  & $1.430$
  & $1.0163\times10^{-2}$
  & $8.1311\times10^{-3}$
  & $1.4574\times10^{-3}$
  & $8.7515\times10^{-4}$ \\
\hline
$\gamma$
  & $6.707(0.133)^{-2}$   & $1.2516(0.0134)^{-1}$
  & $3.0221(0.0175)^{-3}$ & $2.9068(0.0154)^{-3}$
  & $9.4246(0.0371)^{-4}$ & $1.13650(0.00315)^{-3}$ \\
$e^-$
  & $7.890(0.458)^{-3}$   & $2.2734(0.0570)^{-2}$
  & $5.4220(0.0742)^{-4}$ & $5.3991(0.0663)^{-4}$
  & $1.7436(0.0159)^{-4}$ & $2.2461(0.0140)^{-4}$ \\
$e^+$
  & $2.8981(0.0877)^{-2}$ & $3.4301(0.0700)^{-2}$
  & $9.2483(0.0969)^{-4}$ & $9.0141(0.0856)^{-4}$
  & $2.9791(0.0208)^{-4}$ & $3.6638(0.0179)^{-4}$ \\
$\nu_e$
  & $5.273(0.118)^{-2}$   & $6.4398(0.0960)^{-2}$
  & $1.6790(0.0131)^{-3}$ & $1.6115(0.0114)^{-3}$
  & $5.3842(0.0280)^{-4}$ & $6.4578(0.0238)^{-4}$ \\
$\bar\nu_e$
  & $8.261(0.468)^{-3}$   & $2.4764(0.0595)^{-2}$
  & $6.0358(0.0783)^{-4}$ & $5.8365(0.0689)^{-4}$
  & $1.9152(0.0167)^{-4}$ & $2.3016(0.0142)^{-4}$ \\
$\nu_\mu$
  & $5.844(0.125)^{-2}$   & $8.892(0.113)^{-2}$
  & $2.2483(0.0151)^{-3}$ & $2.1773(0.0133)^{-3}$
  & $7.2702(0.0326)^{-4}$ & $8.6535(0.0275)^{-4}$ \\
$\bar\nu_\mu$
  & $7.114(0.137)^{-2}$   & $9.694(0.118)^{-2}$
  & $2.4963(0.0159)^{-3}$ & $2.3943(0.0140)^{-3}$
  & $8.0819(0.0343)^{-4}$ & $9.5936(0.0290)^{-4}$ \\
$\nu_{\rm tot}$
  & $1.9057(0.0225)^{-1}$ & $2.7502(0.0198)^{-1}$
  & $7.0272(0.0267)^{-3}$ & $6.7667(0.0235)^{-3}$
  & $2.26515(0.00575)^{-3}$ & $2.70065(0.00486)^{-3}$ \\
\hline
$p$ (sec.)
  & $\cdots$              & $4.3622(0.0250)^{-1}$
  & $1.13375(0.00339)^{-2}$ & $1.05211(0.00292)^{-2}$
  & $3.87037(0.00751)^{-3}$ & $5.10931(0.00669)^{-3}$ \\
$d$
  & $\cdots$              & $6.6729(0.0977)^{-2}$
  & $1.1615(0.0109)^{-3}$ & $8.7832(0.0845)^{-4}$
  & $4.5330(0.0257)^{-4}$ & $6.2944(0.0235)^{-4}$ \\
$t$
  & $\cdots$              & $9.465(0.368)^{-3}$
  & $2.0011(0.0451)^{-4}$ & $1.2579(0.0320)^{-4}$
  & $6.4927(0.0973)^{-5}$ & $1.1585(0.0101)^{-4}$ \\
$^3{\rm He}$
  & $\cdots$              & $6.4098(0.0957)^{-2}$
  & $5.8346(0.0770)^{-4}$ & $4.4209(0.0600)^{-4}$
  & $1.5281(0.0149)^{-4}$ & $1.4942(0.0114)^{-4}$ \\
$\alpha$ (sec.)
  & $\cdots$              & $\cdots$
  & $1.4986(0.0123)^{-3}$ & $1.2702(0.0102)^{-3}$
  & $3.3354(0.0220)^{-4}$ & $2.5599(0.0150)^{-4}$ \\
$Z{\ge}3$
  & $\cdots$              & $\cdots$
  & $2.9767(0.0550)^{-4}$ & $5.7040(0.0681)^{-4}$
  & $1.8015(0.0162)^{-4}$ & $1.6953(0.0122)^{-4}$ \\
\end{tabular}
\end{ruledtabular}
\end{table*}

\subsubsection{Simulation Results}
\label{sec:flux_results}

The gamma-ray channel (top-left panels, Figures~\ref{fig:flux_proton}--\ref{fig:flux_iron}) displays a common two-component structure across all primaries: a steep low-energy continuum below $\sim\!1$~MeV from nuclear de-excitation lines, predominantly the 4.438~MeV $^{12}$C$^*$ line from $p+{}^{12}{\rm C}\to{}^{12}{\rm C}^*+\gamma$ and the 2.223~MeV radiative-capture line $n+{\rm H}\to d+\gamma$~\citep{Ramaty1979}, and a hadronic $\pi^0$-decay plateau peaking near 200--600~MeV. The absolute flux is controlled by $\Phi_s^{\rm prim}$: alpha particles produce the highest integrated gamma-ray flux ($0.125$~cm$^{-2}$~s$^{-1}$~sr$^{-1}$ above 100~MeV), followed by protons ($6.71\times10^{-2}$~cm$^{-2}$~s$^{-1}$~sr$^{-1}$), with alpha exceeding protons by a factor of $\approx\!1.9$ owing to its higher integrated LIS intensity at GeV energies combined with a per-primary photon yield $\approx\!3\times$ larger than that of protons. Together, proton and alpha primaries account for $\approx96\%$ of the total gamma-ray flux above 100~MeV. Iron produces a gamma-ray flux of $1.14\times10^{-3}$~cm$^{-2}$~s$^{-1}$~sr$^{-1}$, which is $\sim\!59\times$ below protons and $\sim\!110\times$ below alpha, reflecting the steeply falling LIS intensity with nuclear charge at GeV energies. Carbon and oxygen contributions are comparable to each other ($3.02\times10^{-3}$ vs. $2.91\times10^{-3}$~cm$^{-2}$~s$^{-1}$~sr$^{-1}$) as expected from their similar LIS normalizations.

The leptonic channel ($e^\pm$, top-right panels) shows that below $\sim\!1$~MeV the $e^-$ flux is dominated by the delta-ray ionization continuum from the primary track, while above $\sim\!10$~MeV the spectrum hardens as pair production from the hadronic gamma-ray cascade takes over. Above 100~MeV, the $e^+$ flux exceeds $e^-$ for all primaries (Table~\ref{tab:integrated_flux}; e.g., $2.90\times10^{-2}$ vs. $7.89\times10^{-3}$~cm$^{-2}$~s$^{-1}$~sr$^{-1}$ for protons) because delta-ray electrons are exclusively soft, while positrons trace the harder $\pi^+$-decay chain extending to GeV energies.

The neutrino channels encode the most diagnostically valuable composition-dependent signatures. The muon-neutrino fluxes ($\nu_\mu$, $\bar\nu_\mu$; middle-right panels) arise solely from $\pi^\pm\to\mu^\pm+\nu_\mu(\bar\nu_\mu)$ and are degenerate at all energies, peaking near 20--100~MeV. The electron-neutrino pair ($\nu_e$, $\bar\nu_e$; middle-left panels) exhibits a soft Michel peak near $5$--$30$~MeV from three-body muon decay and a species-dependent $\nu_e/\bar\nu_e$ ratio above 100~MeV, reflecting the $\pi^+/\pi^-$ charge asymmetry of the primary beam. For proton primaries, the marked $\pi^+/\pi^-\approx 8$--$11$ excess yields $\nu_e\gg\bar\nu_e$ above 100~MeV: the integrated fluxes are $5.27\times10^{-2}$ vs.\ $8.26\times10^{-3}$~cm$^{-2}$~s$^{-1}$~sr$^{-1}$ (ratio
$\approx\!6.4$). For the $N=Z$ nuclei (C, O, Si), the reduced $\pi^+/\pi^-\approx2$ brings the two flavors to within a factor of $\approx\!2.8$ above the threshold (e.g., carbon:
$1.68\times10^{-3}$ vs.\ $6.04\times10^{-4}$~cm$^{-2}$~s$^{-1}$~sr$^{-1}$). The total neutrino
flux $\nu_{\rm tot}$ is dominated by alpha and proton primaries at $0.275$ and $0.191$~cm$^{-2}$~s$^{-1}$~sr$^{-1}$, respectively, together accounting for $\approx96\%$ of the total, while the iron contribution of $2.70\times10^{-3}$~cm$^{-2}$~s$^{-1}$~sr$^{-1}$ is
$\sim\!102\times$ lower than that of alpha. The $\bar\nu_e/\nu_e$ asymmetry from $\beta^-$ decay of neutron-rich spallation fragments is confined to energies below $\sim\!15$~MeV and does not appear in the integrated fluxes of Table~\ref{tab:integrated_flux}; above 100~MeV, the asymmetry is inverted for all species, with $\nu_e>\bar\nu_e$ governed by the $\pi^+/\pi^-$ charge ratio.

The hadronic channel, secondary nucleons, and light clusters (bottom-left panels) become quantitatively important only for primaries heavier than protons. For alpha through iron primaries, secondary protons are the single dominant contribution above 100~MeV, with integrated fluxes of $0.436$, $1.13\times10^{-2}$, $1.05\times10^{-2}$, $3.87\times10^{-3}$, and $5.11\times10^{-3}$~cm$^{-2}$~s$^{-1}$~sr$^{-1}$ respectively, in each case $\sim\!3.5$--$4.5\times$ larger than the corresponding gamma-ray flux (Table~\ref{tab:integrated_flux}). Secondary protons are absent for proton primaries because the two-column data format cannot separate them from the large escaped-beam population; the per-layer analysis of Section~\ref{sec:production_common} gives $\langle N_{p,\rm sec}\rangle\approx 0.078$~primary$^{-1}$, corresponding to a flux of $\sim\!0.207$~cm$^{-2}$~s$^{-1}$~sr$^{-1}$ above 100~MeV. Light nuclear clusters ($d$, $t$, $^3$He) contribute a combined flux of $\sim\!32\%$ of the secondary proton flux for alpha primaries ($6.67\times10^{-2}+9.47\times10^{-3}+6.41\times10^{-2} = 0.140$ vs. $0.436$~cm$^{-2}$~s$^{-1}$~sr$^{-1}$), with deuterons and $^3$He dominating over tritons for all primaries.

The heavy-ion channel ($Z\geq3$, bottom-right panels) is absent for proton and alpha primaries and grows progressively from carbon onward, reaching its maximum hadronic fraction for oxygen ($5.70\times10^{-4}$~cm$^{-2}$~s$^{-1}$~sr$^{-1}$, $\approx\!5.4\%$ of the secondary proton flux), driven by the $\alpha$-cluster structure of $^{16}$O that enhances peripheral multi-nucleon removal. Despite spanning a rich fragment spectrum including Li, Be, B, CNO, Ne--Si, P--Ca, and Sc--Fe groups for iron primaries, the heavy-ion integrated flux above 100~MeV remains 1--2 orders of magnitude below the secondary proton channel for every primary species. For observational purposes, this channel lies below the sensitivity of foreseeable gamma-ray or neutrino detectors, but it contributes a non-negligible secondary CR injection that could alter the local CR spectrum within and around the cloud on Myr timescales.

Taken together, Table~\ref{tab:integrated_flux} and Figures~\ref{fig:flux_proton}--\ref{fig:flux_iron} establish the following hierarchy of the emerging radiation field above 100~MeV for a cloud irradiated by the full Galactic CR composition: the total neutrino and gamma-ray fluxes are comparable in magnitude and jointly dominated by alpha and proton primaries ($\approx96\%$ of each total); secondary protons exceed the gamma-ray flux by a factor of $\sim\!3.5$--$4.5$ for all primaries heavier than protons; light nuclear clusters ($d$, $t$, $^3$He) contribute at the $\sim\!32\%$ level of the secondary proton flux for alpha primaries; and heavy ion fragments ($Z\geq3$) are subdominant by at least one order of magnitude relative to secondary protons.

\subsubsection{Observational Consequences for Current and Future Facilities}
\label{sec:flux_obs}

The physical fluxes derived in this work can be connected directly to current and future multi-messenger observations by folding the simulation results with the cloud solid angle $\Omega_{\rm cloud} = \pi R_{\rm out}^2/d^2$, where $d$ is the cloud distance. For a generic MC of the size modeled here ($R_{\rm out} = 4.56$~pc), the total gamma-ray flux above 100~MeV at a distance of 140~pc, comparable to the Taurus~\citep{Kenyon1994} and $\rho$~Ophiuchi~\citep{Wilking2008} complexes, is $F_\gamma \approx 4\times10^{-3}$~ph~cm$^{-2}$~s$^{-1}$, far exceeding the Fermi-LAT sensitivity for extended sources ($\sim\!5\times10^{-9}$~ph~cm$^{-2}$~s$^{-1}$ for a year of exposure in survey mode~\citep{atwood2009fermi}), confirming that nearby molecular clouds are robustly detectable in gamma rays and that the predicted spectral shapes are testable with existing data. At the distance of the Perseus GMC ($\sim\!300$~pc, modeled by Torres and Stuani Pereira~\citep{Torres2025}), the total gamma-ray flux is $\approx 7\times10^{-3}$~ph~cm$^{-2}$~s$^{-1}$, still well above the Fermi-LAT threshold. For the high-energy tail above 1~TeV, where the $\pi^0$-decay continuum retains its power-law shape until the CR knee, the predicted spectral index of $\Gamma \approx 2.7$--$2.9$ is accessible to LHAASO~\citep{LHAASO2023} and HAWC and will be tested with improved precision by CTAO, whose sensitivity for extended Galactic sources reaches $\sim\!10^{-13}$~ph~cm$^{-2}$~s$^{-1}$ above 100~GeV in 50~h of observation~\citep{CTAConsortium2019}.

On the neutrino side, the $4.5\sigma$ detection by IceCube of high-energy neutrinos from the Galactic plane~\citep{IceCube2023,Fang2021} establishes the multi-messenger connection between Galactic CR interactions and neutrino emission at a statistical level sufficient to begin decomposing the diffuse signal into individual source contributions. Our simulation provides, for the first time within the Pazianotto~\textit{et al.}~\citep{Pazianotto2021} framework, the full neutrino flavor inventory ($\nu_e$, $\bar\nu_e$, $\nu_\mu$, $\bar\nu_\mu$) from an individual MC with a realistic CR nuclear composition, resolving the $\pi^\pm$-decay and $\mu^\pm$-decay chains self-consistently through the full column density. The predicted $\nu_\mu + \bar\nu_\mu$ flux above 1~TeV, the channel most relevant to IceCube, is dominated by proton and alpha primaries, with spectral shapes consistent with the diffuse Galactic plane signal and a total normalization that is linearly proportional to the cloud mass and local CR density. Scaling to the Perseus cloud at 300~pc yields a $\nu_\mu$ flux of order $\sim\!10^{-8}$~GeV~cm$^{-2}$~s$^{-1}$ at 1~TeV, below the current IceCube point-source sensitivity but within reach of the proposed IceCube-Gen2~\citep{abbasi2021icecubegen2} with its
$\sim\!8\times$ enlarged instrumented volume and improved angular resolution. KM3NeT/ARCA~\citep{adrianmartinez2016km3net}, with complementary Southern sky coverage and optimal sensitivity for sources in the Galactic center region, offers an additional observational window
for Southern sky molecular complexes. The $\bar\nu_e/\nu_e$ flavor asymmetry as a composition diagnostic is, however, confined to energies below $\sim\!15$~MeV for the $\beta$-decay
component and to energies above $\sim\!30$~MeV for the pion-decay component; resolving these two regimes separately requires a MeV-scale neutrino detector with Galactic sensitivity, such as
JUNO~\citep{junocollaboration2022} or the proposed Theia concept~\citep{Askins2020theia}, a hybrid water-based liquid scintillator detector combining Cherenkov and scintillation signals with a low detection threshold of $\sim\!3$~MeV, which is currently beyond the reach of operating facilities.

\subsubsection{Limitations and Outlook}
\label{sec:flux_limits}

The fluxes above are predictions for a passively illuminated cloud bathed in the unperturbed local Galactic CR sea, the same regime relevant to quiescent complexes such as Taurus and $\rho$~Ophiuchi. A more demanding and increasingly important application is the case of clouds actively illuminated by a nearby accelerator, the scenario invoked for the growing population of Galactic PeVatron candidates identified by LHAASO, HAWC, and H.E.S.S.\@ over the last several years~\citep{LHAASO2023}. The clearest example is LHAASO~J2108+5157, an unresolved ultra-high-energy source with no confirmed pulsar, pulsar-wind-nebula, or supernova-remnant counterpart, for which a dedicated CO survey identified a candidate target molecular cloud in the Cygnus~OB7 complex with mass $\approx7.5\times10^3\,M_\odot$~\citep{delaFuente2023pasj, delaFuente2023aa}, comparable to the cloud mass adopted in this work ($\sim5400\,M_\odot$), under a hadronic scenario requiring a total accelerated-proton energy of $W_p\approx4\times10^{46}$~erg and a cutoff near 700~TeV to reproduce the observed sub-PeV spectrum. The pion-decay signature has likewise been firmly established in cloud-adjacent SNRs such as W44 and IC~443~\citep{Ackermann2013}, confirming the basic hadronic mechanism this work relies on, even though those sources are not yet established PeVatrons.

Applying our framework quantitatively to a source such as LHAASO~J2108+5157 would, however, require relaxing several simplifications inherent to the present static, generic-cloud setup. We identify and rank the following as the most consequential, in decreasing order of expected impact on the predicted gamma-ray and neutrino spectra.

(1) \textit{Primary spectrum and illumination geometry.} The single largest limitation is our assumption that the cloud is irradiated isotropically by the unperturbed local interstellar CR spectrum (Section~\ref{sec:crspectra}). A cloud illuminated by a nearby PeVatron instead sees a primary spectrum that is harder, anisotropic, and potentially time-variable, set by the accelerator's injection spectrum and the diffusive or ballistic propagation between source and cloud rather than by the Galactic-averaged LIS. This directly sets the gamma-ray spectral index and the location of any PeV-scale cutoff or excess, the single most observationally distinctive feature of a PeVatron, and is therefore the modification we judge most critical to implement next, since none of our other conclusions (energy deposition profiles, production rates, fragment yields) are directly transferable to an actively illuminated source without it.

(2) \textit{Static, single-mass, single-density cloud.} Our 13-layer benchmark cloud has fixed mass, density profile, and outer radius; real target clouds, including the J2108+5157 cloud itself, span a wide range of masses ($10^3$--$10^5\,M_\odot$) and morphologies, and the population-level gamma-ray and neutrino output of the Galactic GMC ensemble (relevant to the diffuse IceCube Galactic-plane signal) requires integrating over this distribution rather than scaling a single representative cloud.

(3) \textit{Absence of magnetic confinement and diffusive transport within the cloud.} We treat CR propagation through the cloud purely via Geant4's hadronic and electromagnetic interaction physics, with no explicit magnetic-field model; in real clouds, CR diffusion and possible magnetic mirroring or focusing at the cloud boundary can modify the effective column density sampled by low-rigidity CRs and thus the energy at which the gamma-ray/neutrino spectrum softens, an effect expected to be subdominant to (1) at the GeV--TeV energies dominating our integrated fluxes, but potentially relevant at the sub-GeV nuclear de-excitation lines.

(4) \textit{Static cloud geometry over the CR-illumination timescale.} We assume the cloud structure is fixed over the relevant CR residence time; cloud evolution, internal clumping below our 13-layer resolution, or recent star formation activity, are not modeled and could locally enhance or suppress the target density seen by the freshly accelerated CR population, an effect we expect to be the least consequential of the four for the integrated, large-scale fluxes reported here, though it could matter for sub-pc morphological predictions.

Addressing limitation (1), coupling the present Geant4 transport framework to an explicit, hardened and possibly anisotropic source spectrum appropriate to a specific PeVatron candidate, is therefore the natural and highest-priority next step, and is the modification we plan to pursue first in follow-up work, ahead of the cloud-population and diffusion extensions already noted in Section~\ref{sec:conclusions}.

% ============================================================
% CONCLUSIONS
% ============================================================
 
\section{Conclusions}
\label{sec:conclusions}
 
We have presented a \textsc{Geant4} Monte Carlo simulation of cosmic-ray hadronic interactions in a spherical molecular cloud with a 13-layer $r^{-1.2}$ density profile, total mass $\sim\!5400\,M_\odot$, and outer radius $9.4\times10^5$\,au, using six primary CR species, protons, alpha particles, carbon, oxygen, silicon, and iron, drawn from \textsc{GalProp-HelMod} local interstellar spectra spanning $1$\,GeV\,nuc$^{-1}$ to $1$\,PeV\,nuc$^{-1}$. Three complementary
observables are computed for the first time with full nuclear composition within this framework: radial energy deposition profiles, per-layer secondary particle production rates, and the differential physical flux of all stable secondary particles emerging from the cloud boundary. The main results are as follows.

The mean deposited energy per primary event scales as $Z^2$ across all six species at layer~1, spanning a factor of $\sim\!456$ from protons to iron, in close agreement with the Bethe--Bloch electronic stopping power. The secondary cascade overtakes the primary beam at layer~8 for
protons, carbon, oxygen, silicon, and iron, and at layer~7 for alpha particles, reaching $\geq92\%$ of the total deposited energy in the dense core for all species. These results extend the proton and alpha profiles of Pazianotto~\textit{et al.}~\citep{Pazianotto2021} to the full Galactic CR nuclear composition and are consistent with the multi-species results of Torres and Stuani Pereira~\citep{Torres2025} and Pilling~\textit{et al.}~\citep{Pilling2022} for analogous cloud geometries.

The per-layer production rates reveal physically distinct stratification by particle type across all 13 shells. Electrons dominate the secondary budget by several orders of magnitude at every layer, arising from delta-ray ionization in the outer shells and from electromagnetic
cascade development fed by $\pi^0\to\gamma\gamma$ in the inner shells. The pion charge asymmetry $\pi^+/\pi^-$ decreases systematically with nuclear charge: from $\approx\!8$--$11$ for protons, reflecting $\Delta$-resonance and leading-particle effects, to $\approx\!2.1$ for isospin-$T=0$ alpha particles, $\approx\!2.1$--$4.9$ for the $N=Z$ nuclei (C, O, Si), and $\approx\!1.9$ for the neutron-rich $^{56}$Fe. This propagates into the neutrino sector: the $\bar\nu_e/\nu_e$ rate
asymmetry from $\beta^-$ decay of neutron-rich spallation fragments is absent for proton primaries, grows to $\approx\!3.8$ for alpha, peaks at $\approx\!3.9$ for silicon, and reaches $\approx\!6.5$ for iron at intermediate layers. The nuclear fragment inventory grows progressively
richer with primary mass, with iron spanning five atomic-number groups from light clusters ($d$, $t$, $^3$He, $\alpha$) to near-projectile vanadium, chromium, manganese, and iron isotopes.

Regarding the differential flux and integrated yields, alpha and proton primaries jointly dominate the emerging radiation field, accounting for $\approx\!96\%$ of the total integrated gamma-ray and neutrino fluxes above 100\,MeV. Alpha particles produce the highest absolute gamma-ray flux ($0.125$\,cm$^{-2}$\,s$^{-1}$\,sr$^{-1}$), followed by protons ($6.71\times10^{-2}$\,cm$^{-2}$\,s$^{-1}$\,sr$^{-1}$); the corresponding iron contribution ($1.14\times10^{-3}$\,cm$^{-2}$\,s$^{-1}$\,sr$^{-1}$) is $\sim\!59\times$ below protons. The total neutrino fluxes for alpha and proton primaries are $0.275$ and $0.191$\,cm$^{-2}$\,s$^{-1}$\,sr$^{-1}$ above 100\,MeV. A key composition-diagnostic signature is identified in the electron-neutrino sector: the $\nu_e/\bar\nu_e$ ratio above 100\,MeV is $\approx\!6.4$ for proton primaries and decreases to $\approx\!2.8$ for the $N=Z$ nuclei, encoding the isospin content of the CR beam in a directly observable flux ratio. Secondary protons are the dominant hadronic contribution for all primaries heavier than protons, exceeding the gamma-ray flux by a factor of $\approx\!3.5$--$4.5$ above 100\,MeV. Light nuclear clusters ($d$, $t$, $^3$He) contribute at the $\sim\!32\%$ level of the secondary proton flux for alpha primaries, while heavy nuclear fragments
($Z\geq3$) remain one to two orders of magnitude below the secondary proton channel.

The gamma-ray spectra are dominated by the hadronic $\pi^0\to\gamma\gamma$ continuum above $\sim\!200$\,MeV and by nuclear de-excitation lines (4.438\,MeV, 2.223\,MeV) at lower energies. For a cloud of the simulated mass and size at 140\,pc, the total gamma-ray flux above 100\,MeV is $\sim\!4\times10^{-3}$\,ph\,cm$^{-2}$\,s$^{-1}$, well above the Fermi-LAT sensitivity for extended sources. At TeV--PeV energies, the predicted power-law index of $\Gamma\approx2.7$--$2.9$ is accessible to LHAASO and HAWC and will be precisely measured by CTAO. The simulated $\nu_\mu+\bar\nu_\mu$ flux from a cloud at 300\,pc at 1\,TeV falls within an order of magnitude of the IceCube-Gen2 point-source sensitivity threshold~\citep{abbasi2021icecubegen2}, suggesting that individual GMCs within a few hundred parsecs could contribute measurable signals to future high-energy neutrino observatories. KM3NeT/ARCA~\citep{adrianmartinez2016km3net} provides complementary Southern-sky coverage.

The framework can be extended by including a spatially varying CR spectrum enhanced near supernova remnants (W44, IC~443~\citep{Ackermann2013}); treating CR diffusion through the cloud column self-consistently; injecting secondary CR species (e.g., $d$, ${}^{3}\mathrm{He}$, Li, Be, B, sub-Fe) directly as projectiles, which would add a pre-existing interstellar secondary component on top of the in-cloud secondary production already computed here, though this contribution is expected to be small given the already sub-percent-level primary intensities of Si and Fe; and extending the cloud grid to a range of masses and density profiles to enable population-level predictions for the diffuse neutrino and gamma-ray emission from unresolved Galactic molecular cloud ensembles, directly relevant to the IceCube Galactic plane signal~\citep{IceCube2023} and future CTAO Galactic plane surveys~\citep{CTAConsortium2019}.

\appendix
\section{Per-Species Secondary Production Rates}
\label{app:production}

\begin{figure*}[htb]
  \centering
  \includegraphics[width=\textwidth]{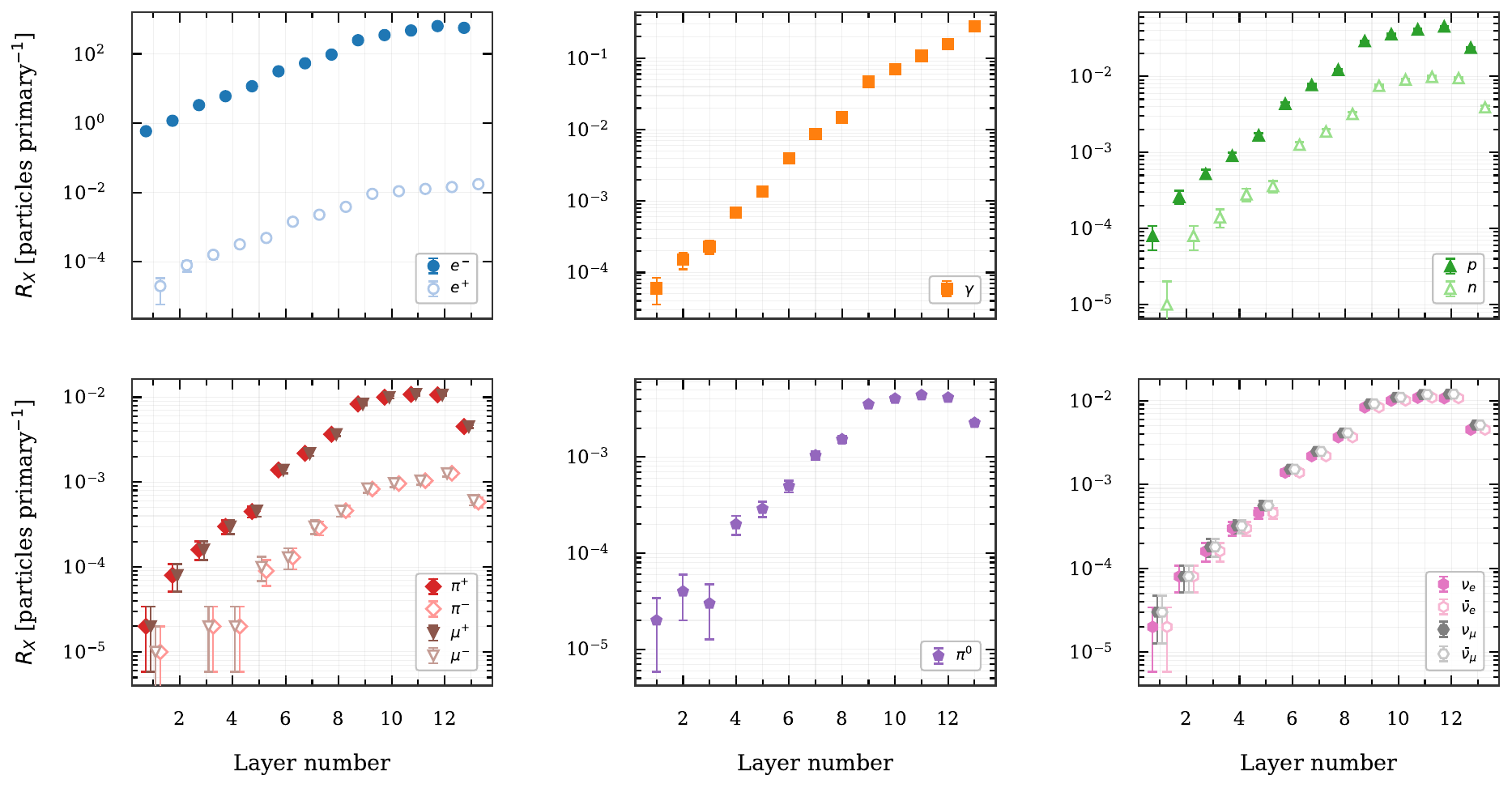}
  \caption{Secondary particle production rate $R_X(L)$ (particles per primary proton event, Eq.~\ref{eq:rate}) in each of the 13 spherical shells of the molecular cloud model, for six secondary categories: electrons and positrons (top left), photons (top right), nucleons
  (middle left), charged pions and muons (middle right), neutral pions (bottom left), and neutrinos (bottom right). Each species is shown with a distinct color and marker; filled symbols denote particles and open symbols denote antiparticles or neutral partners. Error bars represent the Poisson statistical uncertainty $\sigma_{R_X} = \sqrt{\sum N_X^{\rm created}}/N_{\rm sim}$ (Eq.~\ref{eq:rate_sem}). The layer number increases from the diffuse outer envelope (layer~1, $\rho \approx 6.5\times10^{-22}$~g~cm$^{-3}$) to the dense protostellar core (layer~13, $\rho \approx 5.7\times10^{-15}$~g~cm$^{-3}$), following Table~\ref{tab:layers}. Key benchmark values are listed in Table~\ref{tab:production_proton}.}
  \label{fig:prod_proton}
\end{figure*}

\begin{figure*}[htb]
  \centering
  \includegraphics[width=\textwidth]{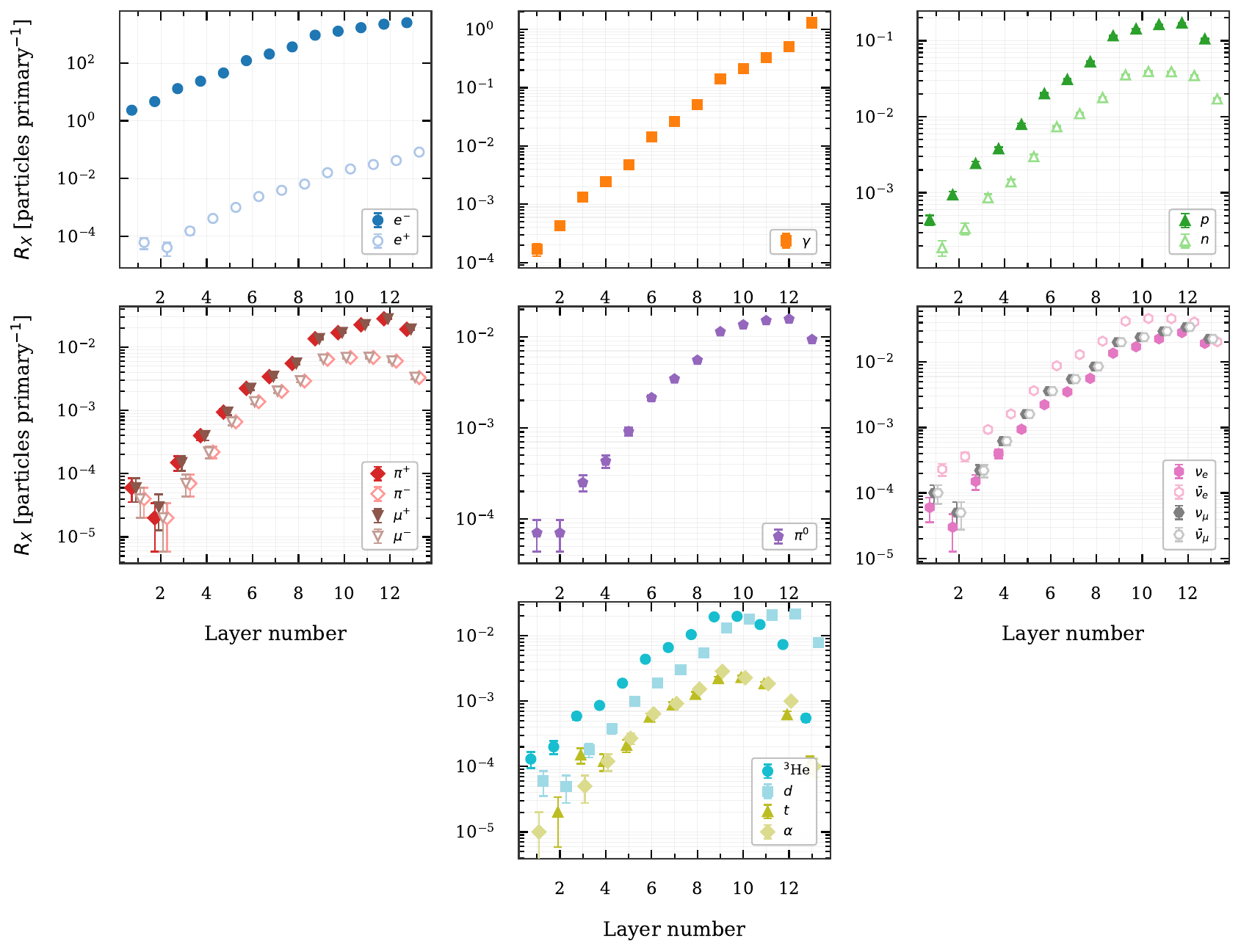}
  \caption{Secondary particle production rate $R_X(L)$ (particles per primary alpha event, Eq.~\ref{eq:rate}) in each of the 13 spherical shells of the molecular cloud model. Panels show electrons and positrons (top left), photons (top right), nucleons (middle left),
  charged pions and muons (middle right), neutral pions (third row left), neutrinos (third row right), and nuclear fragments $^3$He, $d$, $t$, $\alpha_{\rm sec}$ (bottom left). Filled symbols denote particles; open symbols denote antiparticles or neutral partners. Error bars represent the Poisson statistical uncertainty $\sigma_{R_X} = \sqrt{\sum N_X^{\rm created}}/N_{\rm sim}$ (Eq.~\ref{eq:rate_sem}). The nuclear fragment panel is unique to alpha and heavier primaries and is absent in the proton case. Key benchmark values are listed in Table~\ref{tab:production_alpha}.}
  \label{fig:prod_alpha}
\end{figure*}

\begin{figure*}[htb]
  \centering
  \includegraphics[width=\textwidth]{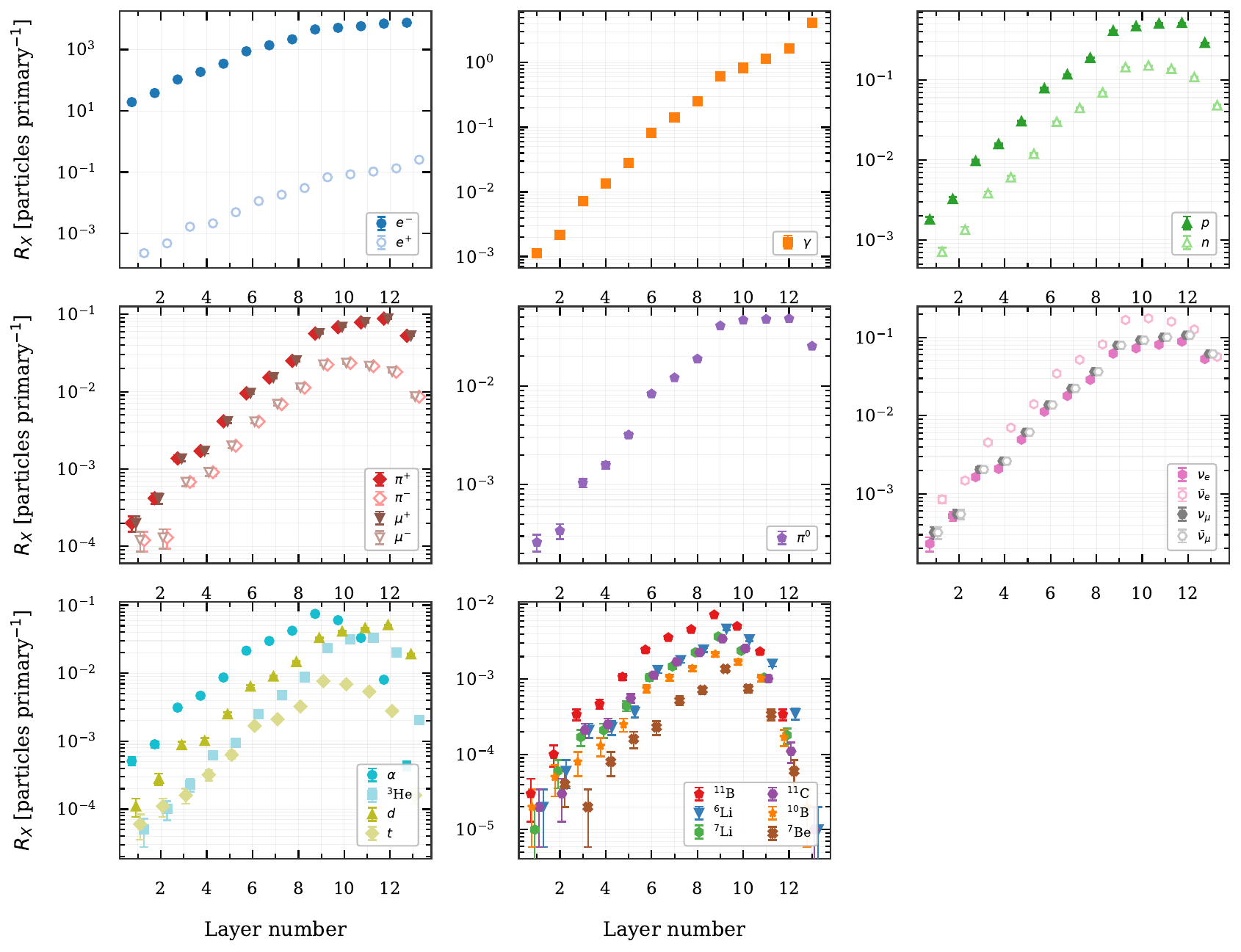}
  \caption{Secondary particle production rate $R_X(L)$ (particles per primary carbon event, Eq.~\ref{eq:rate}) in each of the 13 spherical shells of the molecular cloud model. Panels show electrons and positrons (top left), photons (top right), nucleons (middle left),
  charged pions and muons (middle right), neutral pions (third row left), neutrinos (third row right), and nuclear fragments $\alpha$, $^3$He, $d$, $t$, $^{11}$B, $^6$Li, $^7$Li, $^{11}$C, $^{10}$B, $^7$Be (bottom left). Filled symbols denote particles; open symbols denote antiparticles or neutral partners. Error bars represent the Poisson statistical uncertainty
  $\sigma_{R_X} = \sqrt{\sum N_X^{\rm created}}/N_{\rm sim}$ (Eq.~\ref{eq:rate_sem}). Key benchmark values are listed in Table~\ref{tab:production_carbon}.}
  \label{fig:prod_carbon}
\end{figure*}

\begin{figure*}[htb]
  \centering
  \includegraphics[width=\textwidth]{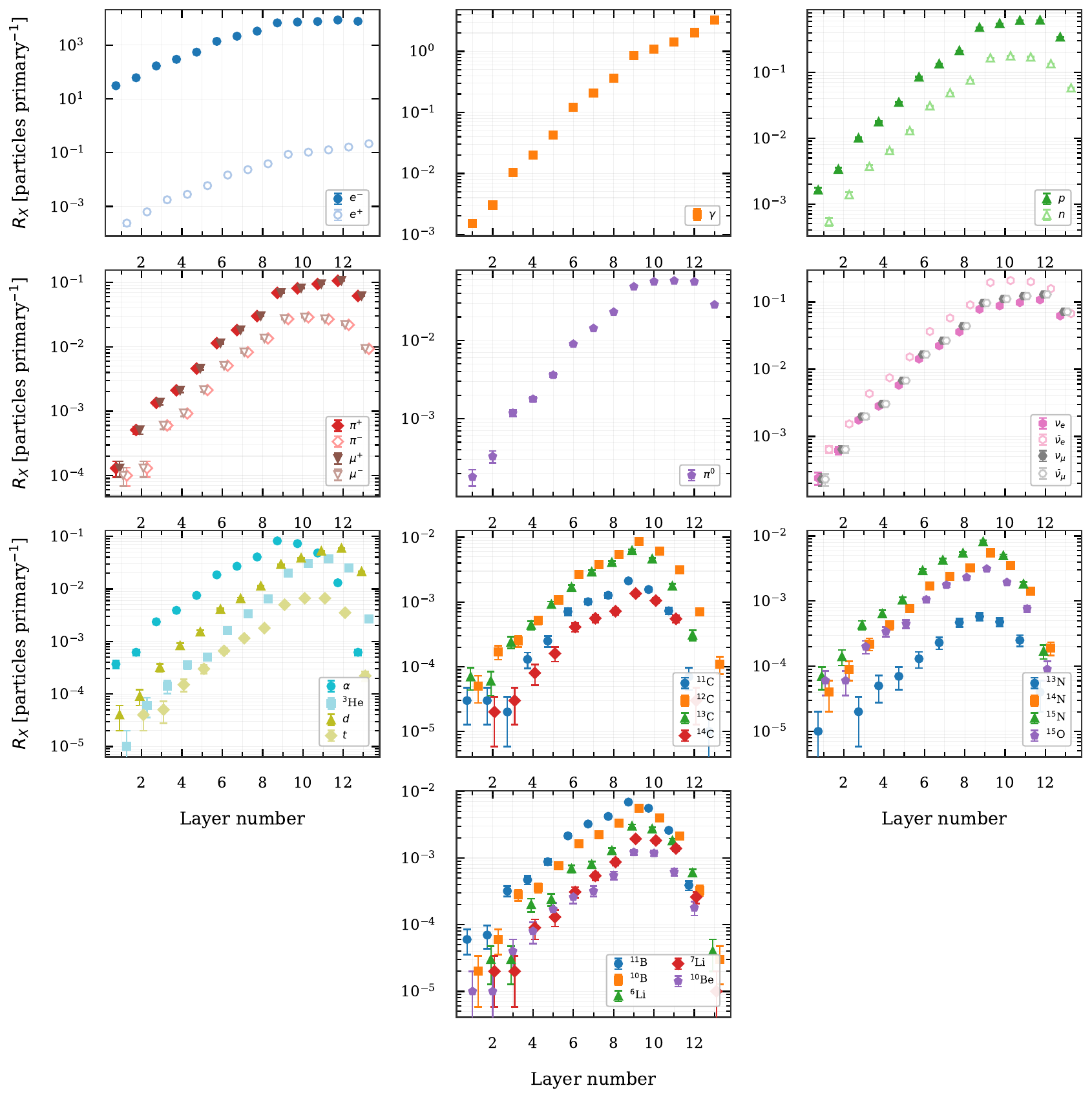}
  \caption{Secondary particle production rate $R_X(L)$ (particles per primary oxygen event, Eq.~\ref{eq:rate}) in each of the 13 spherical shells of the molecular cloud model. Panels show electrons and positrons (row~1, left), photons (row~1, right), nucleons (row~2,
  left), charged pions and muons (row~2, right), neutral pions (row~3, left), neutrinos (row~3, right), light nuclear clusters $\alpha$, $^3$He, $d$, $t$ (row~4, left), C/N/O isotope fragments (row~4, right), and B/Li/Be spallation products (row~5, left). The nuclear fragment suite is split into three dedicated panels for clarity, reflecting the richer spallation spectrum of oxygen relative to lighter primaries. Filled symbols denote particles; open symbols denote antiparticles or neutral partners. Error bars represent the Poisson statistical uncertainty $\sigma_{R_X} = \sqrt{\sum N_X^{\rm created}}/N_{\rm sim}$ (Eq.~\ref{eq:rate_sem}). Key benchmark values are listed in Table~\ref{tab:production_oxygen}.}
  \label{fig:prod_oxygen}
\end{figure*}

\begin{figure*}[htb]
  \centering
  \includegraphics[width=\textwidth]{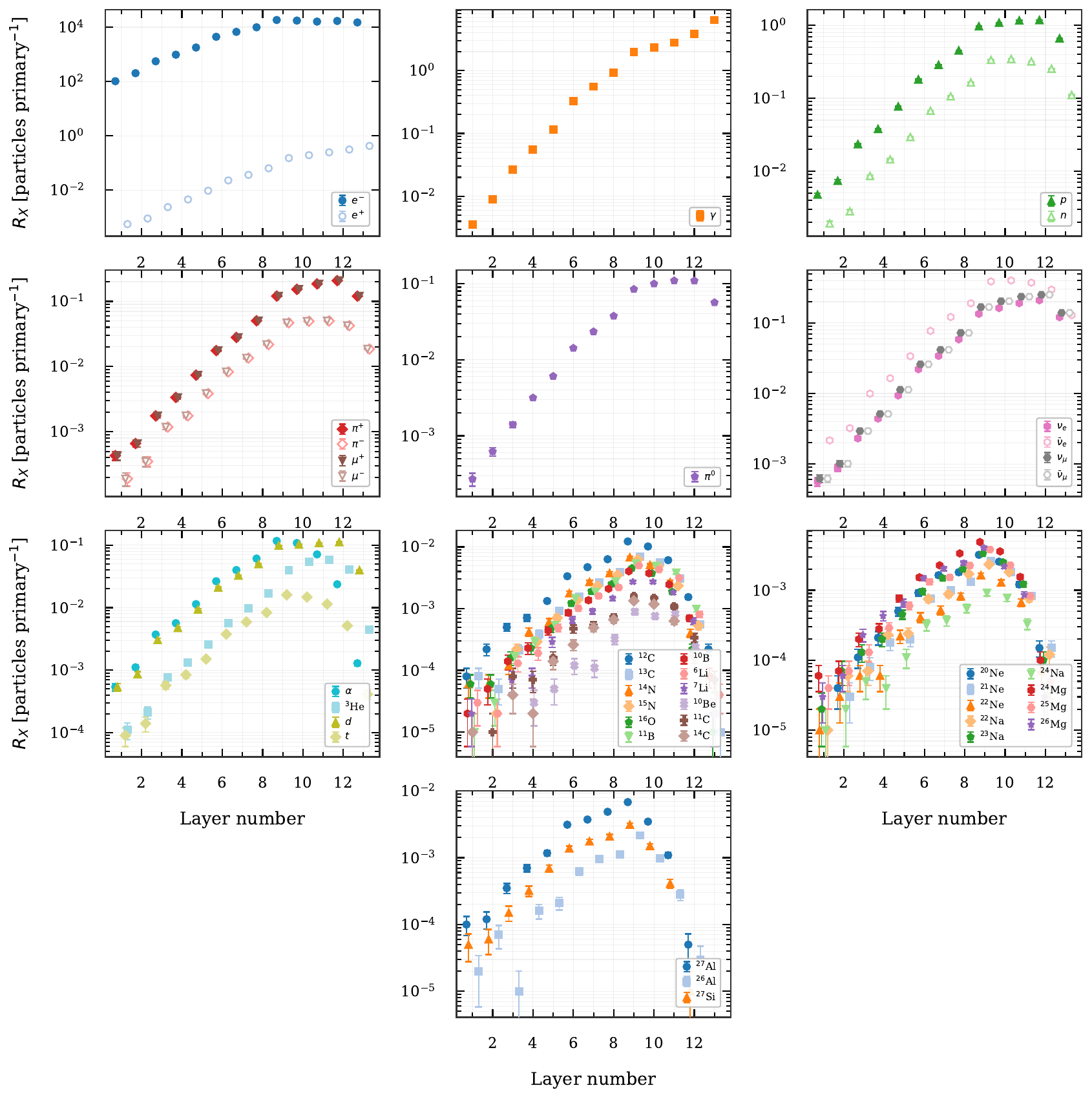}
  \caption{Secondary particle production rate $R_X(L)$ (particles per primary silicon event, Eq.~\ref{eq:rate}) in each of the 13 spherical shells of the molecular cloud model. Panels show electrons and positrons (row~1, left), photons (row~1, right), nucleons (row~2, left), charged pions and muons (row~2, right), neutral pions (row~3, left), neutrinos (row~3, right), light nuclear clusters $\alpha$, $^3$He, $d$, $t$ (row~4, left), CNO isotope fragments $Z=5$--$8$ (row~4, right), Ne/Na/Mg isotope fragments $Z=9$--$12$ (row~5, left), and Al/Si near-projectile fragments $Z=13$--$14$ (row~5, right). Silicon produces the richest fragment spectrum of all primaries, spanning four distinct mass regions from light clusters to near-projectile single-nucleon-removal products. Filled symbols denote particles; open symbols denote antiparticles or neutral partners. Error bars represent the Poisson statistical uncertainty $\sigma_{R_X} = \sqrt{\sum N_X^{\rm created}}/N_{\rm sim}$ (Eq.~\ref{eq:rate_sem}). Key benchmark values are listed in Table~\ref{tab:production_silicon}.}
  \label{fig:prod_silicon}
\end{figure*}

\begin{figure*}[htb]
  \centering
  \includegraphics[width=\textwidth]{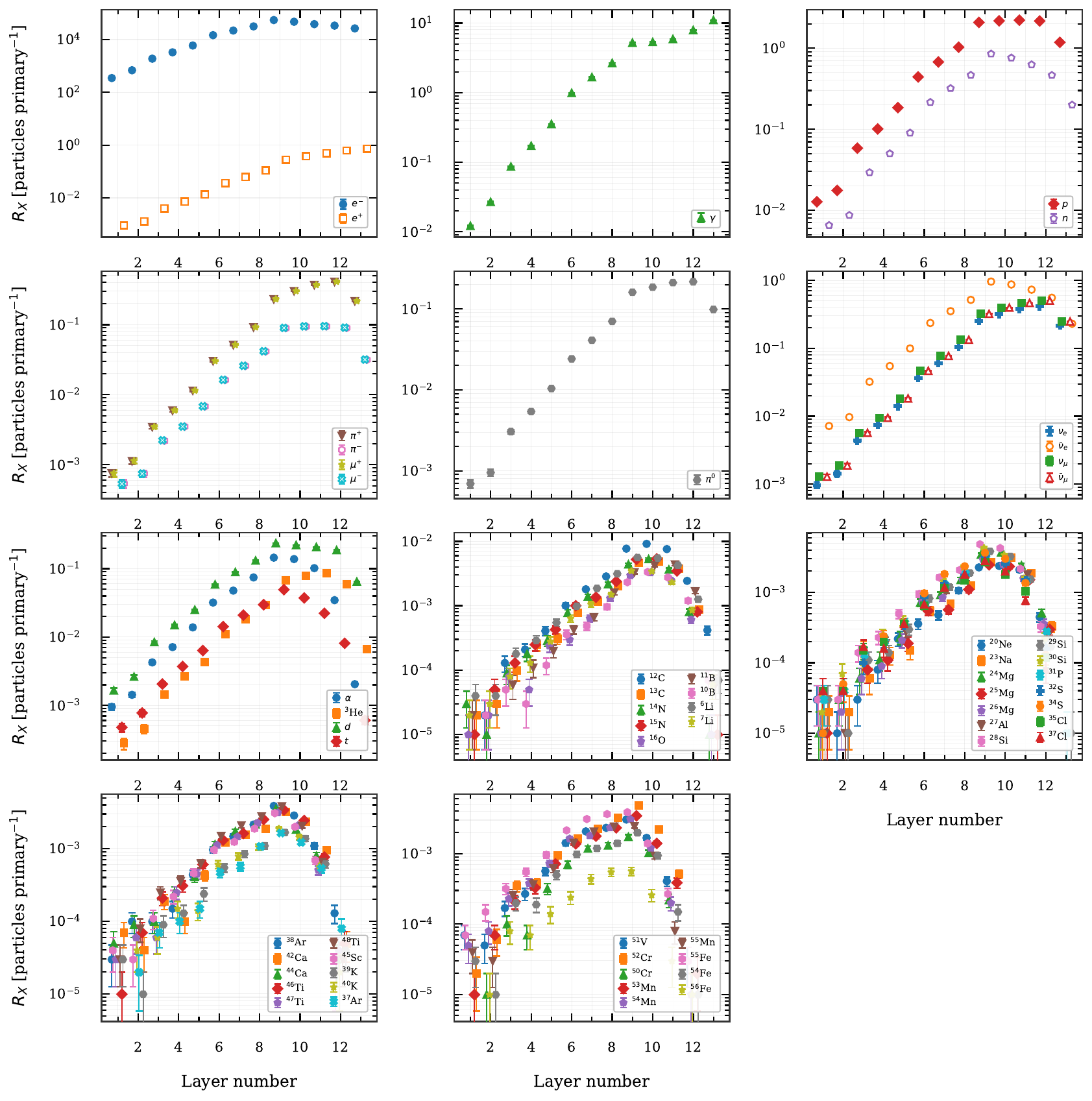}
  \caption{Secondary particle production rate $R_X(L)$ (particles per primary iron event, Eq.~\ref{eq:rate}) in each of the 13 spherical shells of the molecular cloud model. Panels show electrons and positrons (row~1, left), photons (row~1, right), nucleons (row~2,
  left), charged pions and muons (row~2, right), neutral pions (row~3, left), neutrinos (row~3, right), light nuclear clusters $\alpha$, $^3$He, $d$, $t$ (row~4, left), CNO isotope fragments $Z=5$--$8$ (row~4, right), Ne--Cl isotope fragments $Z=9$--$17$ (row~5, left),
  Ar--Ti isotope fragments $Z=17$--$22$ (row~5, right), and V--Fe near-projectile fragments $Z=23$--$26$ (row~6, left). Iron produces the most extensive secondary spectrum of all primaries, with five distinct fragment mass regions spanning from light clusters to single-nucleon-removal near-projectile residues. Filled symbols denote particles; open symbols denote antiparticles or neutral partners. Error bars represent the Poisson statistical uncertainty $\sigma_{R_X} = \sqrt{\sum N_X^{\rm created}}/N_{\rm sim}$ (Eq.~\ref{eq:rate_sem}). Key benchmark values are listed in Table~\ref{tab:production_iron}.}
  \label{fig:prod_iron}
\end{figure*}

This appendix collects the complete per-layer secondary production rate $R_X(L)$ (Eq.~\ref{eq:rate}) figures and benchmark tables for all six primary CR species (proton, alpha, carbon, oxygen, silicon, iron), summarized in the main text in Section~\ref{sec:part_prod}. The material is organized for reference rather than sequential reading: each species is presented as a self-contained figure-table pair (Figs.~\ref{fig:prod_proton}--\ref{fig:prod_iron}, Tables~\ref{tab:production_proton}--\ref{tab:production_iron}), so that a reader interested in a single primary species, for example, to benchmark an independent Geant4 setup, to estimate a specific secondary yield for a multi-messenger source candidate, or to extract isotope-resolved spallation fragment rates not tabulated elsewhere, can consult the corresponding panel directly without needing the other five. The proton case (Fig.~\ref{fig:prod_proton}, Table~\ref{tab:production_proton}) is discussed in full in Section~\ref{sec:production_common} of the main text and is repeated here for completeness alongside the other five species.

% ── Table: proton ─────────────────────────────────────────────────────────────
\begin{table}[htbp]
\caption{Secondary particle production rates $R_X$ (particles per primary proton event, Eq.~\ref{eq:rate}) in the molecular cloud model. Listed for each species are the rate at the outermost shell $R_X(1)$, the peak rate $R_X^{\rm peak}$ and the layer at which it occurs
$L^{\rm peak}$, and the rate at the dense core $R_X(13)$. Dashes indicate rates below $10^{-6}$~primary$^{-1}$.}
\label{tab:production_proton}
\begin{ruledtabular}
\renewcommand{\arraystretch}{1.3}
\begin{tabular}{lcccc}
Species
  & $R_X(1)$
  & $R_X^{\rm peak}$
  & $L^{\rm peak}$
  & $R_X(13)$ \\
\hline
$e^{-}$           & $5.89\times10^{-1}$ & $6.38\times10^{2}$  & 12 & $5.67\times10^{2}$  \\
$e^{+}$           & $2.0\times10^{-5}$  & $1.74\times10^{-2}$ & 13 & $1.74\times10^{-2}$ \\
$\gamma$          & $6.0\times10^{-5}$  & $2.81\times10^{-1}$ & 13 & $2.81\times10^{-1}$ \\
$p$ (sec.)        & $8.0\times10^{-5}$  & $4.51\times10^{-2}$ & 12 & $2.37\times10^{-2}$ \\
$n$               & $1.0\times10^{-5}$  & $9.84\times10^{-3}$ & 11 & $3.91\times10^{-3}$ \\
$\pi^{+}$         & $2.0\times10^{-5}$  & $1.08\times10^{-2}$ & 11 & $4.51\times10^{-3}$ \\
$\pi^{-}$         & $1.0\times10^{-5}$  & $1.27\times10^{-3}$ & 12 & $5.80\times10^{-4}$ \\
$\pi^{0}$         & $2.0\times10^{-5}$  & $4.41\times10^{-3}$ & 11 & $2.27\times10^{-3}$ \\
$\mu^{+}$         & $2.0\times10^{-5}$  & $1.08\times10^{-2}$ & 11 & $4.52\times10^{-3}$ \\
$\mu^{-}$         & $1.0\times10^{-5}$  & $1.27\times10^{-3}$ & 12 & $6.10\times10^{-4}$ \\
$\nu_{e}$         & $2.0\times10^{-5}$  & $1.09\times10^{-2}$ & 11 & $4.52\times10^{-3}$ \\
$\bar{\nu}_{e}$   & $2.0\times10^{-5}$  & $1.09\times10^{-2}$ & 11 & $4.52\times10^{-3}$ \\
$\nu_{\mu}$       & $3.0\times10^{-5}$  & $1.20\times10^{-2}$ & 12 & $5.13\times10^{-3}$ \\
$\bar{\nu}_{\mu}$ & $3.0\times10^{-5}$  & $1.20\times10^{-2}$ & 12 & $5.13\times10^{-3}$ \\
\end{tabular}
\end{ruledtabular}
\end{table}

% ── Figure: proton ────────────────────────────────────────────────────────────

% ── Table: alpha ──────────────────────────────────────────────────────────────
\begin{table}[htbp]
\caption{Secondary particle production rates $R_X$ (particles per primary alpha event, Eq.~\ref{eq:rate}) in the molecular cloud model. Listed for each species are the rate at the outermost shell $R_X(1)$, the peak rate $R_X^{\rm peak}$ and the layer at which it occurs $L^{\rm peak}$, and the rate at the dense core $R_X(13)$. The lower block contains nuclear fragments produced by projectile break-up and target spallation, absent for proton primaries. Dashes indicate rates below $10^{-6}$~primary$^{-1}$.}
\label{tab:production_alpha}
\begin{ruledtabular}
\renewcommand{\arraystretch}{1.3}
\begin{tabular}{lcccc}
Species
  & $R_X(1)$
  & $R_X^{\rm peak}$
  & $L^{\rm peak}$
  & $R_X(13)$ \\
\hline
$e^{-}$              & $2.33\times10^{0}$  & $2.54\times10^{3}$  & 13 & $2.54\times10^{3}$  \\
$e^{+}$              & $6.0\times10^{-5}$  & $8.22\times10^{-2}$ & 13 & $8.22\times10^{-2}$ \\
$\gamma$             & $1.7\times10^{-4}$  & $1.30\times10^{0}$  & 13 & $1.30\times10^{0}$  \\
$p$ (sec.)           & $4.4\times10^{-4}$  & $1.71\times10^{-1}$ & 12 & $1.05\times10^{-1}$ \\
$n$                  & $1.9\times10^{-4}$  & $3.93\times10^{-2}$ & 10 & $1.71\times10^{-2}$ \\
$\pi^{+}$            & $6.0\times10^{-5}$  & $2.80\times10^{-2}$ & 12 & $1.92\times10^{-2}$ \\
$\pi^{-}$            & $4.0\times10^{-5}$  & $6.86\times10^{-3}$ & 11 & $3.30\times10^{-3}$ \\
$\pi^{0}$            & $7.0\times10^{-5}$  & $1.56\times10^{-2}$ & 12 & $9.33\times10^{-3}$ \\
$\mu^{+}$            & $6.0\times10^{-5}$  & $2.82\times10^{-2}$ & 12 & $1.93\times10^{-2}$ \\
$\mu^{-}$            & $4.0\times10^{-5}$  & $6.90\times10^{-3}$ & 11 & $3.33\times10^{-3}$ \\
$\nu_{e}$            & $6.0\times10^{-5}$  & $2.82\times10^{-2}$ & 12 & $1.93\times10^{-2}$ \\
$\bar{\nu}_{e}$      & $2.3\times10^{-4}$  & $4.62\times10^{-2}$ & 10 & $2.04\times10^{-2}$ \\
$\nu_{\mu}$          & $1.0\times10^{-4}$  & $3.42\times10^{-2}$ & 12 & $2.26\times10^{-2}$ \\
$\bar{\nu}_{\mu}$    & $1.0\times10^{-4}$  & $3.42\times10^{-2}$ & 12 & $2.26\times10^{-2}$ \\
\hline
$^{3}$He             & $1.3\times10^{-4}$  & $1.98\times10^{-2}$ & 10 & $5.5\times10^{-4}$  \\
$d$                  & $6.0\times10^{-5}$  & $2.14\times10^{-2}$ & 12 & $7.81\times10^{-3}$ \\
$t$                  & \multicolumn{1}{c}{---} & $2.29\times10^{-3}$ & 10 & $1.1\times10^{-4}$ \\
$\alpha_{\rm sec}$   & $1.0\times10^{-5}$  & $2.85\times10^{-3}$ &  9 & $1.0\times10^{-4}$  \\
\end{tabular}
\end{ruledtabular}
\end{table}

% ── Figure: alpha ─────────────────────────────────────────────────────────────

% ── Table: carbon ─────────────────────────────────────────────────────────────
\begin{table}[htbp]
\caption{Secondary particle production rates $R_X$ (particles per primary carbon event, Eq.~\ref{eq:rate}) in the molecular cloud model. Listed for each species are the rate at the outermost shell $R_X(1)$, the peak rate $R_X^{\rm peak}$ and the layer at which it occurs
$L^{\rm peak}$, and the rate at the dense core $R_X(13)$. The lower block lists nuclear fragments from projectile spallation. Dashes indicate rates below $10^{-6}$~primary$^{-1}$.}
\label{tab:production_carbon}
\begin{ruledtabular}
\renewcommand{\arraystretch}{1.3}
\begin{tabular}{lcccc}
Species
  & $R_X(1)$
  & $R_X^{\rm peak}$
  & $L^{\rm peak}$
  & $R_X(13)$ \\
\hline
$e^{-}$              & $1.93\times10^{1}$  & $7.51\times10^{3}$  & 13 & $7.51\times10^{3}$  \\
$e^{+}$              & $2.3\times10^{-4}$  & $2.56\times10^{-1}$ & 13 & $2.56\times10^{-1}$ \\
$\gamma$             & $1.12\times10^{-3}$ & $4.14\times10^{0}$  & 13 & $4.14\times10^{0}$  \\
$p$ (sec.)           & $1.8\times10^{-3}$  & $5.16\times10^{-1}$ & 12 & $2.91\times10^{-1}$ \\
$n$                  & $7.1\times10^{-4}$  & $1.51\times10^{-1}$ & 10 & $4.81\times10^{-2}$ \\
$\pi^{+}$            & $2.0\times10^{-4}$  & $8.80\times10^{-2}$ & 12 & $5.28\times10^{-2}$ \\
$\pi^{-}$            & $1.2\times10^{-4}$  & $2.35\times10^{-2}$ & 10 & $8.61\times10^{-3}$ \\
$\pi^{0}$            & $2.6\times10^{-4}$  & $4.79\times10^{-2}$ & 12 & $2.53\times10^{-2}$ \\
$\mu^{+}$            & $2.0\times10^{-4}$  & $8.85\times10^{-2}$ & 12 & $5.31\times10^{-2}$ \\
$\mu^{-}$            & $1.2\times10^{-4}$  & $2.36\times10^{-2}$ & 10 & $8.70\times10^{-3}$ \\
$\nu_{e}$            & $2.3\times10^{-4}$  & $8.89\times10^{-2}$ & 12 & $5.31\times10^{-2}$ \\
$\bar{\nu}_{e}$      & $8.5\times10^{-4}$  & $1.76\times10^{-1}$ & 10 & $5.67\times10^{-2}$ \\
$\nu_{\mu}$          & $3.2\times10^{-4}$  & $1.07\times10^{-1}$ & 12 & $6.18\times10^{-2}$ \\
$\bar{\nu}_{\mu}$    & $3.2\times10^{-4}$  & $1.07\times10^{-1}$ & 12 & $6.18\times10^{-2}$ \\
\hline
$\alpha$             & $5.1\times10^{-4}$  & $7.46\times10^{-2}$ &  9 & $4.4\times10^{-4}$  \\
$^{3}$He             & $5.0\times10^{-5}$  & $3.29\times10^{-2}$ & 11 & $2.05\times10^{-3}$ \\
$d$                  & $1.1\times10^{-4}$  & $5.12\times10^{-2}$ & 12 & $1.90\times10^{-2}$ \\
$t$                  & $6.0\times10^{-5}$  & $7.64\times10^{-3}$ &  9 & $1.6\times10^{-4}$  \\
$^{11}$B             & $3.0\times10^{-5}$  & $7.19\times10^{-3}$ &  9 & \multicolumn{1}{c}{---} \\
$^{6}$Li             & $2.0\times10^{-5}$  & $4.68\times10^{-3}$ &  9 & $1.0\times10^{-5}$  \\
$^{7}$Li             & $1.0\times10^{-5}$  & $3.68\times10^{-3}$ &  9 & \multicolumn{1}{c}{---} \\
$^{11}$C             & $2.0\times10^{-5}$  & $3.44\times10^{-3}$ &  9 & $1.0\times10^{-5}$  \\
$^{10}$B             & $2.0\times10^{-5}$  & $2.16\times10^{-3}$ &  9 & $2.0\times10^{-5}$  \\
$^{7}$Be             & \multicolumn{1}{c}{---} & $1.37\times10^{-3}$ & 9 & \multicolumn{1}{c}{---} \\
\end{tabular}
\end{ruledtabular}
\end{table}

% ── Figure: carbon ────────────────────────────────────────────────────────────

% ── Table: oxygen ─────────────────────────────────────────────────────────────
\begin{table}[htbp]
\caption{Secondary particle production rates $R_X$ (particles per primary oxygen event, Eq.~\ref{eq:rate}) in the molecular cloud model. Listed for each species are the rate at the outermost shell $R_X(1)$, the peak rate $R_X^{\rm peak}$ and the layer at which it occurs
$L^{\rm peak}$, and the rate at the dense core $R_X(13)$. The lower blocks list nuclear fragments: light clusters ($\alpha$, $^3$He, $d$, $t$), C/N/O isotopes near the projectile mass, and B/Li/Be spallation products. Dashes indicate rates below $10^{-6}$~primary$^{-1}$.}
\label{tab:production_oxygen}
\begin{ruledtabular}
\renewcommand{\arraystretch}{1.3}
\begin{tabular}{lcccc}
Species
  & $R_X(1)$
  & $R_X^{\rm peak}$
  & $L^{\rm peak}$
  & $R_X(13)$ \\
\hline
$e^{-}$              & $3.11\times10^{1}$  & $8.64\times10^{3}$  & 12 & $7.73\times10^{3}$  \\
$e^{+}$              & $2.4\times10^{-4}$  & $2.15\times10^{-1}$ & 13 & $2.15\times10^{-1}$ \\
$\gamma$             & $1.51\times10^{-3}$ & $3.26\times10^{0}$  & 13 & $3.26\times10^{0}$  \\
$p$ (sec.)           & $1.63\times10^{-3}$ & $6.23\times10^{-1}$ & 12 & $3.45\times10^{-1}$ \\
$n$                  & $5.4\times10^{-4}$  & $1.78\times10^{-1}$ & 10 & $5.80\times10^{-2}$ \\
$\pi^{+}$            & $1.3\times10^{-4}$  & $1.07\times10^{-1}$ & 12 & $6.18\times10^{-2}$ \\
$\pi^{-}$            & $1.0\times10^{-4}$  & $2.87\times10^{-2}$ & 10 & $9.32\times10^{-3}$ \\
$\pi^{0}$            & $1.8\times10^{-4}$  & $5.79\times10^{-2}$ & 11 & $2.86\times10^{-2}$ \\
$\mu^{+}$            & $1.3\times10^{-4}$  & $1.07\times10^{-1}$ & 12 & $6.21\times10^{-2}$ \\
$\mu^{-}$            & $1.0\times10^{-4}$  & $2.89\times10^{-2}$ & 10 & $9.37\times10^{-3}$ \\
$\nu_{e}$            & $2.4\times10^{-4}$  & $1.08\times10^{-1}$ & 12 & $6.22\times10^{-2}$ \\
$\bar{\nu}_{e}$      & $6.4\times10^{-4}$  & $2.08\times10^{-1}$ & 10 & $6.72\times10^{-2}$ \\
$\nu_{\mu}$          & $2.3\times10^{-4}$  & $1.29\times10^{-1}$ & 12 & $7.15\times10^{-2}$ \\
$\bar{\nu}_{\mu}$    & $2.3\times10^{-4}$  & $1.29\times10^{-1}$ & 12 & $7.15\times10^{-2}$ \\
\hline
\multicolumn{5}{l}{\textit{Light nuclear clusters}} \\
$\alpha$             & $3.7\times10^{-4}$  & $8.18\times10^{-2}$ &  9 & $6.2\times10^{-4}$  \\
$^{3}$He             & $1.0\times10^{-5}$  & $3.69\times10^{-2}$ & 11 & $2.67\times10^{-3}$ \\
$d$                  & $4.0\times10^{-5}$  & $5.95\times10^{-2}$ & 12 & $2.13\times10^{-2}$ \\
$t$                  & \multicolumn{1}{c}{---} & $6.63\times10^{-3}$ & 11 & $2.2\times10^{-4}$ \\
\hline
\multicolumn{5}{l}{\textit{C/N/O isotope fragments}} \\
$^{12}$C             & $5.0\times10^{-5}$  & $8.58\times10^{-3}$ &  9 & $1.1\times10^{-4}$  \\
$^{15}$N             & $7.0\times10^{-5}$  & $8.17\times10^{-3}$ &  9 & \multicolumn{1}{c}{---} \\
$^{13}$C             & $7.0\times10^{-5}$  & $6.24\times10^{-3}$ &  9 & \multicolumn{1}{c}{---} \\
$^{14}$N             & $4.0\times10^{-5}$  & $5.53\times10^{-3}$ &  9 & \multicolumn{1}{c}{---} \\
$^{15}$O             & $6.0\times10^{-5}$  & $3.12\times10^{-3}$ &  9 & \multicolumn{1}{c}{---} \\
$^{11}$C             & $3.0\times10^{-5}$  & $2.12\times10^{-3}$ &  9 & $1.0\times10^{-5}$  \\
$^{14}$C             & \multicolumn{1}{c}{---} & $1.35\times10^{-3}$ & 9 & \multicolumn{1}{c}{---} \\
$^{13}$N             & $1.0\times10^{-5}$  & $5.8\times10^{-4}$  &  9 & \multicolumn{1}{c}{---} \\
\hline
\multicolumn{5}{l}{\textit{B/Li/Be spallation fragments}} \\
$^{11}$B             & $6.0\times10^{-5}$  & $6.90\times10^{-3}$ &  9 & \multicolumn{1}{c}{---} \\
$^{10}$B             & $2.0\times10^{-5}$  & $5.62\times10^{-3}$ &  9 & $3.0\times10^{-5}$  \\
$^{6}$Li             & \multicolumn{1}{c}{---} & $3.01\times10^{-3}$ & 9 & $4.0\times10^{-5}$  \\
$^{7}$Li             & \multicolumn{1}{c}{---} & $1.94\times10^{-3}$ & 9 & $1.0\times10^{-5}$  \\
$^{10}$Be            & $1.0\times10^{-5}$  & $1.22\times10^{-3}$ &  9 & \multicolumn{1}{c}{---} \\
\end{tabular}
\end{ruledtabular}
\end{table}

% ── Figure: oxygen ────────────────────────────────────────────────────────────

% ── Table: silicon ────────────────────────────────────────────────────────────
\begin{table}[htbp]
\caption{Secondary particle production rates $R_X$ (particles per primary silicon event, Eq.~\ref{eq:rate}) in the molecular cloud model. Listed for each species are the rate at the outermost shell $R_X(1)$, the peak rate $R_X^{\rm peak}$ and the layer at which it occurs
$L^{\rm peak}$, and the rate at the dense core $R_X(13)$. Nuclear fragments are grouped into four blocks: light clusters, CNO isotopes ($Z=5$--$8$), Ne/Na/Mg isotopes ($Z=9$--$12$), and Al/Si isotopes ($Z=13$--$14$). Dashes indicate rates below $10^{-6}$~primary$^{-1}$.}
\label{tab:production_silicon}
\begin{ruledtabular}
\footnotesize
\renewcommand{\arraystretch}{1.05}
\begin{tabular}{lcccc}
Species
  & $R_X(1)$
  & $R_X^{\rm peak}$
  & $L^{\rm peak}$
  & $R_X(13)$ \\
\hline
$e^{-}$              & $1.02\times10^{2}$  & $1.84\times10^{4}$  &  9 & $1.50\times10^{4}$  \\
$e^{+}$              & $5.6\times10^{-4}$  & $4.23\times10^{-1}$ & 13 & $4.23\times10^{-1}$ \\
$\gamma$             & $3.58\times10^{-3}$ & $6.38\times10^{0}$  & 13 & $6.38\times10^{0}$  \\
$p$ (sec.)           & $4.76\times10^{-3}$ & $1.18\times10^{0}$  & 12 & $6.61\times10^{-1}$ \\
$n$                  & $1.92\times10^{-3}$ & $3.45\times10^{-1}$ & 10 & $1.11\times10^{-1}$ \\
$\pi^{+}$            & $4.3\times10^{-4}$  & $2.07\times10^{-1}$ & 12 & $1.20\times10^{-1}$ \\
$\pi^{-}$            & $1.9\times10^{-4}$  & $5.00\times10^{-2}$ & 11 & $1.85\times10^{-2}$ \\
$\pi^{0}$            & $2.7\times10^{-4}$  & $1.10\times10^{-1}$ & 11 & $5.65\times10^{-2}$ \\
$\mu^{+}$            & $4.3\times10^{-4}$  & $2.08\times10^{-1}$ & 12 & $1.21\times10^{-1}$ \\
$\mu^{-}$            & $1.9\times10^{-4}$  & $5.03\times10^{-2}$ & 11 & $1.86\times10^{-2}$ \\
$\nu_{e}$            & $5.6\times10^{-4}$  & $2.10\times10^{-1}$ & 12 & $1.21\times10^{-1}$ \\
$\bar{\nu}_{e}$      & $2.16\times10^{-3}$ & $4.00\times10^{-1}$ & 10 & $1.29\times10^{-1}$ \\
$\nu_{\mu}$          & $6.2\times10^{-4}$  & $2.51\times10^{-1}$ & 12 & $1.39\times10^{-1}$ \\
$\bar{\nu}_{\mu}$    & $6.2\times10^{-4}$  & $2.51\times10^{-1}$ & 12 & $1.39\times10^{-1}$ \\
\hline
\multicolumn{5}{l}{\textit{Light nuclear clusters}} \\
$\alpha$             & $5.4\times10^{-4}$  & $1.17\times10^{-1}$ &  9 & $1.29\times10^{-3}$ \\
$^{3}$He             & $1.1\times10^{-4}$  & $5.86\times10^{-2}$ & 11 & $4.50\times10^{-3}$ \\
$d$                  & $5.4\times10^{-4}$  & $1.12\times10^{-1}$ & 12 & $3.97\times10^{-2}$ \\
$t$                  & $9.0\times10^{-5}$  & $1.60\times10^{-2}$ &  9 & $4.1\times10^{-4}$  \\
\hline
\multicolumn{5}{l}{\textit{CNO isotope fragments ($Z=5$--$8$)}} \\
$^{12}$C             & $8.0\times10^{-5}$  & $1.23\times10^{-2}$ &  9 & $2.2\times10^{-4}$  \\
$^{13}$C             & $8.0\times10^{-5}$  & $6.90\times10^{-3}$ &  9 & $1.0\times10^{-5}$  \\
$^{14}$N             & $6.0\times10^{-5}$  & $6.77\times10^{-3}$ &  9 & \multicolumn{1}{c}{---} \\
$^{15}$N             & \multicolumn{1}{c}{---} & $6.26\times10^{-3}$ & 9 & \multicolumn{1}{c}{---} \\
$^{16}$O             & $6.0\times10^{-5}$  & $4.52\times10^{-3}$ &  9 & $1.0\times10^{-5}$  \\
$^{11}$B             & $1.0\times10^{-5}$  & $5.41\times10^{-3}$ &  9 & $4.0\times10^{-5}$  \\
$^{10}$B             & $2.0\times10^{-5}$  & $4.03\times10^{-3}$ &  9 & $8.0\times10^{-5}$  \\
$^{6}$Li             & $3.0\times10^{-5}$  & $4.99\times10^{-3}$ &  9 & $4.0\times10^{-5}$  \\
$^{7}$Li             & $2.0\times10^{-5}$  & $2.72\times10^{-3}$ &  9 & $2.0\times10^{-5}$  \\
$^{10}$Be            & \multicolumn{1}{c}{---} & $8.90\times10^{-4}$ & 9 & $2.0\times10^{-5}$  \\
$^{11}$C             & \multicolumn{1}{c}{---} & $1.60\times10^{-3}$ & 9 & $7.0\times10^{-5}$  \\
\hline
\multicolumn{5}{l}{\textit{Ne/Na/Mg isotope fragments ($Z=9$--$12$)}} \\
$^{20}$Ne            & \multicolumn{1}{c}{---} & $3.21\times10^{-3}$ & 9 & \multicolumn{1}{c}{---} \\
$^{21}$Ne            & \multicolumn{1}{c}{---} & $2.62\times10^{-3}$ & 9 & \multicolumn{1}{c}{---} \\
$^{22}$Ne            & $1.0\times10^{-5}$  & $1.64\times10^{-3}$ &  9 & \multicolumn{1}{c}{---} \\
$^{22}$Na            & $1.0\times10^{-5}$  & $2.34\times10^{-3}$ &  9 & \multicolumn{1}{c}{---} \\
$^{23}$Na            & $2.0\times10^{-5}$  & $3.34\times10^{-3}$ &  9 & \multicolumn{1}{c}{---} \\
$^{24}$Na            & $1.0\times10^{-5}$  & $9.20\times10^{-4}$ &  9 & \multicolumn{1}{c}{---} \\
$^{24}$Mg            & $6.0\times10^{-5}$  & $4.89\times10^{-3}$ &  9 & \multicolumn{1}{c}{---} \\
$^{25}$Mg            & $4.0\times10^{-5}$  & $3.81\times10^{-3}$ &  9 & \multicolumn{1}{c}{---} \\
$^{26}$Mg            & $3.0\times10^{-5}$  & $4.03\times10^{-3}$ &  9 & \multicolumn{1}{c}{---} \\
\hline
\multicolumn{5}{l}{\textit{Al/Si isotope fragments ($Z=13$--$14$)}} \\
$^{27}$Al            & $1.0\times10^{-4}$  & $6.80\times10^{-3}$ &  9 & \multicolumn{1}{c}{---} \\
$^{26}$Al            & $2.0\times10^{-5}$  & $2.16\times10^{-3}$ &  9 & \multicolumn{1}{c}{---} \\
$^{27}$Si            & $5.0\times10^{-5}$  & $3.13\times10^{-3}$ &  9 & \multicolumn{1}{c}{---} \\
\end{tabular}
\end{ruledtabular}
\end{table}

% ── Figure: silicon ───────────────────────────────────────────────────────────

% ── Table: iron ───────────────────────────────────────────────────────────────
\begin{table*}[htbp]
\caption{Secondary particle production rates $R_X$ (particles per primary iron event, Eq.~\ref{eq:rate}) in the molecular cloud model ($N_{\rm sim}=100{,}919$). Listed for each species are the rate at the outermost shell $R_X(1)$, the peak rate $R_X^{\rm peak}$ and the layer at which it occurs $L^{\rm peak}$, and the rate at the dense core $R_X(13)$. Nuclear fragments are grouped into five blocks by atomic number. Dashes indicate rates below $10^{-6}$~primary$^{-1}$.}
\label{tab:production_iron}
\begin{ruledtabular}
\footnotesize
\renewcommand{\arraystretch}{1.05}
\begin{tabular}{lcccc}
Species
  & $R_X(1)$
  & $R_X^{\rm peak}$
  & $L^{\rm peak}$
  & $R_X(13)$ \\
\hline
$e^{-}$              & $3.49\times10^{2}$  & $5.50\times10^{4}$  &  9 & $2.66\times10^{4}$  \\
$e^{+}$              & $9.0\times10^{-4}$  & $7.38\times10^{-1}$ & 13 & $7.38\times10^{-1}$ \\
$\gamma$             & $1.22\times10^{-2}$ & $1.10\times10^{1}$  & 13 & $1.10\times10^{1}$  \\
$p$ (sec.)           & $1.27\times10^{-2}$ & $2.22\times10^{0}$  & 11 & $1.18\times10^{0}$  \\
$n$                  & $6.51\times10^{-3}$ & $8.51\times10^{-1}$ &  9 & $1.99\times10^{-1}$ \\
$\pi^{+}$            & $7.53\times10^{-4}$ & $4.09\times10^{-1}$ & 12 & $2.16\times10^{-1}$ \\
$\pi^{-}$            & $5.35\times10^{-4}$ & $9.47\times10^{-2}$ & 11 & $3.15\times10^{-2}$ \\
$\pi^{0}$            & $6.94\times10^{-4}$ & $2.17\times10^{-1}$ & 12 & $9.85\times10^{-2}$ \\
$\mu^{+}$            & $7.53\times10^{-4}$ & $4.12\times10^{-1}$ & 12 & $2.17\times10^{-1}$ \\
$\mu^{-}$            & $5.35\times10^{-4}$ & $9.52\times10^{-2}$ & 11 & $3.17\times10^{-2}$ \\
$\nu_{e}$            & $9.71\times10^{-4}$ & $4.14\times10^{-1}$ & 12 & $2.17\times10^{-1}$ \\
$\bar{\nu}_{e}$      & $7.17\times10^{-3}$ & $9.60\times10^{-1}$ &  9 & $2.31\times10^{-1}$ \\
$\nu_{\mu}$          & $1.29\times10^{-3}$ & $5.02\times10^{-1}$ & 12 & $2.49\times10^{-1}$ \\
$\bar{\nu}_{\mu}$    & $1.29\times10^{-3}$ & $5.02\times10^{-1}$ & 12 & $2.49\times10^{-1}$ \\
\hline
\multicolumn{5}{l}{\textit{Light nuclear clusters}} \\
$\alpha$             & $9.5\times10^{-4}$  & $1.45\times10^{-1}$ &  9 & $2.04\times10^{-3}$ \\
$^{3}$He             & $2.8\times10^{-4}$  & $8.53\times10^{-2}$ & 11 & $6.67\times10^{-3}$ \\
$d$                  & $1.65\times10^{-3}$ & $2.37\times10^{-1}$ &  9 & $6.47\times10^{-2}$ \\
$t$                  & $4.8\times10^{-4}$  & $4.94\times10^{-2}$ &  9 & $6.0\times10^{-4}$  \\
\hline
\multicolumn{5}{l}{\textit{CNO isotope fragments ($Z=5$--$8$)}} \\
$^{12}$C             & \multicolumn{1}{c}{---} & $9.17\times10^{-3}$ & 10 & $4.2\times10^{-4}$  \\
$^{13}$C             & $2.0\times10^{-5}$  & $4.90\times10^{-3}$ & 10 & \multicolumn{1}{c}{---} \\
$^{14}$N             & $3.0\times10^{-5}$  & $5.31\times10^{-3}$ & 10 & $1.0\times10^{-5}$  \\
$^{15}$N             & $1.0\times10^{-5}$  & $5.35\times10^{-3}$ & 10 & $1.0\times10^{-5}$  \\
$^{16}$O             & $1.0\times10^{-5}$  & $3.27\times10^{-3}$ & 10 & $1.0\times10^{-5}$  \\
$^{11}$B             & $2.0\times10^{-5}$  & $4.38\times10^{-3}$ & 11 & $6.0\times10^{-5}$  \\
$^{10}$B             & \multicolumn{1}{c}{---} & $3.35\times10^{-3}$ & 10 & $7.0\times10^{-5}$  \\
$^{6}$Li             & $4.0\times10^{-5}$  & $5.60\times10^{-3}$ &  9 & $7.0\times10^{-5}$  \\
$^{7}$Li             & $2.0\times10^{-5}$  & $3.48\times10^{-3}$ &  9 & $6.0\times10^{-5}$  \\
\hline
\multicolumn{5}{l}{\textit{Ne--Cl isotope fragments ($Z=9$--$17$)}} \\
$^{20}$Ne            & $3.0\times10^{-5}$  & $2.38\times10^{-3}$ & 10 & \multicolumn{1}{c}{---} \\
$^{23}$Na            & $2.0\times10^{-5}$  & $3.15\times10^{-3}$ & 10 & \multicolumn{1}{c}{---} \\
$^{24}$Mg            & $1.0\times10^{-5}$  & $3.72\times10^{-3}$ & 10 & \multicolumn{1}{c}{---} \\
$^{26}$Mg            & $1.0\times10^{-5}$  & $2.94\times10^{-3}$ &  9 & \multicolumn{1}{c}{---} \\
$^{27}$Al            & $1.0\times10^{-5}$  & $3.51\times10^{-3}$ &  9 & \multicolumn{1}{c}{---} \\
$^{28}$Si            & $3.0\times10^{-5}$  & $4.84\times10^{-3}$ &  9 & \multicolumn{1}{c}{---} \\
$^{29}$Si            & $3.0\times10^{-5}$  & $3.83\times10^{-3}$ &  9 & $1.0\times10^{-5}$  \\
$^{30}$Si            & $2.0\times10^{-5}$  & $4.30\times10^{-3}$ &  9 & \multicolumn{1}{c}{---} \\
$^{31}$P             & $3.0\times10^{-5}$  & $3.41\times10^{-3}$ &  9 & $1.0\times10^{-5}$  \\
$^{32}$S             & $1.0\times10^{-5}$  & $3.17\times10^{-3}$ &  9 & \multicolumn{1}{c}{---} \\
$^{34}$S             & $1.0\times10^{-5}$  & $3.66\times10^{-3}$ &  9 & \multicolumn{1}{c}{---} \\
$^{35}$Cl            & $4.0\times10^{-5}$  & $2.71\times10^{-3}$ &  9 & \multicolumn{1}{c}{---} \\
$^{37}$Cl            & $4.0\times10^{-5}$  & $2.79\times10^{-3}$ &  9 & \multicolumn{1}{c}{---} \\
\hline
\multicolumn{5}{l}{\textit{Ar--Ti isotope fragments ($Z=17$--$22$)}} \\
$^{38}$Ar            & $3.0\times10^{-5}$  & $3.86\times10^{-3}$ &  9 & \multicolumn{1}{c}{---} \\
$^{42}$Ca            & $7.0\times10^{-5}$  & $3.20\times10^{-3}$ &  9 & \multicolumn{1}{c}{---} \\
$^{44}$Ca            & $5.0\times10^{-5}$  & $3.50\times10^{-3}$ &  9 & \multicolumn{1}{c}{---} \\
$^{45}$Sc            & $4.0\times10^{-5}$  & $3.07\times10^{-3}$ &  9 & \multicolumn{1}{c}{---} \\
$^{46}$Ti            & $1.0\times10^{-5}$  & $3.41\times10^{-3}$ &  9 & \multicolumn{1}{c}{---} \\
$^{47}$Ti            & $3.0\times10^{-5}$  & $3.12\times10^{-3}$ &  9 & \multicolumn{1}{c}{---} \\
$^{48}$Ti            & $3.0\times10^{-5}$  & $3.81\times10^{-3}$ &  9 & \multicolumn{1}{c}{---} \\
$^{39}$K             & $3.0\times10^{-5}$  & $1.66\times10^{-3}$ &  9 & \multicolumn{1}{c}{---} \\
$^{40}$K             & \multicolumn{1}{c}{---} & $1.88\times10^{-3}$ &  9 & \multicolumn{1}{c}{---} \\
$^{37}$Ar            & \multicolumn{1}{c}{---} & $1.63\times10^{-3}$ &  9 & \multicolumn{1}{c}{---} \\
\hline
\multicolumn{5}{l}{\textit{V--Fe near-projectile fragments ($Z=23$--$26$)}} \\
$^{51}$V             & $7.0\times10^{-5}$  & $3.05\times10^{-3}$ &  9 & \multicolumn{1}{c}{---} \\
$^{52}$Cr            & $2.0\times10^{-5}$  & $4.80\times10^{-3}$ &  9 & \multicolumn{1}{c}{---} \\
$^{50}$Cr            & \multicolumn{1}{c}{---} & $1.73\times10^{-3}$ &  9 & \multicolumn{1}{c}{---} \\
$^{53}$Mn            & $1.0\times10^{-5}$  & $3.45\times10^{-3}$ &  9 & \multicolumn{1}{c}{---} \\
$^{54}$Mn            & $5.0\times10^{-5}$  & $3.08\times10^{-3}$ &  9 & \multicolumn{1}{c}{---} \\
$^{55}$Mn            & $4.0\times10^{-5}$  & $2.45\times10^{-3}$ &  9 & \multicolumn{1}{c}{---} \\
$^{55}$Fe            & $7.0\times10^{-5}$  & $3.87\times10^{-3}$ &  9 & \multicolumn{1}{c}{---} \\
$^{54}$Fe            & $3.0\times10^{-5}$  & $1.98\times10^{-3}$ &  9 & \multicolumn{1}{c}{---} \\
$^{56}$Fe            & \multicolumn{1}{c}{---} & $5.65\times10^{-4}$ &  9 & \multicolumn{1}{c}{---} \\
\end{tabular}
\end{ruledtabular}
\end{table*}

% ── Figure: iron ──────────────────────────────────────────────────────────────

\section{Per-Species Differential Secondary Fluxes}
\label{app:flux}

\begin{figure*}[t]
  \centering
  \includegraphics[width=0.85\textwidth]{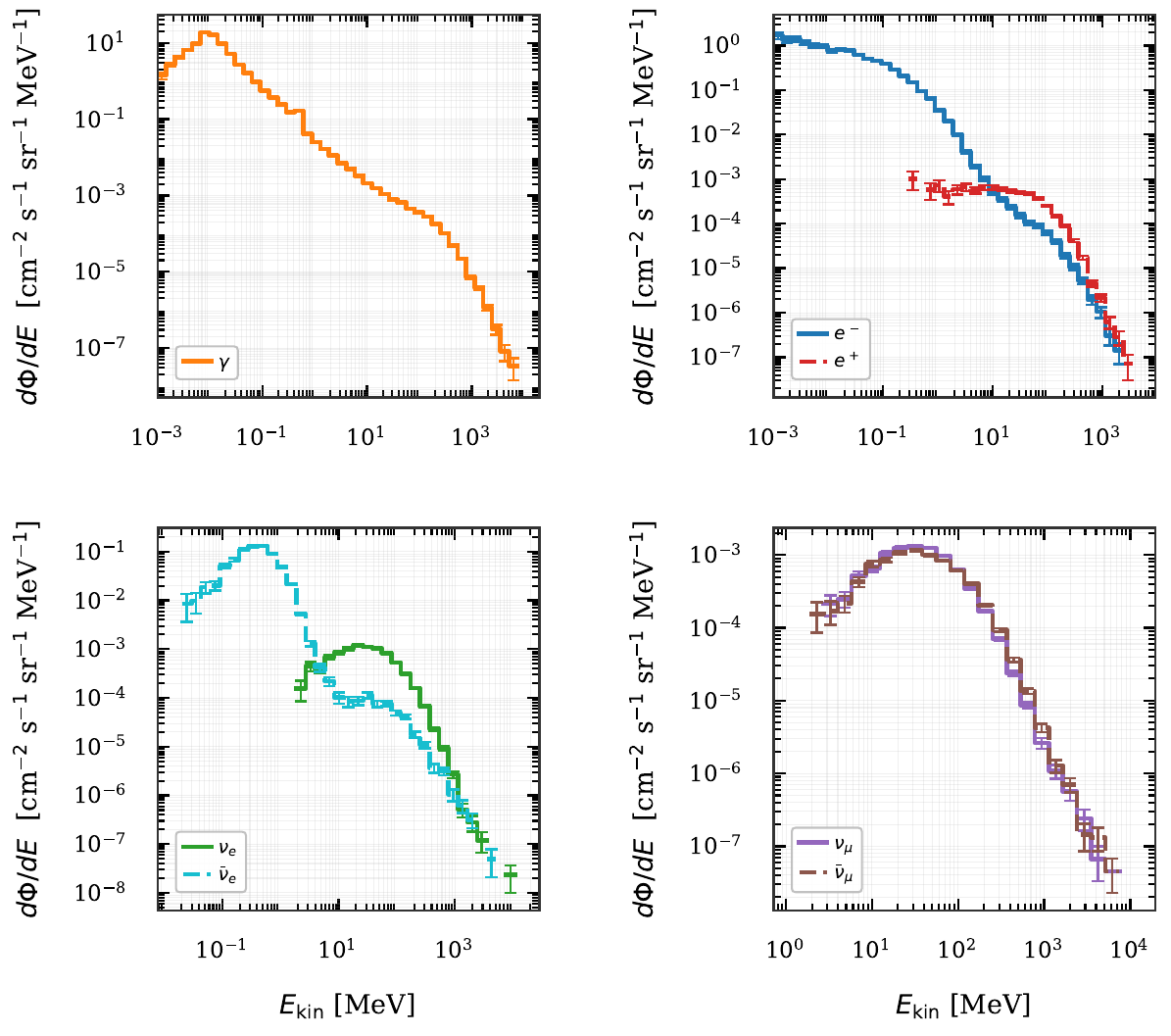}
  \caption{Differential physical flux $d\Phi_X/dE$
  [cm$^{-2}$~s$^{-1}$~sr$^{-1}$~MeV$^{-1}$] of secondary particles emerging from the outer boundary of the molecular cloud (layer~1) for primary protons ($Z=1$, $A=1$), with
  $\Phi_p^{\rm prim}=2.656$~cm$^{-2}$~s$^{-1}$~sr$^{-1}$ (Eq.~\eqref{eq:Phi_prim}). The six panels show: gamma rays ($\gamma$); electrons and positrons ($e^-$, $e^+$); electron neutrinos
  ($\nu_e$, $\bar\nu_e$); muon neutrinos ($\nu_\mu$, $\bar\nu_\mu$); secondary nucleons and light clusters (no data shown since the two-column file format cannot separate secondary protons from the escaped primary beam; see text); and heavy ion secondaries with
  $Z\geq3$ (absent for proton primaries). Error bars represent Poisson uncertainties; bins with fewer than 3 raw counts are suppressed. The dominant channel above $\sim\!10$~MeV is the $\nu_{\rm tot}$ flux (Table~\ref{tab:integrated_flux}), driven by the large
  $\pi^+/\pi^-\approx8$--$11$ charge asymmetry of the proton beam on a hydrogen target.}
  \label{fig:flux_proton}
\end{figure*}

\begin{figure*}[t]
  \centering
  \includegraphics[width=0.85\textwidth]{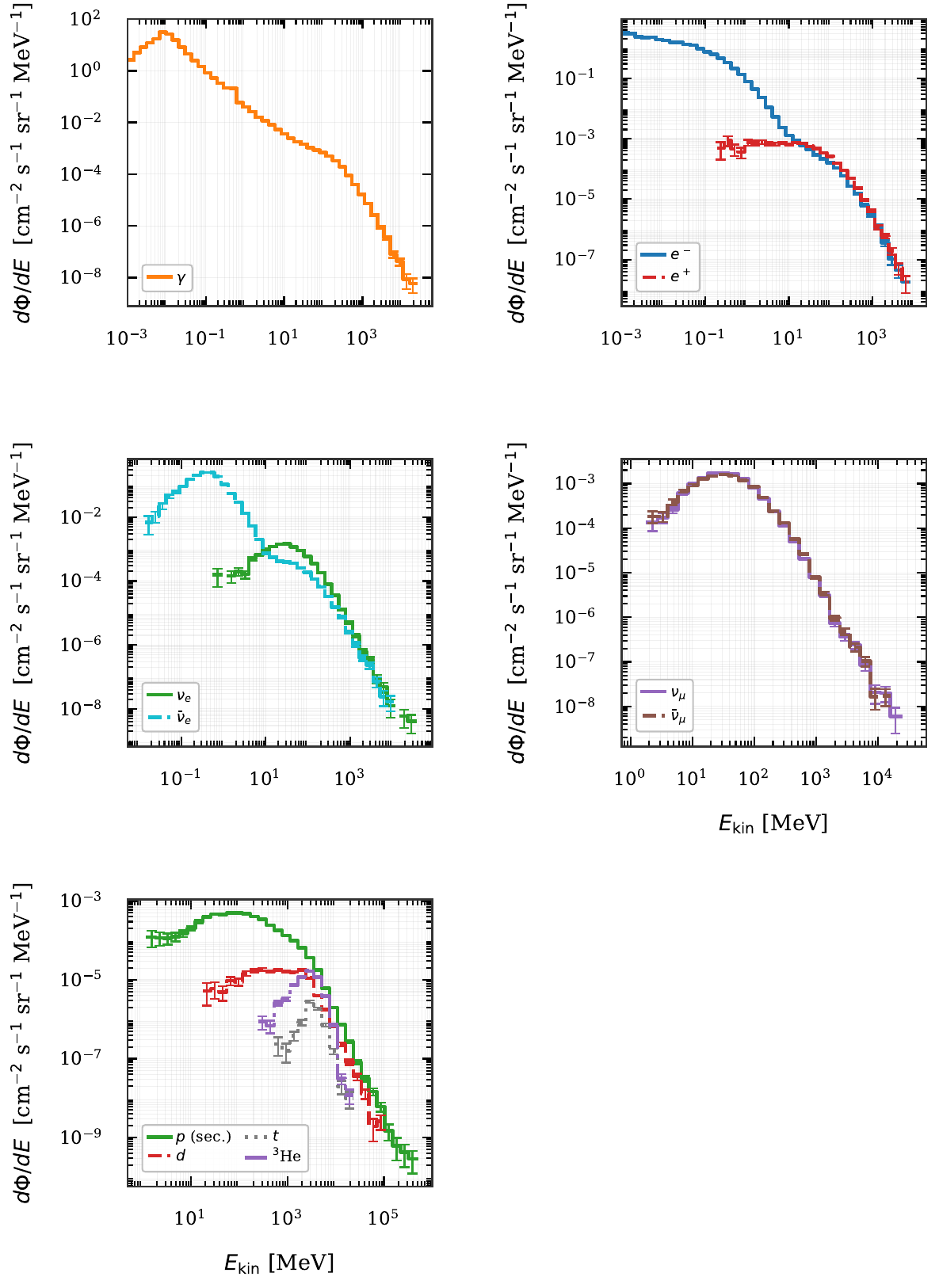}
  \caption{Same as Figure~\ref{fig:flux_proton} for primary alpha
  particles ($Z=2$, $A=4$), with
  $\Phi_\alpha^{\rm prim}=1.430$~cm$^{-2}$~s$^{-1}$~sr$^{-1}$. The nucleon and light-cluster panel contains secondary protons ($p$), deuterons ($d$), tritons ($t$), and $^3$He, produced by projectile break-up of the $^4$He beam. Secondary alphas and heavy ion fragments
  ($Z\geq3$) are absent because $^4$He spallation produces no fragments heavier than the projectile. The reduced $\pi^+/\pi^-\approx2.1$ (arising from the isospin-$T=0$ content of $^4$He) brings $\nu_\mu$ and $\bar\nu_\mu$ to near-equality, while the $\nu_e/\bar\nu_e$ ratio
  above 100~MeV is $\approx\!2.6$. Alpha primaries produce the highest integrated gamma-ray flux of all species ($0.125$~cm$^{-2}$~s$^{-1}$~sr$^{-1}$, Table~\ref{tab:integrated_flux}).}
  \label{fig:flux_alpha}
\end{figure*}

\begin{figure*}[t]
  \centering
  \includegraphics[width=0.85\textwidth]{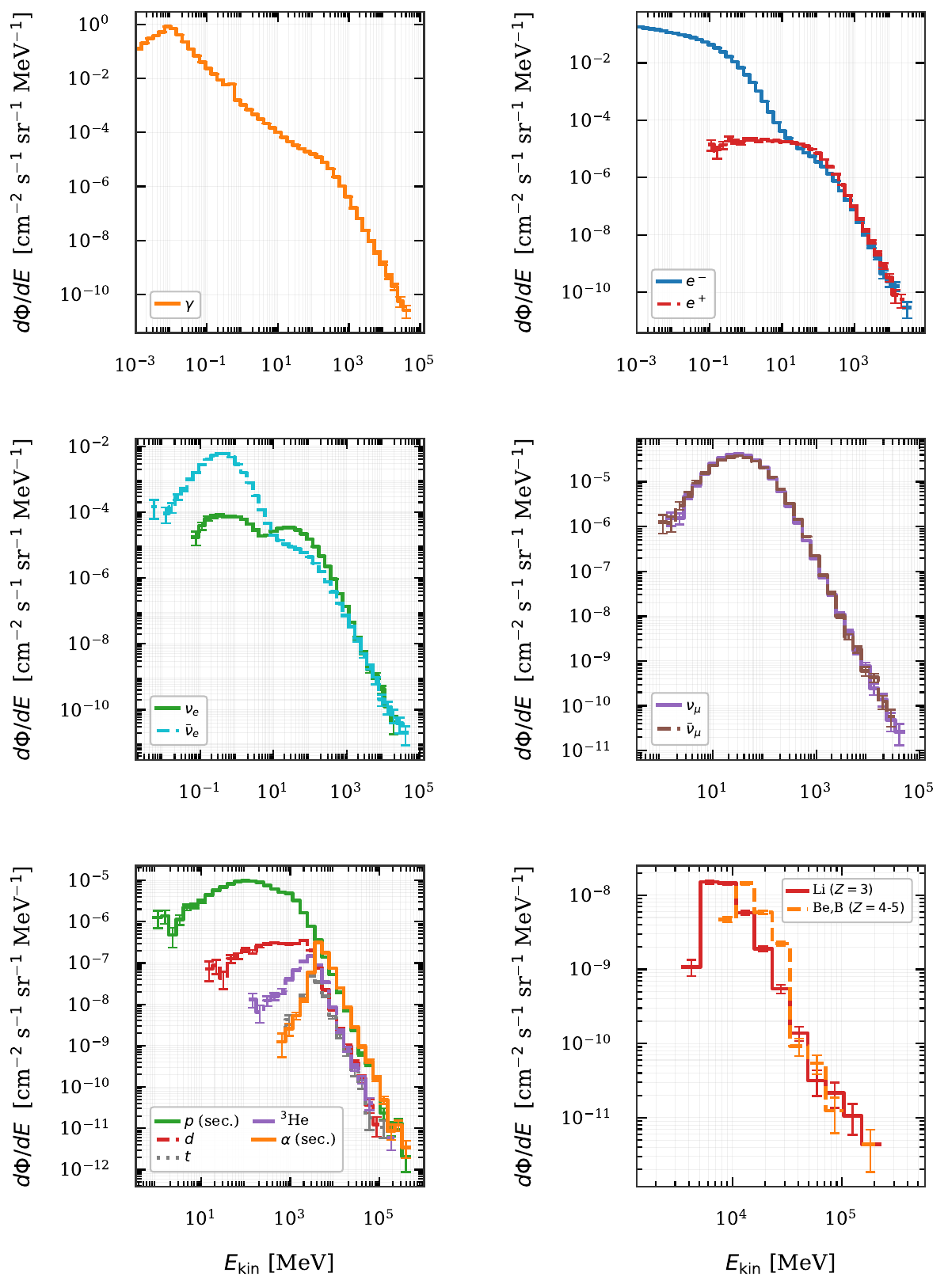}
  \caption{Same as Figure~\ref{fig:flux_proton} for primary carbon nuclei ($Z=6$, $A=12$), with $\Phi_C^{\rm prim}=1.016\times10^{-2}$~cm$^{-2}$~s$^{-1}$~sr$^{-1}$. The heavy-ion panel (bottom right) shows the first appearance of nuclear fragments with $Z\geq3$: Li ($Z=3$), Be+B ($Z=4$--5), and CNO ($Z=6$--8) from multi-nucleon removal of $^{12}$C on H$_2$. The
  equal proton and neutron content of $^{12}$C ($N=Z=6$) yields $\pi^+/\pi^-\approx2.3$--$4.9$ and a $\nu_e/\bar\nu_e$ ratio of $\approx\!2.8$ above 100~MeV. Secondary protons are the dominant hadronic contribution at $1.13\times10^{-2}$~cm$^{-2}$~s$^{-1}$~sr$^{-1}$, a factor of
  $\approx\!3.7\times$ the gamma-ray flux.}
  \label{fig:flux_carbon}
\end{figure*}

\begin{figure*}[t]
  \centering
  \includegraphics[width=0.85\textwidth]{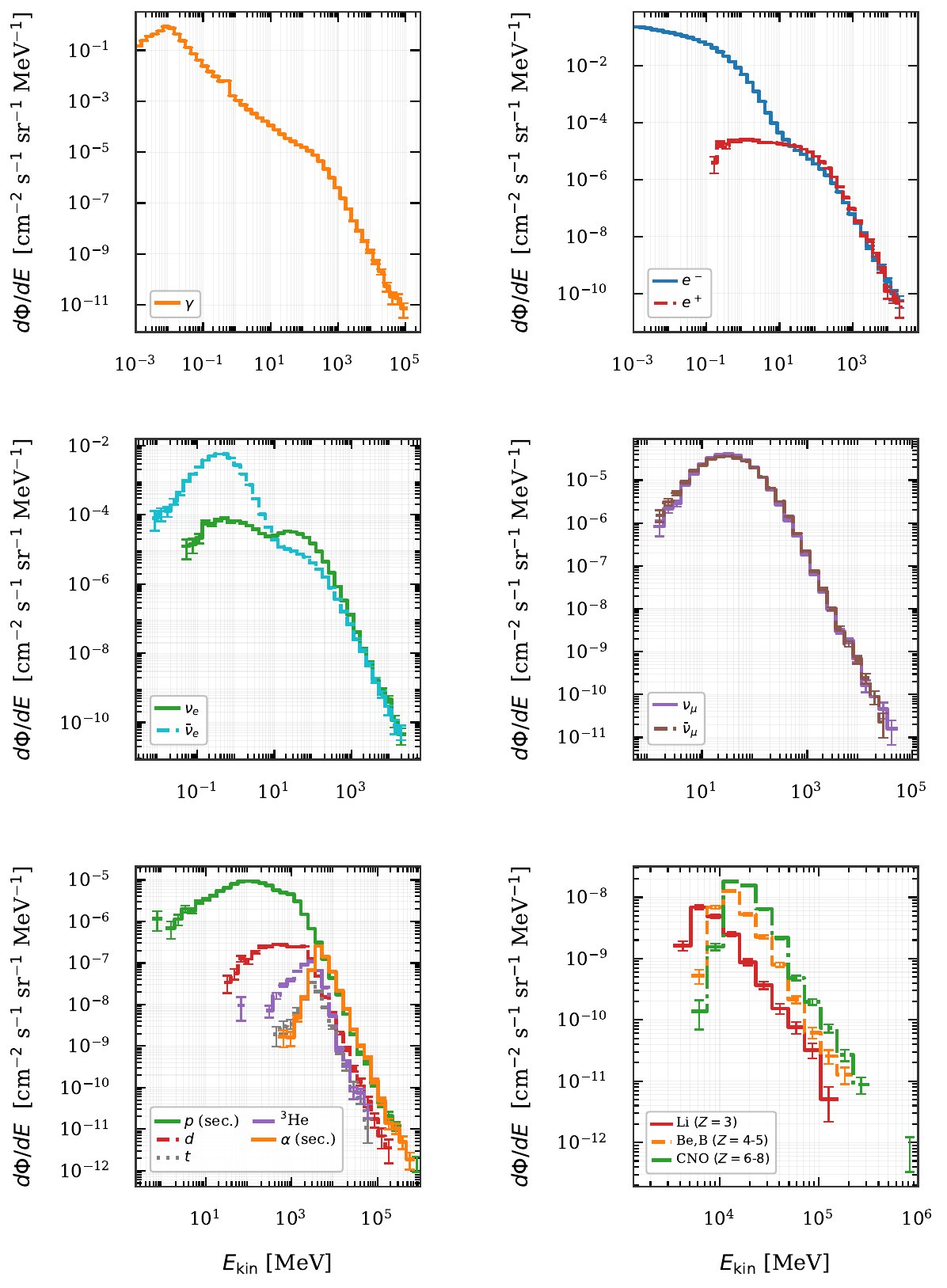}
  \caption{Same as Figure~\ref{fig:flux_proton} for primary oxygen nuclei ($Z=8$, $A=16$), with $\Phi_O^{\rm prim}=8.131\times10^{-3}$~cm$^{-2}$~s$^{-1}$~sr$^{-1}$. The heavy-ion panel shows Li ($Z=3$), Be+B ($Z=4$--5), and CNO ($Z=6$--8) fragments dominated by $^{12}$C from $\alpha$-cluster emission ($^{16}{\rm O}\to{}^{12}{\rm C}+\alpha$) and $^{15}$N from single-nucleon stripping ($^{16}{\rm O}\to{}^{15}{\rm N}+p$). The heavy-ion integrated flux above 100~MeV
  ($5.70\times10^{-4}$~cm$^{-2}$~s$^{-1}$~sr$^{-1}$) reaches its maximum fraction of the secondary proton flux ($5.4\%$) among all primaries. The $\nu_e/\bar\nu_e$ ratio above 100~MeV is $\approx\!2.8$, identical to carbon, consistent with the same $N=Z$ isospin content.}
  \label{fig:flux_oxygen}
\end{figure*}

\begin{figure*}[t]
  \centering
  \includegraphics[width=0.85\textwidth]{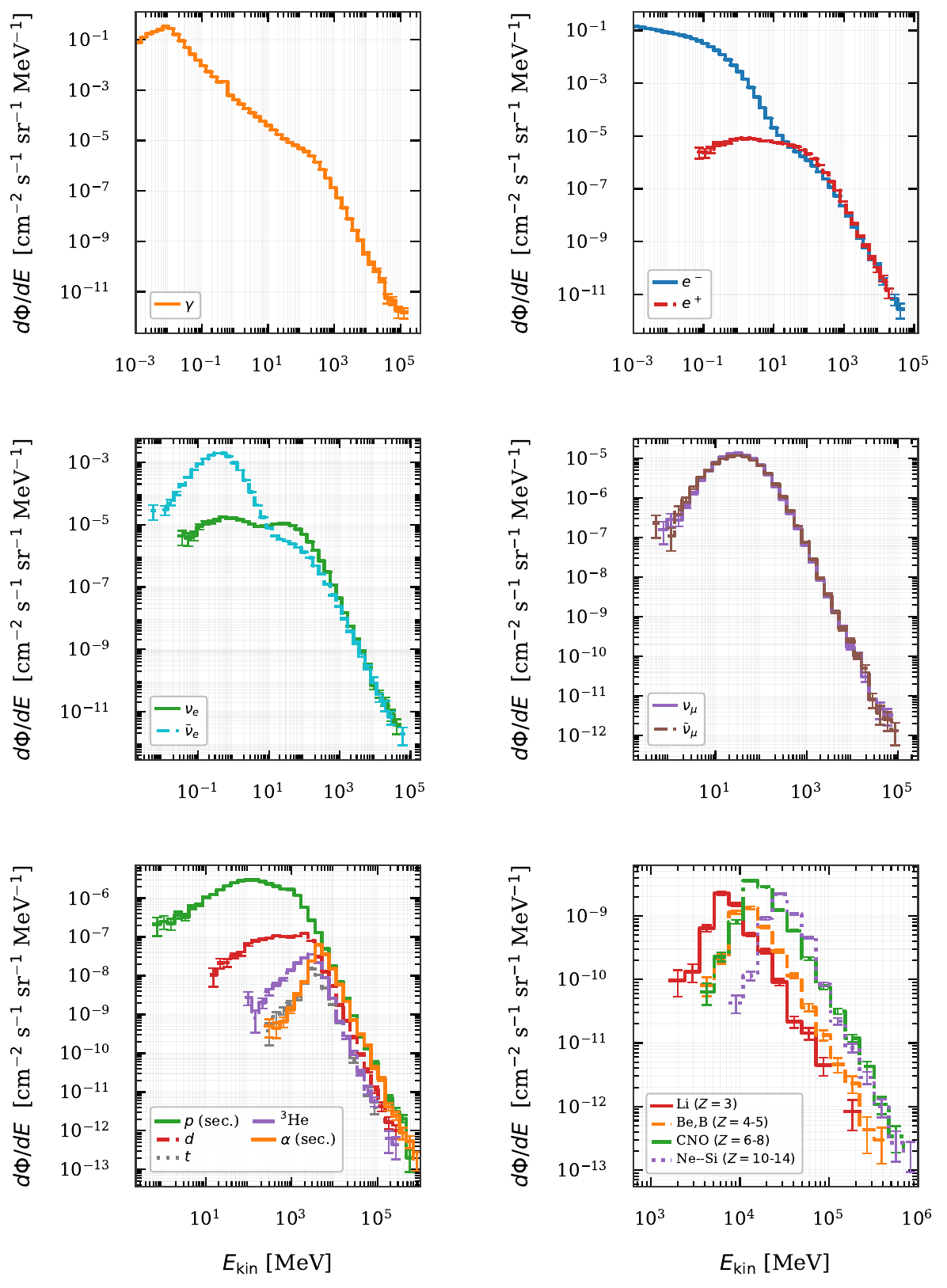}
  \caption{Same as Figure~\ref{fig:flux_proton} for primary silicon nuclei ($Z=14$, $A=28$), with $\Phi_{\rm Si}^{\rm prim}=1.457\times10^{-3}$~cm$^{-2}$~s$^{-1}$~sr$^{-1}$. The heavy-ion panel now includes four fragment groups: Li ($Z=3$), Be+B ($Z=4$--5), CNO ($Z=6$--8), and Ne--Si ($Z=10$--14), the last arising from near-half-projectile spallation. Secondary protons
  remain the dominant above-threshold flux at $3.87\times10^{-3}$~cm$^{-2}$~s$^{-1}$~sr$^{-1}$, a factor of $\approx\!4.1\times$ the gamma-ray flux.}
  \label{fig:flux_silicon}
\end{figure*}

\begin{figure*}[t]
  \centering
  \includegraphics[width=0.85\textwidth]{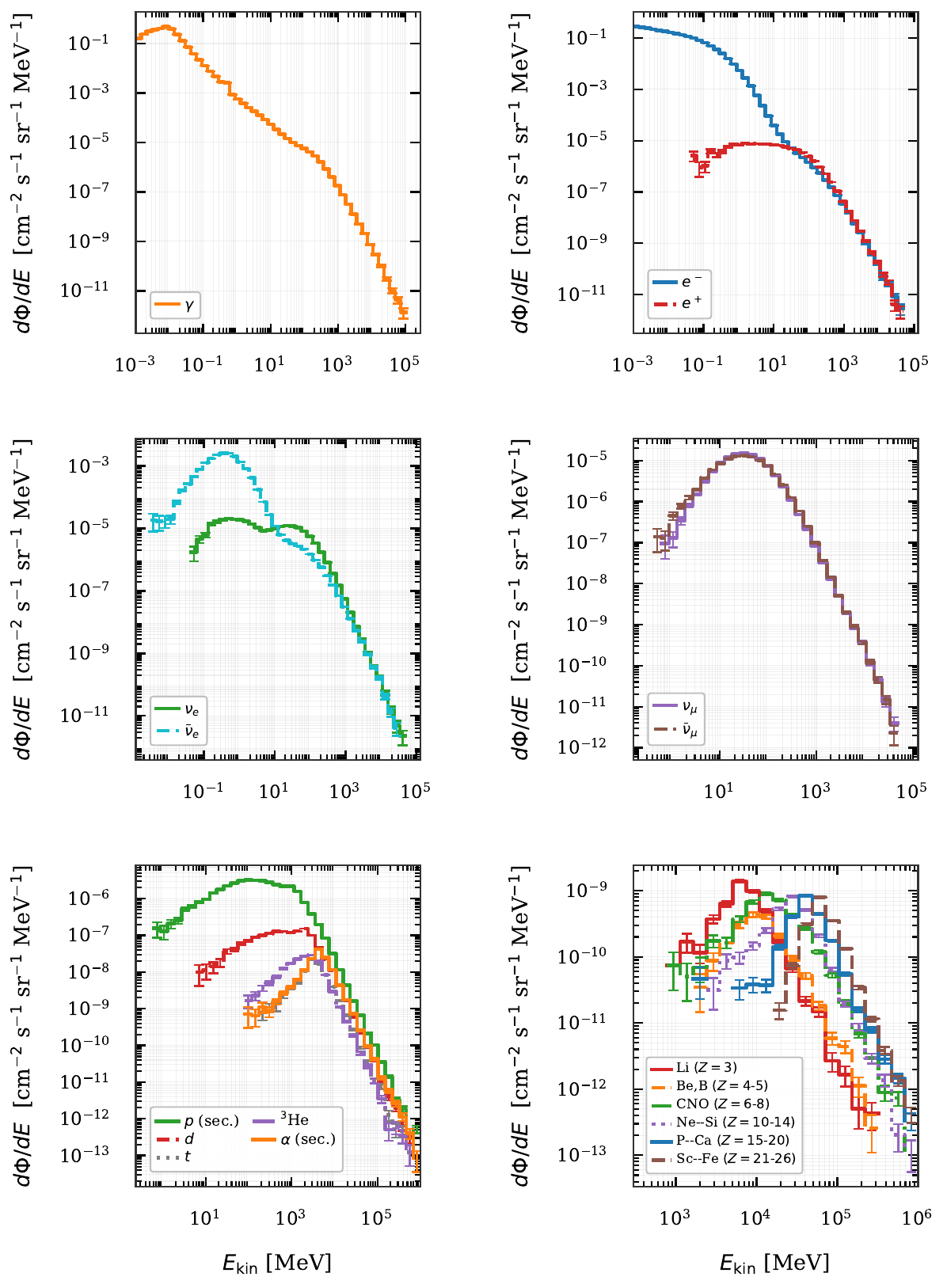}
  \caption{Same as Figure~\ref{fig:flux_proton} for primary iron nuclei ($Z=26$, $A=56$), with $\Phi_{\rm Fe}^{\rm prim}=8.752\times10^{-4}$~cm$^{-2}$~s$^{-1}$~sr$^{-1}$. The heavy-ion panel spans all six atomic-number groups from Li ($Z=3$) to Sc--Fe ($Z=21$--26), making iron the only primary for which near-projectile spallation residues (Cr, Mn, V) contribute to the emerging flux. The $\bar\nu_e$ excess from $\beta^-$ decay ($\bar\nu_e/\nu_e\approx6.5$ at layer~6) is confined below $\sim\!15$~MeV; above 100~MeV the $\nu_e/\bar\nu_e$ ratio is $\approx\!2.8$, governed by the $\pi^+/\pi^-$ charge asymmetry.}
  \label{fig:flux_iron}
\end{figure*}

This appendix collects the differential physical flux $d\Phi_X/dE$ (Eq.~\ref{eq:flux}) figures for all six primary CR species, summarized in the main text in Section~\ref{sec:emerging} and Table~\ref{tab:integrated_flux}. As with Appendix~\ref{app:production}, each species is presented as a self-contained panel (Figs.~\ref{fig:flux_proton}--\ref{fig:flux_iron}) intended for lookup rather than sequential reading, providing the full energy-resolved spectral shape underlying the integrated fluxes quoted in Table~\ref{tab:integrated_flux} for readers who require the differential, rather than integrated, gamma-ray, neutrino, or nuclear-fragment spectrum of a specific primary species, for instance, to fold against an instrument response function or to compare against an independently measured spectral shape.

% ── Figure captions ───────────────────────────────────────────────────────────

\section*{Acknowledgments}

Luiz A. Stuani Pereira gratefully acknowledges financial support from FAPESP (grants 2021/01089-1, 2024/02267-9, and 2024/14769-9) and CNPq (grants 403337/2024-0, 153839/2024-4, and 200164/2025-2). The authors used AI-assisted tools for the generation of schematic figures. The author takes full responsibility for  the scientific content and accuracy of all figures presented.

\bibliography{aapmsamp}% Produces the bibliography via BibTeX.

%\appendix

%\section{Supplementary Volumetric Production Rate Spectra}
%\label{app:volumetric_figures}

\end{document}